\documentclass{aa}

\usepackage{graphicx}
\usepackage{txfonts}
\usepackage{lipsum}
\usepackage{subcaption}         
\usepackage{lscape}             
\usepackage{placeins}           
                                
\usepackage[colorlinks=True, linkcolor=blue, urlcolor=blue, citecolor=blue]{hyperref}

\def\paperversion{1}  
\usepackage{ifthen,xspace,ulem,makecell,gensymb}
\usepackage[dvipsnames]{xcolor}

\ifthenelse{\paperversion > 0}{
    
    }{
    
}

\ifthenelse{\equal{\paperversion}{1}}{
    
    \newcommand{\edraft}[1]{\begin{color}{red}#1\end{color}}                           
    \newcommand{\draft}[1]{\begin{color}{red}\bfseries #1\end{color}}                  
    \newcommand{\idea}[1]{\begin{color}{Green}\textit{#1}\end{color}}                  
    \newcommand{\todo}[1]{\begin{color}{magenta}TODO: #1\end{color}}                   
    \newcommand{\move}[2]{\begin{color}{violet}\textbf{#1 -> MOVE TO: #2}\end{color}}  
    \newcommand{\toc}[1]{\begin{color}{orange}\textbf{#1}\end{color}}                  
    \newcommand{\trash}[1]{\begin{color}{brown}\textbf{#1}\end{color}}                 
    \newcommand{\collab}[2]{\begin{color}{Emerald}\textbf{[#1: #2]}\end{color}}        
    \newcommand{\talk}[2]{\begin{color}{purple}[\textit{#1}] #2\end{color}}            
    }{
    
    \newcommand{\edraft}[1]{}
    \newcommand{\draft}[1]{}
    \newcommand{\idea}[1]{}
    \newcommand{\todo}[1]{}
    \newcommand{\move}[2]{}
    \newcommand{\toc}[1]{}

    \newcommand{\trash}[1]{}
    \newcommand{\collab}[2]{}
    \newcommand{\talk}[2]{}
}

\DeclareRobustCommand{\orcid}[1]{%
  \begingroup\normalfont
  \href{https://orcid.org/#1}{\includegraphics[height=\fontcharht\font`\B]{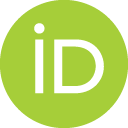}}%
  \endgroup
}

\newcommand{\Msol}{\ensuremath{~\mathrm{M}_\odot}}
\newcommand{\pc}{\ensuremath{~\mathrm{pc}}}
\newcommand{\kpc}{\ensuremath{~\mathrm{kpc}}}
\newcommand{\erg}{\ensuremath{~\mathrm{erg}}}
\newcommand{\keV}{\ensuremath{~\mathrm{keV}}}
\newcommand{\K}{\ensuremath{~\mathrm{K}}}
\newcommand{\yr}{\ensuremath{~\mathrm{yr}}}
\newcommand{\Myr}{\ensuremath{~\mathrm{Myr}}}

\newcommand{\gpccm}{\ensuremath{~\mathrm{g}~\mathrm{cm}^{-3}}}

\newcommand{\arepo}{\textsc{Arepo}\xspace}

\newcommand{\treecol}{\textsc{TreeCol}\xspace}

\newcommand{\sweep}{\textsc{Sweep}\xspace}

\newcommand{\areponoctua}{\textsc{ArepoNoctua}\xspace}
\newcommand{\pnbody}{\texttt{pNbody}\xspace}
\newcommand{\relqso}{\textsc{relqso}\xspace}
\newcommand{\relagn}{\textsc{relagn}\xspace}
\newcommand{\agnslim}{\textsc{agnslim}\xspace}
\newcommand{\mistral}{\textsc{Mistral}\xspace}
\newcommand{\sgchem}{\textsc{SGChem}\xspace}

\newcommand{\galspec}{Institute of Physics, Laboratory for Galaxy Evolution and Spectral Modelling, Ecole Polytechnique Fédérale de Lausanne, Observatoire de Sauverny, Chemin Pegasi 51, CH-1290 Versoix, Switzerland}
\newcommand{\lastro}{Institute of Physics, Laboratory of Astrophysics, Ecole Polytechnique Fédérale de Lausanne, Observatoire de Sauverny, Chemin Pegasi 51, CH-1290 Versoix, Switzerland}
\newcommand{\mpa}{Max-Planck-Institute f\"ur Astrophysik, Karl-Schwarzschild-Str. 1, D-85748 Garching, Germany}
\newcommand{\zah}{Universit\"at Heidelberg, Zentrum f\"ur Astronomie, Institut f\"ur Theoretische Astrophysik, Albert-Ueberle-Str. 2, D-69120 Heidelberg, Germany}
\newcommand{\iwr}{Universit\"at Heidelberg, Interdisziplin\"ares Zentrum f\"ur Wissenschaftliches Rechnen, Im Neuenheimer Feld 205, D-69120 Heidelberg, Germany}

\newcommand{\mpia}{Max-Planck-Institut f\"ur Astronomie, Königstuhl 17, D-69117 Heidelberg, Germany}

\defcitealias{Petersson2025}{Paper~I}

\begin{document}

    \title{From UV to X-ray: AGN radiation strongly self-regulates the growth of intermediate-mass black holes in simulated low-mass galaxies}
    \titlerunning{Self-regulated IMBH growth due to AGN radiation}

    \subtitle{}

%

    \author{Jonathan~Petersson\inst{1}\corrauth{jonathan.petersson@epfl.ch}
        \and Michaela~Hirschmann\inst{1}
        \and Simon~C.~O.~Glover\inst{2}
        \and Ad\`ele~Plat\inst{1}
        \and Patrick~Hirling\inst{1}
        \and Ralf~S.~Klessen\inst{2,3}
        \and Thorsten~Naab\inst{4}
        \and Christian~Partmann\inst{1}
        \and Robin~G.~Tress\inst{1,5}
        \and Valentin~Aragones\inst{1}
        \and Marion~Farcy\inst{1}
        \and Yves~Revaz\inst{6}
        \and Lucie~Scharr\'e\inst{1}
    }

    \authorrunning{J. Petersson}

    \institute{\galspec
        \and \zah
        \and \iwr
        \and \mpa
        \and \mpia
        \and \lastro
    }

    \date{}

 
    \abstract
    {Recent studies have found that it is very difficult to efficiently grow intermediate-mass black holes (IMBHs) in isolated low-mass galaxy simulations without the aid of a deep gravitational potential contributed by a nuclear star cluster (NSC). However, feedback from the resulting active galactic nucleus (AGN) has so far been neglected in these studies, leading to considerable uncertainty in the actual growth of IMBHs.}
    {The goal of this work is to explore to what extent AGN feedback in the form of UV and X-ray radiation self-regulates the growth of the central IMBH in an isolated low-mass galaxy.}
    {We applied the \areponoctua numerical framework to conduct a suite of radiation-magneto-hydrodynamic simulations of an isolated low-mass galaxy using non-equilibrium chemistry, individual sampling of massive stars, and a sub-grid prescription for IMBH gas accretion through a time-dependent and size-varying accretion disc. To model UV and X-ray radiation from the AGN, we used on-the-fly multi-frequency radiative transfer assuming a grid of AGN spectral energy distributions.}
    {For an initial $10^4 \Msol$ IMBH embedded in a $5 \times 10^5 \Msol$ NSC, we find that AGN radiative feedback can suppress the final mass growth of the central IMBH by close to three orders of magnitude in just 350~Myr compared to when no AGN radiation is considered. This is due to UV and/or X-ray photons from the AGN heating and ionising the surrounding medium of the IMBH, hindering cold gas inflows from reaching the central IMBH. This self-regulating behaviour remains true irrespective of whether we consider only UV or X-ray radiation from the AGN or a combination of the two, an unresolved dusty torus, or a lower initial mass of the IMBH of only $10^3 \Msol$.}
    {We conclude that AGN UV and X-ray radiative feedback from a slowly but actively accreting IMBH can have a significant influence on the thermo-chemical evolution of the gas in an isolated low-mass galaxy, primarily in the centre.}


    \maketitle
    \nolinenumbers

\section{Introduction}
\label{sect:introduction}
The number of active galactic nucleus (AGN) signatures (e.g. multi-wavelength emission lines or optical variability) in nearby low-mass galaxies (stellar mass $\lesssim 10^9 \Msol$) has steadily increased over recent years \citep[e.g.][]{Reines2012, Reines2013, Reines2014, Baldassare2017, Baldassare2018, Baldassare2020, Birchall2020, Mezcua2019, Schutte2019, Mezcua2020, Bykov2024, Sacchi2024, Morales2026, Pucha2026}, hinting towards a population of actively growing intermediate-mass black holes (IMBHs) of $10^{4-6} \Msol$ in the local Universe. AGN feedback in the form of radiation, winds, and jets are considered as the main physical processes self-regulating the growth of supermassive black holes (SMBHs) of $\gtrsim 10^6 \Msol$ \citep[see e.g.][]{Fabian2012, Kormendy2013, Somerville2015, Naab2017} and in driving the observed relations between SMBHs and their host galaxies inferred over the last decades \citep[e.g.][]{Magorrian1998, Ferrarese2000, Haring2004, Gultekin2009, McConnell2013, Reines2015}. However, it is less clear how important AGN feedback is in self-regulating the growth of IMBHs in the low-mass galaxy regime. While some theoretical studies have predicted, e.g.\ that IMBH growth in low-mass galaxies is heavily suppressed by strong supernova feedback \citep[e.g.][]{Dubois2015, Habouzit2017, McAlpine2018, Trebitsch2018}, others have suggested that IMBHs in low-mass galaxies can efficiently grow over time and even influence the physical properties of their host galaxies via the release of AGN feedback \citep[e.g.][]{Sharma2020, Sharma2022, Koudmani2019, Koudmani2021, Koudmani2022, ArjonaGalvez2024}. That said, many of these studies have relied on physical models that were originally developed for large-scale cosmological simulations, which typically lack a resolved multi-phase interstellar medium (ISM) and an explicit treatment for stellar and/or AGN radiation propagating through and interacting with the ISM.

Throughout the last decade, cosmological simulations have been very successful in reproducing galactic features and observed scaling relations between SMBHs and their host galaxies \citep[e.g.][]{DiMatteo2012, Hirschmann2014, Vogelsberger2014, Dubois2014, Choi2015, Tremmel2017, Springel2018, Schaye2023, Schaye2026}. Within these simulations, the gas accretion onto massive black holes (MBHs; including both the IMBH and SMBH regime) is typically modelled with a Bondi-Hoyle-Lyttleton formalism \citep{Hoyle1939, Bondi1944, Bondi1952}, assuming a homogenous spherically symmetric gas accretion flow that scales with the square of the black hole (BH) mass, $M_\text{BH}$. This strong dependence on $M_\text{BH}$ makes it inherently difficult to grow lower-mass MBHs, and often demands the MBH accretion rate to be boosted by an arbitrary factor \citep[whose value can vary by several orders of magnitude, see e.g.][]{Booth2009} -- contributing (together with other numerical uncertainties, e.g.\ in MBH seeding) to the vast range of MBH mass predictions in low-mass galaxies made by cosmological simulations \citep[for an overview, see e.g.][]{Habouzit2021, Habouzit2022}. Accurately estimating the MBH accretion rate is essential, since it ultimately determines the strength of the AGN feedback. In most cosmological simulations, AGN feedback is typically modelled according to two distinct modes, e.g.\ by the release of isotropic thermal energy and (non-)collimated jets/outflows of kinetic energy at high and low accretion rates, respectively \citep[with some exceptions, see e.g.][]{Schaye2015, Dave2019}. However, regardless of the exact numerical implementation, the impact of AGN feedback can still vary between simulations, depending on how the AGN feedback prescription is calibrated against observations.

Despite the extensive exploration of AGN feedback in galaxy formation simulations made over the years, self-consistent modelling of AGN radiation -- via the use of on-the-fly radiative transfer (RT) -- remains largely unexplored. This is mainly due to the high computational cost of on-the-fly RT, which historically has made it computationally challenging to simulate AGN radiation on galactic scales. However, with the increased capabilities of high-performance computing clusters over the last couple of decades, major advancements have been made in the self-consistent modelling of AGN radiation. Some of the earliest numerical works studying the impact of radiative feedback from a central MBH in a galactic context involved 1D and 2D simulations \citep[e.g.][]{Ciotti2007, Ciotti2012, Park2011, Novak2012}. As the models have become more advanced, 3D simulations of on-the-fly AGN radiation have also been conducted \citep[e.g.][]{Kim2011, Bieri2017, Costa2018, Barnes2020, Trebitsch2021, Bulichi2025}. However, none of these studies had the physical models needed to achieve a well-resolved multi-phase ISM \citep[except arguably][]{Kim2011}, besides more recent works (e.g.\ \citealt{Lupi2024, Sanati2025, Chon2026}, but see also \citealt{Regan2019} and their simulation of MBH seeds at high redshift). More precisely, all of these recent studies included a non-equilibrium chemical network that is coupled to the AGN radiation, but differ slightly in the exact frequency ranges and associated photochemical processes considered. For example, \citet{Sanati2025} only considered AGN UV radiation, while both \citet{Lupi2024} and \citet{Chon2026} besides UV also included AGN X-ray radiation, but to varying degrees of detail. For instance, while \citet{Chon2026} considered photoionisation of H and photodissociation of H$_2$ assuming two frequency bins between (1~eV, 10~eV) and (10~eV, 1~keV), where the latter one covers soft X-rays, \citet{Lupi2024} followed a total of 11 frequency bins between 0.7~eV and 10~keV, where the two last bins were dedicated to soft and hard X-rays. \citet{Lupi2024} also included additional chemical species important for low-temperature cooling, and accounted for Compton heating due to X-rays. Common to all of these studies, however, is the assumption of a Bondi-Hoyle-Lyttleton prescription for MBH gas accretion -- which has been shown to be numerically uncertain \citep[see e.g.][]{Negri2017}. Also, they all assumed different spectral energy distributions (SEDs) for the AGN radiation, varying between an empirical average of typical quasars \citep{Sanati2025}, a double power-law \citep{Chon2026}, and a composite of a black body and X-ray corona \citep{Lupi2024}. Lastly, they all focused on high-redshift galaxies that will (most likely) grow to become more massive than nearby low-mass galaxies, and in which the central MBH grows rapidly to become supermassive, i.e.\ extreme environments which are not applicable to most low-mass galaxies in the local Universe.

Significant progress has been made in the last few years regarding our understanding of IMBH growth in the low-mass galaxy regime \citep{Partmann2025, Partmann2026, Petersson2025, Shin2025, Shin2026}, thanks to isolated low-mass galaxy simulations that have enabled a high resolution and therefore the use of high-fidelity physical models for non-equilibrium chemistry, star formation, and stellar feedback \citep[see also, e.g.][]{Hu2016, Emerick2019, Lahen2020, Smith2021, Andersson2023, Deng2024}. The conclusion is that it is very difficult to grow isolated IMBHs in low-mass galaxies due to supernova feedback, even in the presence of strong gas inflows towards the galactic centre \citep{Petersson2025} or by supporting effects from stellar photoionisation feedback \citep{Petersson2025, Shin2026}. Instead, it is only presence of a nuclear star cluster (NSC) -- contributing to a deep gravitational potential -- that IMBHs can efficiently grow over time despite supernova feedback \citep{Partmann2025, Shin2025}. All of these growth scenarios should however be considered as upper limits, since none of these recent works included any type of AGN feedback (radiation, winds, or jets), which is expected to reduce the growth of the IMBH in addition to the supernova feedback.

In this work, we aim to get a better understanding of IMBH growth in the low-mass galaxy regime by self-consistently following the evolution of an accreting IMBH in a simulated low-mass galaxy, while accounting for AGN feedback in the form of AGN radiation\footnote{The impact of AGN winds will be considered in a future study, using the \mistral model \citep{Farcy2025}.}. To this end, we conducted a suite of radiation-magneto-hydrodynamic (RMHD) simulations using the \areponoctua numerical framework \citep[][hereafter referred to as \citetalias{Petersson2025}]{Petersson2025} of an isolated low-mass galaxy with a central IMBH of $10^3$ or $10^4 \Msol$. We modelled the gas accretion onto the IMBH using our newly developed mass-transport scheme introduced in \citetalias{Petersson2025}, which tracks the gas accretion flow onto the IMBH through a time-dependent and size-varying sub-grid accretion disc. To ensure that gas is continuously funnelled towards the IMBH, we incorporated an NSC of $5\times 10^5 \Msol$ into our simulations (motivated by the numerical works of \citealt{Partmann2025, Shin2025} and observationally by e.g. \citealt{Neumayer2020, Hoyer2024}). We explicitly modelled the AGN radiation using on-the-fly RT, including both UV (5.6~eV, 100~eV) and X-ray (0.1~keV, 10~keV) radiation, each fully coupled to the non-equilibrium chemistry of the gas. Importantly, we accounted for specific photoionisation and heating processes due to X-rays, such as secondary ionisation/dissociation of atoms/molecules and Coulomb heating \citep[inspired by the X-ray RT modules of][]{mackey19, gaches23}. Contrary to previous studies, we adopted a grid of AGN SEDs for different IMBH masses and accretion rates based on spectral models for multi-component BH accretion discs \citep{Kubota2019, Hagen2023}, and performed on-the-fly interpolations between SEDs to obtain the expected photon rate in each energy bin at any given time during the simulations. Within our suite of simulations, we explored the individual and combined effects of AGN UV and X-ray radiation on the growth of the central IMBH. We also investigated the impact of an unresolved dusty torus, which causes the AGN radiation to be injected only within a certain opening angle aligned with the angular momentum of the sub-grid accretion disc. Lastly, we separately explored the effects of an NSC and magnetic fields -- both absent in \citetalias{Petersson2025} -- on the gas accretion flow onto the central IMBH (but in set-ups without any AGN radiation included). In \citetalias{Petersson2025}, we speculated that magnetic fields may be able to enhance the growth of the central IMBH by removing angular momentum from the inflowing gas and depositing it further out. Also, magnetic fields were recently shown to drive gas inflows in simulations of the Galactic centre \citep{Tress2024}. Thus, to increase the realism of our simulations and to consider the possibility of magnetically-driven gas inflows, we decided to include magnetic fields in our set-up together with AGN radiation.

The paper is structured as follows. In Sect.~\ref{sect:numerical_setup}, we present the numerical set-up of our simulations. We then present our results in Sect.~\ref{sect:results}, and later discuss in Sect.~\ref{sect:discussion} some of our main findings in relation to previous studies, and some of the numerical caveats of our set-up. Lastly, in Sect.~\ref{sect:conclusions} we provide a list of our main conclusions, and discuss some of the work we would like to carry out in future studies.

\section{Numerical set-up}
\label{sect:numerical_setup}
The simulations in this work were performed using the moving-mesh magneto-hydrodynamic (MHD) code \arepo \citep{Springel2010, Pakmor2013, Pakmor2016}, assuming an ideal gas equation of state with an adiabatic index $\gamma = 5/3$. \arepo solves the conservation laws of MHD on a time-dependent mesh, defined by the Voronoi tessellation of a set of discrete points moving with the velocity of the local flow. The mesh is restructured each timestep in a quasi-Lagrangian way, in which the spatial resolution of individual gas cells is continuously adjusted depending on the local density, while allowing the cell mass to vary within a factor of two of the target gas mass resolution, $M_\text{res}$. To control the divergence error of magnetic fields arising in MHD, we applied the method by \citet{Powell1999}, using a HLLD Riemann solver \citep{Miyoshi2005}. Even though this approach does not enforce a divergence-free criterion, it has proven to be reliable and efficient, including for galaxy-scale simulations \citep[see e.g.][]{Whitworth2023}. We note that for the simulations run without magnetic fields, the standard Riemann solver in \arepo was used instead \citepalias[the same solver as applied in][]{Petersson2025}. In all of our simulations, dark matter (DM) and stars were treated as collisionless $N$-body particles.

We used the \areponoctua numerical framework to model the baryon physics of our low-mass galaxy. An initial version of the framework is already extensively described in \citetalias{Petersson2025}. However, due to a thorough update to our treatment of non-equilibrium chemistry and cooling, we provide an extensive overview of the full chemical network in Appendix~\ref{app:network}, and only summarise the main assumptions in Sect.~\ref{sect:network_summary}. An updated description of the \sweep RT module \citep{peter23} is presented in Sect.~\ref{sect:sweep}, while our models for star formation and stellar feedback are briefly summarised in Sect.~\ref{sect:star_formation_stellar_feedback}. The BH gas accretion model and our newly developed feedback model for AGN radiation are both outlined in Sect.~\ref{sect:black_hole_physics}. Lastly, in Sects.~\ref{sect:initial_conditions} and \ref{sect:suite_of_simulations} we describe the initial conditions of our low-mass galaxy and the full suite of simulations conducted in this work, respectively.

\subsection{Non-equilibrium chemistry and cooling}
\label{sect:network_summary}
To model the non-equilibrium chemistry of the ISM in our simulations, we used a modified chemical network based on the work of \citet{nl97}, \citet{gm07} and \citet{clark11}. The network is designed to follow the chemical evolution of the main coolants in the cool ISM -- atoms and ions, such as C$^{+}$ and O, and simple molecules such as H$_{2}$ and CO -- while keeping the computational expense at a minimum. A detailed overview of the chemical model and a list of the reactions that it includes can be found in Appendix~\ref{app:chem}. Photochemistry (e.g.\ H$_{2}$ photodissociation and H photoionisation) plays a central role in regulating the chemical composition of the ISM and was modelled in the simulations using the \sweep RT module, as discussed in Sect.~\ref{sect:sweep}.

To model the thermal evolution of the gas, we followed an approach common in the literature and used operator splitting to account for the effects of radiative and chemical heating and cooling separately from dynamical effects such as adiabatic compression and expansion or dissipation in shocks. The latter effects were handled by \arepo's hydrodynamical solver, as described in \citet{Springel2010}. To model the radiative and chemical effects, we used a cooling function originally developed by \citet{glover10} and \cite{gc12}, and most recently presented in \citet{mackey19}. In Appendix~\ref{app:cool}, we briefly introduce the main processes included in this cooling function and summarise the changes made compared to the version included in \citet{mackey19}.

The chemical rate equations and thermal energy equation form a set of coupled ordinary differential equations and were solved in parallel using the DVODE solver \citep{dvode}. As in \citetalias{Petersson2025}, a temperature floor of 20~K was imposed to avoid numerical instabilities occasionally arising due to strong adiabatic cooling of gas cells close to the resolution limit.

\subsection{Radiative transfer}
\label{sect:sweep}
We modelled the transport of UV and X-ray photons using the \sweep RT module \citep{peter23}. \sweep is a discrete ordinates method for efficiently solving the RT equation on an unstructured grid with the infinite speed of light approximation using a series of transport sweeps. A detailed discussion of the algorithm along with a series of tests can be found in \citet{peter23}. However, for simplicity, the version of \sweep presented there and used in our previous set of simulations used only a single energy bin to represent ionising photons. In our new set of simulations, we have extended \sweep to handle multiple energy bins. We therefore briefly discuss here the details of this extension of the algorithm, and refer the reader to \citet{peter23} for all remaining details.

We modelled the UV portion of the spectrum with five energy bins, summarised in Table~\ref{tab:energy_bins}. 
\begin{table}
    \centering
    \caption{List of UV and X-ray energy bins and their associated photochemical processes.}
    \begin{tabular}{llccccc}
        \hline\hline
        Bin & Energy [eV] & Dust & H$_{2}^{\rm dis}$ & H$_{2}^{\rm ion}$ & H & He \\
        \hline
        \multicolumn{2}{l}{\textbf{UV radiation:}} & & & & & \\
        1 & 5.6--11.2 & \checkmark & --- & --- & --- & --- \\
        2 & 11.2--13.6 & \checkmark & \checkmark & --- & --- &  --- \\
        3 & 13.6--15.2 & \checkmark &  \checkmark & --- & \checkmark & --- \\
        4 & 15.2--24.6 & \checkmark & --- & \checkmark & \checkmark & --- \\
        5 & 24.6--100 & \checkmark & --- & \checkmark & \checkmark & \checkmark \\ \hline
        \multicolumn{2}{l}{\textbf{X-ray radiation:}} & & & & & \\
        6 & $10^2$--... & \checkmark & --- & \checkmark & \checkmark & \checkmark \\
        5+$N_\text{X}$ & ...--$10^4$ & \checkmark & --- & \checkmark & \checkmark & \checkmark \\
        \hline
    \end{tabular}
    \label{tab:energy_bins}
\end{table}
Photons in the lowest energy bin directly heat the dust and also indirectly heat the gas via the photoelectric effect, but leave the gas chemistry unaltered. At higher photon energies, various photochemical processes become possible: H$_{2}$ photodissociation above 11.2~eV, H photoionisation above 13.6~eV, H$_{2}$ photoionisation above 15.2~eV and He photoionisation above 24.6~eV. In all energy bins, the absorption of photons also exerts a direct radiative pressure on the gas that we account for in all of our simulations.

To model absorption by dust, we adopted bin-averaged cross-sections based on \citet{draine03a}, multiplied by the local value of the dust-to-gas ratio -- assumed to be constant at $10^{-3}$ \citep[corresponding to 10~\% of what is inferred at solar metallicity; see e.g.][]{Ferriere2001}. For the purpose of averaging the cross-sections, we assumed that the source of the photons is a black body with an effective temperature of $10^{5}$~K. This is an appropriate choice for emission from massive metal-free Pop.~III stars but is approximately 0.2~dex too high for massive Pop.~II stars \citep{schaerer02}. However, our adopted cross-sections have little sensitivity to this choice and would differ by no more than a few percent if we were to adopt the Pop.~II value.

To model the absorption of Lyman-Werner photons in the 11.2--13.6~eV energy bin, we followed \citet{jaura20} and adopted a frequency-independent cross-section of $\sigma_{\rm H_{2}} = 1.96 \times 10^{-17} \: {\rm cm^{2}}$. We also assumed, following \citet{db96}, that 87~\% of absorptions are followed by radiative de-excitation to a bound state of H$_{2}$, while the remaining 13~\% result in dissociation. We do not account for the fact that the effective H$_{2}$ photodissociation cross-section decreases as the H$_{2}$ column density increases owing to H$_{2}$ self-shielding. Therefore, although we recover the correct behaviour in the optically thin limit, we underestimate the attenuation of the photodissociation rate at low H$_{2}$ column densities and overestimate it at high H$_{2}$ column densities. To mitigate this, we only allowed \sweep to advect photons in the Lyman-Werner band (i.e.\ no absorption or attenuation), and instead used the \treecol algorithm \citep{Clark2012} to account for self-shielding effects based on the local advection of photons in each gas cell.

To model the photoionisation of H, He and H$_{2}$ by higher energy UV photons, we adopted bin-averaged cross-sections computed using values from \citet{osterbrock89}, \citet{verner96}, and \citet{liu12}, respectively. Again, for the purposes of computing these cross-sections we assumed an illuminating source that is a $10^{5}$~K black body. 

For all five UV energy bins, we also calculated the rate at which gas and dust are heated by the absorption of UV photons. For heating due to the photoionisation of H, He or H$_{2}$, we simply computed the mean energy deposited per photoionisation, using the same cross-section data and source spectrum as assumed when computing the photoionisation rates (described in Sect.~\ref{sect:star_formation_stellar_feedback} below). The heating rates for each process then followed straightforwardly by multiplying the mean energy by the corresponding photoionisation rate. For heating due to H$_{2}$ dissociation and UV pumping of excited vibrational levels, we followed \citet{burton90}. Finally, to model heating due to the photoelectric effect, we first computed the total rate at which radiative energy is absorbed by dust and then multiplied this by the photoelectric heating efficiency, $\epsilon_{\rm pe}$, to compute the heating rate of the gas. Our expression for $\epsilon_{\rm pe}$ is taken from \citet{wolfire03}, and accounts for the dependence of the efficiency on the electron number density and temperature of the gas.

Note that our treatments of dust absorption and photoelectric heating both assume certain grain properties (e.g.\ composition, size distribution) that are similar to those in the local ISM, with the only free parameter being the amount of dust, quantified by the dust-to-gas ratio. In practice, this is probably not a good approximation for high-redshift galaxies \citep[see e.g.][]{narayanan25}, and hence is a limitation of our current treatment that we plan to address in future work.

Finally, in addition to the impact of UV photons, we also accounted for photoionisation and heating due to X-rays (also outlined in Table~\ref{tab:energy_bins}), using a set of $N_{\rm X}$ energy bins logarithmically spaced between a minimum energy of 100~eV and a maximum energy of 10~keV. We modelled X-ray absorption due to H, He, H$_{2}$, metals and dust, and also accounted for the effects of secondary ionisation when computing the ionisation and heating rates. Full details of our treatment for X-rays can be found in Appendix~\ref{sec:xray}. In choosing an appropriate value for $N_{\rm X}$ to use in our production runs, we had to strike a balance between accuracy (better with higher $N_{\rm X}$) and computational efficiency (better with lower $N_{\rm X}$). By simply exploring different values of $N_{\rm X}$, we found that for our current application, setting $N_{\rm X} = 4$ gives the best balance between these two competing priorities -- while keeping the growth of the IMBH and the impact of X-ray radiation on ISM properties sufficiently converged (see Appendix~\ref{app:xraybins} for more details).

\subsection{Star formation and stellar feedback}
\label{sect:star_formation_stellar_feedback}
Our star formation prescription is based on the star particle approach by \citet{Goller2025}, and is identical to the one applied in \citetalias{Petersson2025}. In brief, for an active gas cell to be star-forming, its mass, $M_\text{cell}$, has to exceed its local Jeans mass, $M_\text{J}$, divided by a factor $N$, that is: $M_\text{cell} > M_\text{J}/N$, where $N=8$ to reduce `artificial fragmentation' \citep{Truelove1997}. The probability to form a star particle is then proportional to the local star formation rate (SFR) of the active star-forming gas cell: $\dot{M}_\text{SFR} = \epsilon_\text{ff} M_\text{cell} / t_\text{ff}$, where $\epsilon_\text{ff} = 0.01$ is the local star formation efficiency per free-fall time and $t_\text{ff} = \sqrt{(3\pi)/(32G\rho)}$ is the free-fall time for a gas cell with a mass density $\rho$. In case a star particle is formed, it is immediately populated by individual massive stars $(8 < M_\star < 120 \Msol)$ using the stochastic sampling method of \cite{Sormani2017} following a Kroupa initial mass function \citep[IMF;][]{Kroupa2001}, which over time ensures that we on average always recover the full IMF.

We adopted the same stellar feedback processes as in \citetalias{Petersson2025}, but with some modifications as highlighted below. First, we allowed for individually sampled OB stars to inject ionising UV photons into the simulation domain using \sweep (see Sect.~\ref{sect:sweep}). Instead of a single energy bin for energies above 13.6~eV used in \citetalias{Petersson2025}, we adopted in this work three energy bins between 13.6 and 100~eV to model the ionising radiation from OB stars (see Table~\ref{tab:energy_bins} for the exact energy ranges). Assuming a black body, we estimated the rate at which ionising photons are produced in each energy bin from each individually sampled O/B star, using the metallicity dependent surface temperatures and stellar radii of \cite{Bruzual2003} and the stellar population synthesis model of \cite{Gutkin2016} and Charlot \& Bruzual (in~prep.). We assumed that any contributions from main-sequence stars to the X-ray bins are negligible. We also did not account for any X-ray contributions from stellar-mass compact objects (e.g.\ high-mass X-ray binaries), which we expect to be small in comparison to the AGN contribution \citep[see e.g.][]{Lecroq2024}. In contrast to \citetalias{Petersson2025} -- in which we assumed a spatially constant background interstellar radiation field (ISRF) at 10~\% of the solar neighbourhood value \citep{Draine1978} -- we used in this work the newly developed non-ionising UV energy bins at 5.6--11.2 and 11.2--13.6~eV in \sweep to self-consistently model the ISRF produced by OB stars. To avoid the ISRF dropping to unrealistically low values in the outskirts of the low-mass galaxy (where OB stars might be sparse), the strength of the ISRF is not allowed to fall below the cosmic UV background inferred at redshift zero \citep{Haardt2012}. As in \citetalias{Petersson2025}, we also assumed a spatially uniform and constant cosmic-ray ionisation rate of $\zeta_\text{H} = 3 \times 10^{-18} \ \text{s}^{-1}$ \citep[equivalent to 10~\% of the value inferred in the solar neighbourhood; see e.g.][]{indriolo26} in all of our simulations. Lastly, we allowed individually sampled massive stars $(M_\star > 8 \Msol)$ to explode as type II supernovae (SNII) at the end of their stellar lifetimes \citep[acquired from Table 25.6 in][]{Maeder2009} using the model of \citet{Tress2020}, which has been updated and is most recently described by \citet{Tress2026}. In the event of a SNII explosion, a total of $10^{51} \erg$ is injected in the form of thermal energy into the nearest neighbouring gas cells of the SNII host star particle and its closest gas cell, provided that the radius of the blast wave at the end of its Sedov-Taylor phase is resolved. In dense regions where this may not be the case, the SNII explosion is modelled in a momentum-conserving way at the end of its snow-plow phase \citep{Gatto2017}, with an equivalent amount of kinetic energy injected instead of thermal energy \citep[which would have been instantly radiated away and hence not able to generate a SNII blast wave; see e.g.][]{Kim2015}. For more details on our SNII feedback prescription, we refer the reader to \citet{Tress2026} and references therein.

\subsection{Black hole physics}
\label{sect:black_hole_physics}
Our BH gas accretion model is already described in \citetalias{Petersson2025}. Thus, we only summarise the main assumptions of our model in the section below. How we model AGN radiation from the central IMBH is outlined in Sect.~\ref{sect:agn_rad_model}.

\subsubsection{Gas accretion model}
\label{sect:accretion_model}
The central IMBH is allowed to accrete mass from nearby gas cells as a collisionless sink particle, but only if the gas cells fulfil the following set of accretion criteria: 
\begin{enumerate}
    \item Their coordinates are inside the accretion radius, $r_\text{acc}$, of the IMBH.
    \item They are gravitationally bound to the IMBH, i.e.\ the gravitational binding energy is higher than the sum of the kinetic and thermal energy.
    \item They have a converging flow onto the IMBH, i.e.\ the divergence of the velocity and acceleration vectors are less than zero.
\end{enumerate}
In all of our simulations, we set $r_\text{acc} = 1 \pc$. When at least one gas cell fulfils the accretion criteria during a given timestep, the infalling gas accretion rate onto the IMBH is estimated as
\begin{equation}
    \dot{M}_\text{in} = 4\pi r_\text{acc}^2 \langle\rho\rangle\langle v_r\rangle,
\end{equation}
where $\langle\rho\rangle$ and $\langle v_r\rangle$ are the mean density and the mass-weighted mean radial velocity, respectively, of all the gas cells fulfilling the accretion criteria. Based on this, mass is then skimmed from individual gas cells proportionally to their initial masses (but capped at 90~\% to avoid accreting all gas in a cell). To minimise the risk of unphysical gas ejections from the accretion region, $r<r_\text{acc}$, occasionally arising when the density difference between gas cells is artificially high after an accretion event, we decided to smooth the density of all the newly skimmed gas cells to an average value after each accretion event in all of our simulations.

Whenever the IMBH gas accretion rate, $\dot{M}_\text{BH}$, is sufficiently high, the gas accretion flow onto the IMBH is expected to be in the radiatively efficient regime, and evolve through a geometrically thin and optically thick accretion disc. We set our IMBH to be in the radiatively efficient regime when $\dot{M}_\text{BH}$ is above 2~\% of the Eddington accretion rate, $\dot{M}_\text{Edd}$, defined as
\begin{equation}
    \dot{M}_\text{Edd} = \frac{4\pi G M_\text{BH} m_\text{p}}{\epsilon_\text{r}\sigma_\text{T} c},
    \label{eq:edd_acc_rate}
\end{equation}
where $M_\text{BH}$ is the mass of the IMBH, $\epsilon_\text{r}$ is the radiative efficiency, $G$ is the gravitational constant, $m_\text{p}$ is the mass of a proton, $\sigma_\text{T}$ is the Thomson cross-section, and $c$ is the speed of light. We assumed $\epsilon_\text{r} = 0.1$ in all of our simulations. To account for time-lag effects expected to arise when considering a geometrically thin accretion disc, we let newly skimmed gas in the radiatively efficient regime evolve on a sub-grid level using the following prescription \citep[inspired by the approach of][]{Ciotti2012, Yuan2018}. First, we store the newly skimmed gas in a reservoir, from which gas is allowed to fall onto and fuel the sub-grid accretion disc on a free-fall timescale. We then let this disc fuel the IMBH on a viscous timescale, representing the time-lag induced by the loss of angular momentum due to viscous forces in the disc, defined as \citep{Kato2008}:
\begin{equation}
    \tau_\text{vis} \approx 1.2 \times 10^6~\text{yr}~\left(\frac{\alpha}{0.1}\right)^{-1} \left(\frac{r_\text{circ}}{100~R_s}\right)^{7/2} \left(\frac{M_\text{BH}}{10^9~\text{M}_\odot}\right),
    \label{eq:viscous_timescale}
\end{equation}
where $\alpha=0.1$ is the viscosity parameter \citep{Shakura1973}, $R_s$ is the Schwarzschild radius $(R_s\equiv 2GM_\text{BH}/c^2)$, and $r_\text{circ}$ is the circularisation radius of the sub-grid accretion disc. Newly skimmed gas with high angular momentum is expected to have a high $r_\text{circ}$ value, and hence take longer to be accreted onto the IMBH \citep[see e.g.][]{RosasGuevara2015}. Thus, to account for the angular momentum of the newly skimmed gas, $r_\text{circ}$ is updated after each accretion event by taking the mass-weighted mean value of $r_\text{circ}$ of the newly skimmed gas and the sub-grid accretion disc (in case it already exists), as the new value for $r_\text{circ}$ in Eq.~(\ref{eq:viscous_timescale}). We note that in the calculation of $r_\text{circ}$ for the newly skimmed gas, we assumed an angular momentum transport efficiency of 10~\% per free-fall time from $r_\text{acc}$ down to $r_\text{circ}$ \citepalias[for more details on this, see Appendix~A in][]{Petersson2025}. Since no mass loss due to AGN winds was considered in this work, the final IMBH gas accretion rate is given by
\begin{equation}
    \dot{M}_\text{BH} = \frac{M_\text{disc}}{\tau_\text{vis}},    
\end{equation}
where $M_\text{disc}$ is the mass of the sub-grid accretion disc. 

For the radiatively inefficient regime, in other words, when the IMBH accretes less than 2~\% of its Eddington limit, the gas accretion flow is expected to be geometrically thick, optically thin, and advection-dominated, with no well-defined circularisation radius \citep{Bu2014}. The timescale(s) related to accretion are also expected to be very short \citep[at least compared to the viscous timescale in the radiatively efficient regime; see e.g.][]{Narayan1995}. Thus, no time-lag effects in the radiatively inefficient regime are considered, and instead, the newly skimmed gas is directly accreted onto the IMBH. We want to emphasise that it is the maximum value of the infalling gas accretion rate and the instantaneous IMBH gas accretion rate that determines which regime the newly skimmed gas evolves according to, i.e.\ if $\text{max}(\dot{M}_\text{in},~\dot{M}_\text{BH}) > 0.02 \, \dot{M}_\text{Edd}$, it follows our sub-grid prescription for the radiatively efficient regime; otherwise, it follows our assumption of direct accretion in the radiatively inefficient regime. Finally, we note that the same geometrical refinement strategy around the IMBH as in \citetalias{Petersson2025} was applied to all of our simulations, in other words, we ensured that the accretion region ($r < r_\text{acc}$) of the central IMBH on average always was populated a few tens of gas cells.

\subsubsection{AGN radiation model}
\label{sect:agn_rad_model}
\begin{figure}
    \centering
    \includegraphics[width=\hsize]{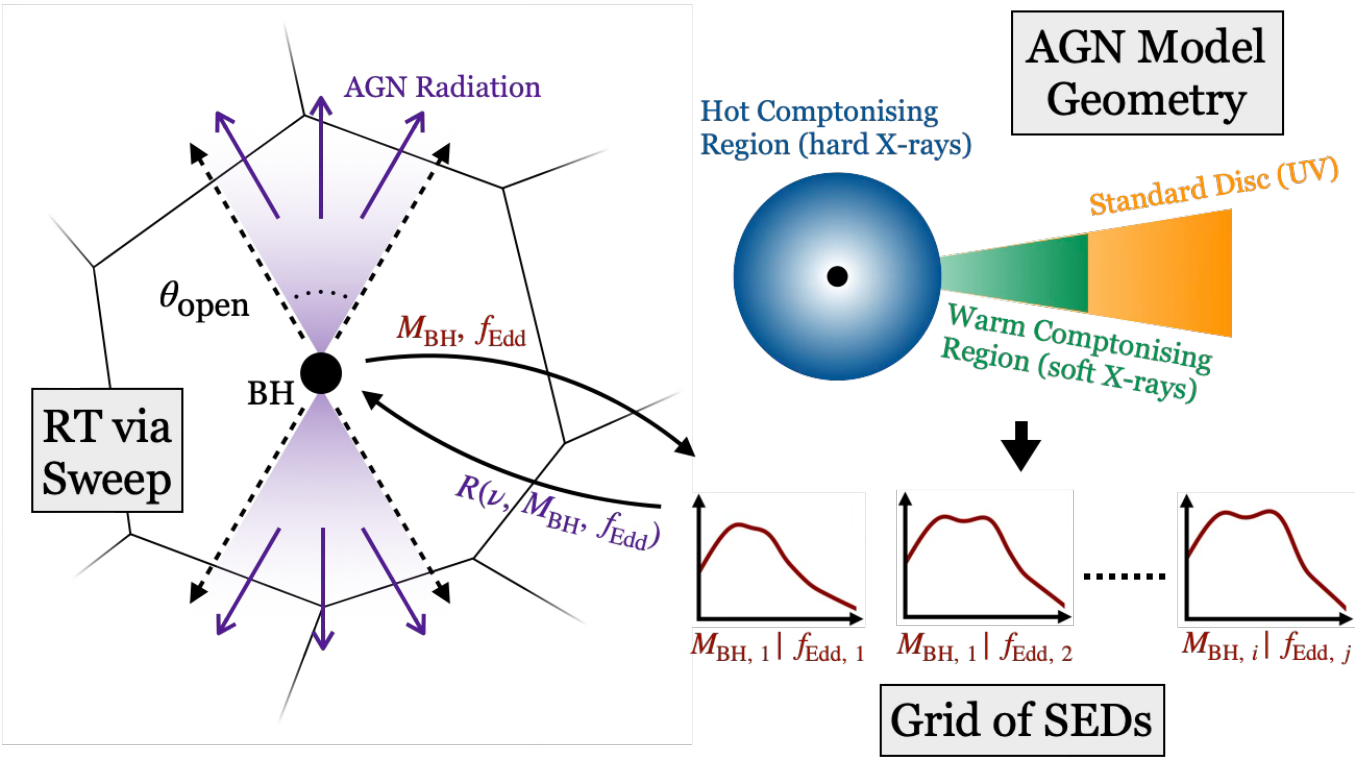}
    \caption{Sketch of our AGN radiation model, as described in Sect.~\ref{sect:agn_rad_model}.}
    \label{fig:agn_rad_model_sketch}
\end{figure}
A sketch illustrating our AGN radiation model can be found in Fig.~\ref{fig:agn_rad_model_sketch}. For \sweep to solve the radiation transport from the central IMBH (purple arrows in Fig.~\ref{fig:agn_rad_model_sketch}), a rate of injected photons per unit time in each frequency bin, $R(\nu)$, has to be provided to the module before each sweep of the simulation domain. Based on the mass and Eddington ratio, $f_\text{Edd} \equiv \dot{M}_\text{BH} / \dot{M}_\text{Edd}$, of the IMBH, we retrieved on each timestep the expected photon rate per frequency bin using a grid of SEDs (see the bottom right side of Fig.~\ref{fig:agn_rad_model_sketch}). The generated SEDs are briefly described below. For more details, we refer the reader to \citet{Plat2026}, whose set-up is identical to ours.

\begin{figure}
    \centering
    \includegraphics[width=\hsize]{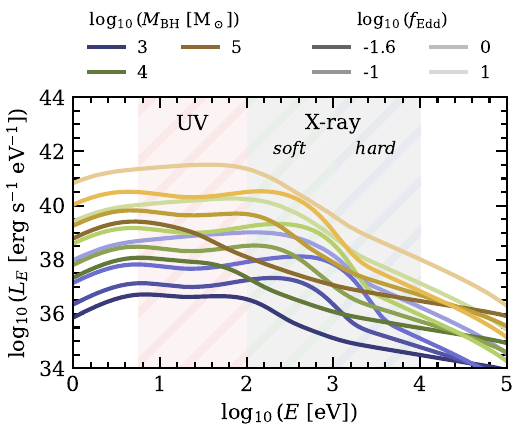}
    \caption{A sub-sample of the grid of SEDs for the AGN radiation in our simulations. The curves show how the luminosity per unit energy, as a function of the photon energy, changes with BH mass (different colours) and Eddington ratio (dark to light colours). The shaded areas correspond to the UV (red) and X-ray (grey) regimes in which we track the radiation transport via on-the-fly RT using \sweep (see Sect.~\ref{sect:sweep} for more details). The X-ray regime is the combination of soft and hard X-rays (green and blue dashed lines, respectively) from the warm and hot Comptonising regions, as illustrated in Fig.~\ref{fig:agn_rad_model_sketch}.}
    \label{fig:demo_seds}
\end{figure}
To model the SED of an IMBH of a given mass in the sub-Eddington regime ($f_\text{Edd} \leq 1$), we used the relativistic ray-tracing module \relqso in \citet{Hagen2023} to account for the emission of a BH accretion disc. Three components were assumed to compose the total emission: an outer standard geometrically thin and optically thick disc producing UV photons (5.6--100~eV), an inner hot Comptonising region generating hard X-rays above 1~keV, and an intermediate warm Comptonising region producing soft X-rays between $\sim$0.1--$1 \keV$ (coloured orange, blue, and green, respectively, in the AGN model geometry in Fig.~\ref{fig:agn_rad_model_sketch}). The \relqso module is a simplified version of \relagn \citep{Hagen2023}, in which several free parameters are fixed following the prescriptions of \citet{Kubota2018}, including the assumption that the power dissipated in the hot corona is 2~\% of the Eddington luminosity. Also, we assumed the IMBH to have zero spin\footnote{In fact, we track the total amount of angular momentum accreted by the IMBH sink particle (and its sub-grid accretion disc), but lack at the moment a dedicated model for the angular momentum transport down to the IMBH, which is needed to infer its spin. However, we plan to include such a prescription, similar to \citet{Fiacconi2018}, in future work.} and that the inclination angle\footnote{We note that this is an important assumption in our AGN radiation model. In principle, we could utilise \sweep's directional bins to parameterise our grid of SEDs as a function of inclination angle (besides BH mass and accretion rate), but this goes beyond the scope of this study, and we instead defer this to future work.} for the total emission is $45^{\circ}$ from the $z$-axis (with respect to the accretion disc in the $x$-$y$ plane). Based on this, we generated a grid of SEDs only as a function of $M_\text{BH}$ and $f_\text{Edd}$. In the super-Eddington regime ($f_\text{Edd} > 1$), the outer standard disc is expected to be replaced by a slim disc, in which the radial gradient of emissivity is less steep compared to a standard disc. To account for this difference in the total emission, we used the \agnslim model by \citet{Kubota2019}. However, similarly as we did for \relqso, to make \agnslim rely on only $M_\text{BH}$ and $f_\text{Edd}$, a set of free parameters had to be fixed. For simplicity, we assumed the recommended fiducial values: $\Gamma_\text{warm} = 2.7$, $kT_\text{e, warm} = 0.2\keV$, $r_\text{warm} = 20$, $\Gamma_\text{hot} = 2.4$, $kT_\text{e, hot} = 100\keV$ and $r_\text{hot} = 10$ \citep[for more details, see][]{Kubota2019}. In total, we generated 36 unique SEDs for the following IMBH masses: $\log_{10}(M_\text{BH}~[\text{M}_\odot]) =$ [3, 4, 5, 6] and Eddington ratios: $\log_{10}(f_\text{Edd}) =$ [-1.6, -1.3, -1.0, -0.7, -0.3, 0.0, 0.3, 0.7, 1.0], and performed bilinear interpolations between the SEDs during the simulations whenever $M_\text{BH}$ and/or $f_\text{Edd}$ fell in between two tabulated values. A sub-sample of the SEDs demonstrating how the AGN luminosity and shape of the SED change with $M_\text{BH}$ (different colours) and $f_\text{Edd}$ (dark to light colours) are shown in Fig.~\ref{fig:demo_seds}.

With the current implementation of \sweep, transport sweeps are only performed on synchronisation timesteps in \arepo. We therefore stored the maximum photon rate per frequency bin obtained from our grid of SEDs between synchronisation timesteps, and used this at the next transport sweep in our simulations to make sure to not miss any radiation output from the central AGN. Because of this constraint, we also had to limit the maximum timestep\footnote{Lowering the global timestep further would dramatically increase the computational cost of our simulations. By re-simulating an accretion event for a few millions of years we found that the growth of the central IMBH is only reduced by a maximum factor of a few tens of percent. Thus, we do not expect the current timestep for transport sweeps to have any qualitative effects on our results.} of our simulations to $10^4 \yr$.

Once the IMBH injects photons into the simulation domain, we can choose to inject the radiation in a certain direction with an opening angle, $\theta_\text{open}$ (see the left side of Fig.~\ref{fig:agn_rad_model_sketch}), to mimic the absorption of an unresolved dusty torus. The direction is determined via a running mass-weighted mean value of the specific angular momentum, $\langle \vec{J}_\text{dir}\rangle$, of the newly skimmed gas and the already existing sub-grid accretion disc:
\begin{equation}
    \langle\vec{J}_\text{dir}\rangle = \frac{M_\text{disc} \langle\vec{J}_\text{dir}\rangle + M_\text{in} \vec{J}_\text{in}}{M_\text{disc} + M_\text{in}},
\end{equation}
where $M_\text{in}$ and $\vec{J}_\text{in}$ are the total mass and angular momentum of the newly skimmed gas, respectively. We note that this approach does not allow us to track in detail the spin of the sub-grid accretion disc and the IMBH, but instead only enables us to follow the general directionality of the gas accretion flow. For an opening angle $\theta_\text{open} < 180^{\circ}$ (i.e. non-isotropic), the photon rate in each frequency bin is reduced by a factor: $180^{\circ}/\theta_\text{open}$, i.e.\ for an opening angle of $\theta_\text{open} = 90^{\circ}$ the total photon rate is reduced by a factor of two. The missing photons are assumed to be absorbed by an unresolved dusty torus and re-radiated in the infrared (not tracked in this work but planned to be included in the future). We can also assume that a fraction of the AGN emission is absorbed by an unresolved broad-line region (BLR). In all of our simulations where AGN radiation is included, we assumed a covering factor of 20~\% for the BLR, thus, only 80~\% of the AGN emission was allowed to propagate further into the simulation domain. For simplicity, this was applied to all frequency bins, including the non-ionising energy bins.

\begin{figure}
    \centering
    \includegraphics[width=\hsize]{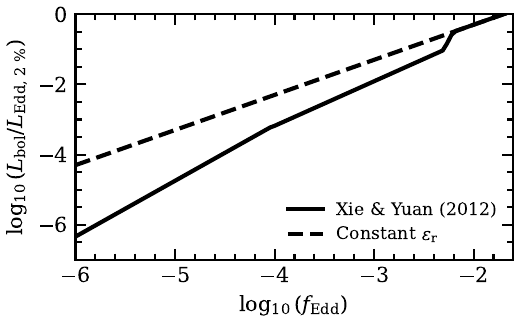}
    \caption{Fraction of bolometric AGN luminosity with respect to the AGN luminosity at 2~\% of the Eddington limit, as a function of Eddington ratio, assuming a change in the radiative efficiency according to the piecewise power-law by \citet{Xie2012} (solid line), compared to a constant radiative efficiency at all Eddington ratios (e.g. $\epsilon_\text{r, hot} = \epsilon_\text{r} = 0.1$; dashed line).}
    \label{fig:agn_luminosity_scaling}
\end{figure}
Lastly, we note that for all simulations presented in this work, no hard switch for turning off the AGN radiation at low Eddington ratios ($\log_{10}(f_\text{Edd}) < -1.6$) was applied. Instead, we extrapolated the expected photon rate in each frequency bin towards lower Eddington ratios, based on the theoretical decrease of the radiative efficiency in a hot accretion flow \citep[for a review, see e.g.][]{Yuan2014}. Assuming that the bolometric luminosity of an AGN, $L_\text{bol}$, is proportional to the radiative efficiency at all Eddington ratios, we find that:
\begin{equation}
    \frac{L_\text{bol}}{L_\text{Edd, 2~\%}} = \frac{\epsilon_\text{r, hot}}{\epsilon_\text{r}} \frac{\dot{M}_\text{BH}}{\dot{M}_\text{Edd, 2~\%}},
    \label{eq:scale_rad_at_low_edd}
\end{equation}
where $L_\text{Edd, 2~\%}$ and $\dot{M}_\text{Edd, 2~\%}$ are the luminosity and accretion rate, respectively, of the IMBH at 2~\% of its Eddington limit, and $\epsilon_\text{r}$ is the radiative efficiency for a cold accretion flow, i.e.\ the same as we assumed for Eq.~(\ref{eq:edd_acc_rate}): $\epsilon_\text{r} = 0.1$. \citet{Xie2012} explored numerically how the radiative efficiency in a hot accretion flow, $\epsilon_\text{r, hot}$, varies depending on the accretion rate of a BH. Using their derived piecewise power-law:
\begin{equation}
    \epsilon_\text{r, hot} (\dot{M}_\text{BH}) = \epsilon_0 \left(\frac{\dot{M}_\text{BH}}{0.1L_\text{Edd}/c^2}\right)^a,
\end{equation}
where $\epsilon_0$\footnote{The values for $\epsilon_0$ have been normalised to be equal to $\epsilon_\text{r}$ as we get close to $\dot{M}_\text{BH} / \dot{M}_\text{Edd} = 0.02$, similarly as in \citet{Yuan2018}.} and $a$ are determined by
\begin{equation}
    (\epsilon_0, a) = 
    \begin{cases}
        (0.2, 0.59), & \dot{M}_\text{BH} / \dot{M}_\text{Edd} \lesssim 9.4 \times 10^{-5} \\
        (0.045, 0.27), & 9.4 \times 10^{-5} \lesssim \dot{M}_\text{BH} / \dot{M}_\text{Edd} \lesssim 5.0\times 10^{-3} \\
        (0.88, 4.35), & 5.0 \times 10^{-3} \lesssim \dot{M}_\text{BH} / \dot{M}_\text{Edd} \lesssim 6.6\times 10^{-3} \\
        (0.1, 0), & \dot{M}_\text{BH} / \dot{M}_\text{Edd} \gtrsim 6.6 \times 10^{-3},  \\
    \end{cases}
    \label{eq:values_of_e0_a}
\end{equation}
we can scale the total emission from the IMBH when $\log_{10}(f_\text{Edd}) < -1.6$ by a factor $L_\text{bol} / L_\text{Edd, 2~\%}$ according to Eqs.~(\ref{eq:scale_rad_at_low_edd}-\ref{eq:values_of_e0_a}). However, this also assumes that the shape of the SED does not change from $\log_{10}(f_\text{Edd}) = -1.6$ towards lower Eddington ratios, since our grid of SEDs does not cover this regime. This leaves an uncertainty in our current implementation (discussed further in Sect.~\ref{sect:caveats}), which is something we aim to address in future work. In Fig.~\ref{fig:agn_luminosity_scaling}, we show how this scaling differs from assuming a constant radiative efficiency (e.g. $\epsilon_\text{r, hot} = \epsilon_\text{r} = 0.1$) at low Eddington ratios. A constant radiative efficiency can significantly overestimate the AGN luminosity by up to two orders of magnitude at very low Eddington ratios, which highlights the need for considering the expected change of the radiative efficiency in a hot accretion flow.

\begin{figure*}
    \centering
    \includegraphics[width=17cm]{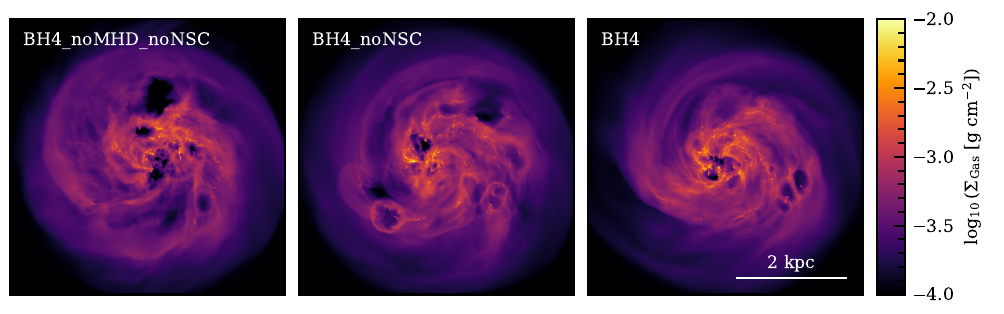}
    \caption{Gas column density in the low-mass galaxy IC of our \texttt{ENVIRONMENT} simulations in Table~\ref{tab:simulation_suite}. For the \texttt{AGN\_RADIATION} simulations, we use the IC of the \texttt{BH4} simulation, i.e.\ the low-mass galaxy IC with magnetic fields and an NSC included.}
    \label{fig:initial_conditions}
\end{figure*}

\subsection{Initial conditions}
\label{sect:initial_conditions}
The initial conditions (IC) for our low-mass galaxy were generated in isolation using the multi-component galaxy model in \pnbody \citep{Revaz2013}. Parameters were chosen in such a way that the physical properties of the low-mass galaxy are in broad agreement with the IC in \citetalias{Petersson2025}, but with some modifications as discussed below. A complete list of the obtained physical properties, with numerical details of the mass resolution and gravitational softening length of the particles making up each component, can be found in Table~\ref{tab:physicalprop_ic} of Appendix~\ref{app:physicalprop_ic}. The system is composed of the following: a DM halo, an initial stellar disc, and a gaseous disc. We sampled the DM halo according to a generic two-slope density profile:
\begin{equation}
    \label{eq:dm_profile}
    \rho(r) = \frac{\rho_s}{(r/r_s)^\alpha (1 + r/r_s)^{(\beta - \alpha)}},
\end{equation}
where $\rho_s$ is the scale density and $r_s$ is the scale radius, which is related to the more commonly adopted concentration parameter $c=r_{200}/r_s$, with $r_{200}$ being the radius at which the DM density is 200 times the critical density of the Universe. Both $\alpha$ and $\beta$ are adjustable parameters. To make Eq.~(\ref{eq:dm_profile}) equivalent to an NFW density profile \citep{Navarro1996}, we assumed $\alpha = 1$ and $\beta = 3$. When generating the IC, DM particles were sampled at a $500 \Msol$ resolution, assuming a total halo mass of $2 \times 10^{10} \Msol$, and a concentration parameter of $c=15$. The initial stellar disc was sampled at a $20 \Msol$ resolution according to an exponential density profile, while the gaseous disc instead followed a Miyamoto–Nagai (MN) disc profile \citep{Miyamoto1975}:
\begin{equation}
    \label{eq:gas_disc_profile}
    \rho(r, z) = \frac{M_\text{MN} h_z^2}{4\pi} \frac{h_r r^2 + \left(h_r + 3\sqrt{z^2 + h_z^2}\right)\left(h_r + \sqrt{z^2 + h_z^2}\right)^2}{\left[r^2 + \left(h_r + \sqrt{z^2 + h_z^2} \right)^2 \right]^{5/2} \left( z^2 + h_z^2\right)^{3/2}},
\end{equation}
where $h_r$ and $h_z$ are the radial and vertical scale lengths, respectively, and $M_\text{MN}$ is the total mass of the MN disc. For the extreme cases when $h_r = 0$ or $h_z = 0$, Eq.~(\ref{eq:gas_disc_profile}) reduces to a spherical Plummer distribution (in spherical coordinates) or an infinitely thin Kuzmin disc, respectively. This makes the MN disc profile a flexible choice, allowing us in future studies to explore various low-mass galaxy morphologies. That said, to stay consistent with \citetalias{Petersson2025} for this study, we selected $h_r = 1.66 \kpc$ in order to obtain a similar initial gas surface density at the centre of our low-mass galaxy. We assigned the stellar and gaseous discs initial masses of $2.7\times 10^7 \Msol$ and $5.3 \times 10^7 \Msol$, respectively. Thus, the gas fraction of our system is approximately 66~\%. The relatively small amount of baryonic mass with respect to the DM halo is in agreement with abundance matching results \citep{Moster2013}. When generating the IC, the low-mass galaxy was placed in the centre of a box with a side length of 150~kpc, filled with an ambient gaseous medium of $10^{-30} \gpccm$. We then manually added a $10^4 \Msol$ IMBH to the geometrical centre of the low-mass galaxy.

\begin{table*}
    \centering
    \caption{Suite of simulations conducted in this work.}
    \begin{tabular}{l | c c c c c c c}
        \hline\hline
        Simulation & $M_\text{BH} \ [\text{M}_\odot]$ & $M_\text{NSC} \ [\text{M}_\odot]$ & MHD & AGN Radiation & $\theta_\text{open}$ [deg] \\ \hline
        \texttt{ENVIRONMENT} \\
        \quad\texttt{BH4\_noMHD\_noNSC} & $10^4$ & -- & -- & -- & -- \\
        \quad\texttt{BH4\_noNSC} & $10^4$ & -- & \checkmark & -- & -- \\
        \quad\texttt{BH4} & $10^4$ & $5\times 10^5$ & \checkmark & -- & -- \\ \hline
        \texttt{AGN\_RADIATION} \\
        \quad\texttt{BH4\_UV\_A180} & $10^4$ & $5\times 10^5$ & \checkmark & UV & 180 \\
        \quad\texttt{BH4\_XRAY\_A180} & $10^4$ & $5\times 10^5$ & \checkmark & X-ray & 180 \\
        \quad\texttt{BH4\_UV\_XRAY\_A180} & $10^4$ & $5\times 10^5$ & \checkmark & UV + X-ray & 180 \\ 
        \quad\texttt{BH4\_UV\_XRAY\_A90} & $10^4$ & $5\times 10^5$ & \checkmark & UV + X-ray & 90 \\
        \quad\texttt{BH3\_UV\_XRAY\_A90} & $10^3$ & $5\times 10^5$ & \checkmark & UV + X-ray & 90 \\ \hline
    \end{tabular}
    \label{tab:simulation_suite}
\end{table*}
To avoid an initial burst of star formation at the centre of the low-mass galaxy, we simulated the IC for $500 \Myr$ at a coarse target gas mass resolution of $500 \Msol$ per gas cell with reduced stellar lifetimes (by a factor of 10) for newly formed star particles to speed up the energy injection of SNII explosions into the ISM. During this initial phase, we also allowed for individually sampled massive stars to re-inject their complete stellar masses back into the ISM whenever they exploded as SNe, as well as the total mass of remaining low-mass stars whenever the last massive star of a star particle exploded. This ensured that the gas fraction of our system remained as close as possible to its initial value, regardless of the amount of star formation happening. We then simulated our system for an additional $300 \Myr$. During the first $200 \Myr$ of this period the stellar lifetimes of newly formed star particles were linearly increased back to their fiducial values (i.e.\ no reduction of stellar lifetimes). Following this 300~Myr period, we then branched our IC into three different set-ups: one with magnetic fields, another with magnetic fields and an NSC centred around the IMBH, and one unaltered. The magnetic field was uniformly initialised with a strength of $0.02 \: \mu\text{G}$ and a direction parallel to the $z$-axis, but was quickly amplified and reached an equilibrium of $|\vec{B}|\approx 0.1 - 10~\mu\text{G}$. The strength of the magnetic field remained at this level throughout all of our simulations (see Fig.~\ref{fig:magnetic_fields} in Appendix~\ref{app:additional_figures} for a visual representation of this). The NSC was generated in isolation using \texttt{pNbody}, assuming a Hernquist profile with a scale radius of 2.2~pc. The initial total mass of the NSC was set to $5 \times 10^5 \Msol$, and was sampled at $10 \Msol$ resolution by particles of an `old stellar population' (i.e.\ no young massive stars contributing to stellar feedback). The NSC was then manually added to the IC, centred on the position of the IMBH. We then continued to simulate all of the IC for $200 \Myr$, during which we gradually improved the resolution by decreasing the target gas mass to $20 \Msol$ per gas cell. At this stage, we let each IC run for an additional $250 \Myr$, without reinjection of stellar masses at SNII explosions, enough to reach a steady rate of star formation over time. An important point to note is that throughout this pre-production simulation work, no radiative feedback was included. In other words, during this period, we did not account for UV radiation from stars, or UV and X-ray radiation from the AGN. This also means that during this pre-production phase, the ISRF was not self-consistently modelled using \sweep. Instead, we used a spatially constant ISRF with a value of 10~\% of that inferred for the solar neighbourhood \citep{Draine1978}, the same as in \citetalias{Petersson2025}. The central IMBH was not allowed to accrete gas during these preliminary phases, but could dynamically evolve and gravitationally interact, e.g. with DM particles and gas cells.

\subsection{Suite of simulations}
\label{sect:suite_of_simulations}
The full suite of simulations conducted in this work is presented in Table~\ref{tab:simulation_suite}. We separate the simulations into two categories. First, in the \texttt{ENVIRONMENT} simulations we explore the influence of magnetic fields and magnetic fields plus an NSC on the growth of an initial $10^4 \Msol$ IMBH, using the three different IC generated in Sect.~\ref{sect:initial_conditions}. None of these simulations have any AGN radiation included, although all of them include radiative feedback from massive stars. The main purpose of these simulations is to create a new baseline for the simulations with AGN radiation, but also to provide context to our previous work in \citetalias{Petersson2025} in which magnetic fields and an NSC were both omitted. Secondly, in the \texttt{AGN\_RADIATION} simulations we investigate the effects of AGN UV and X-ray radiation, using the IC with magnetic fields and an NSC included, i.e.\ the IC for the \texttt{BH4} simulation. More precisely, in this category we first study the individual and cumulative impact of isotropic UV and X-ray radiation, where UV means 5.6--100~eV and X-ray corresponds to 0.1--10~keV (see Table~\ref{tab:energy_bins} for more details). We then consider an unresolved dusty torus by injecting the AGN UV and X-ray radiation in a $90^{\circ}$ opening angle (and thus reducing the total photon rate by half; see Sect.~\ref{sect:agn_rad_model}). Finally, we also explore the growth of an initial $10^3 \Msol$ IMBH -- in contrast to all other simulations in which we assumed an initial $10^4 \Msol$ IMBH -- using our fiducial set-up of AGN UV and X-ray radiation with half of the total photon rate absorbed by an unresolved dusty torus assuming an opening angle of $90^{\circ}$. This set-up uses the same IC as for the \texttt{BH4} simulation, but with the IMBH initial mass instantly reduced to $10^3 \Msol$ at the beginning of the simulation. All of our simulations were run for 350~Myr, starting from the end of the pre-processing phase discussed in the previous section. This run time is long enough to assess the impact of each physical process on the growth of the central IMBH, while keeping the computational cost of our expensive on-the-fly RT simulations at a reasonable level.

\section{Results}
\label{sect:results}
The results from our suite of simulations in Table~\ref{tab:simulation_suite} are presented as follows. In Sect.~\ref{sect:results_environment}, we show the main findings from our \texttt{ENVIRONMENT} simulations on how magnetic fields and an NSC may influence the gas accretion flow onto the central IMBH in a low-mass galaxy. We then shift our focus to the \texttt{AGN\_RADIATION} simulations, and first show the impact of AGN UV and X-ray radiation on IMBH growth in Sect.~\ref{sect:results_regulated_imbh_growth}, and later present in Sect.~\ref{sect:results_agn_radiation_and_multiphase_ism} how AGN UV and X-ray radiation affects the thermo-chemical evolution of the gas in the multi-phase ISM throughout our low-mass galaxy system.

\subsection{The influence of magnetic fields and an NSC on IMBH gas accretion}
\label{sect:results_environment}
\begin{figure}
    \centering
    \includegraphics[width=\hsize]{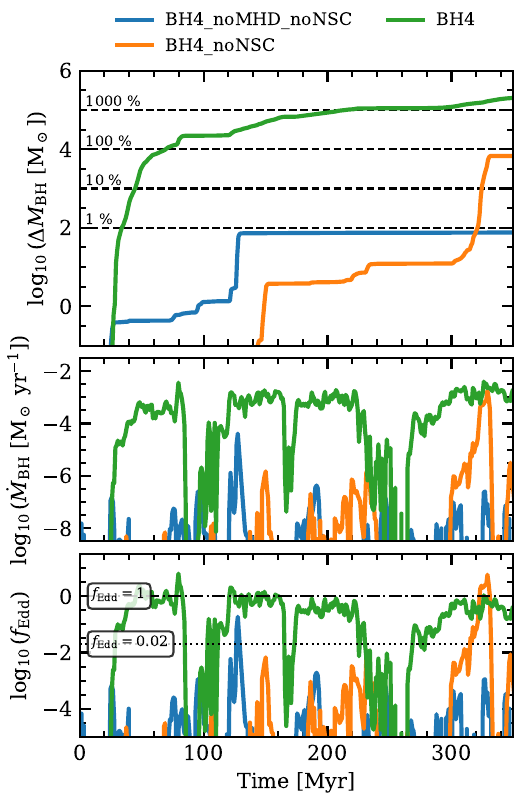}
    \caption{Amount of mass accreted over time by the central IMBH (top panel) in each of our \texttt{ENVIRONMENT} simulations (different coloured lines) in Table~\ref{tab:simulation_suite}, and the corresponding time evolution of the IMBH gas accretion rate in terms of solar masses per year (middle panel) and Eddington ratio (bottom panel). Dashed lines in the top panel indicate the percentage growth with respect to the IMBH initial mass ($10^4 \Msol$), while the dash-dotted and dotted lines in the bottom panel indicate Eddington ratios of $f_\text{Edd}=1$ and $f_\text{Edd}=0.02$, respectively.}
    \label{fig:bh_growth_environment}
\end{figure}
\begin{figure}
    \centering
    \includegraphics[width=\hsize]{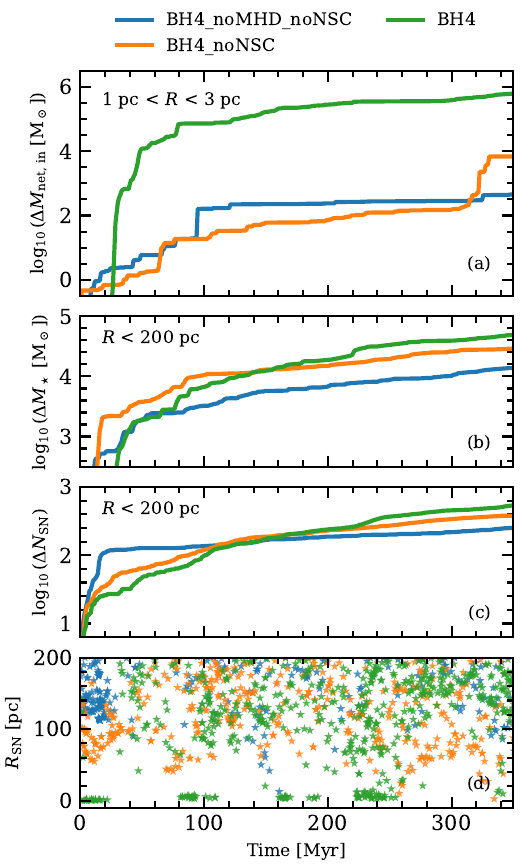}
    \caption{Panel (a): Cumulative net-inflow of gas through a spherical shell at a distance of $R=[1, 3] \pc$ from the central IMBH, as a function of time, for each of our \texttt{ENVIRONMENT} simulations (different coloured lines). Panel (b)-(c): For the same set of simulations -- cumulative amount of stars formed (panel b) and cumulative number of SNII explosions (panel c) as a function of time, inside a 200~pc radius sphere around the IMBH. Panel (d): Again for the same set of simulations -- distance to nearby SNII explosions with respect to the position of the IMBH over time. The initial sharp increase in the number of SNII explosions in the \texttt{BH4\_noMHD\_noNSC} simulation (panel c) is due to recent star formation at the end of the pre-production phase described in Sect.~\ref{sect:initial_conditions}.}
    \label{fig:netinflow_sf_sn_environment}
\end{figure}
\begin{figure*}
    \centering
    \includegraphics[width=12cm]{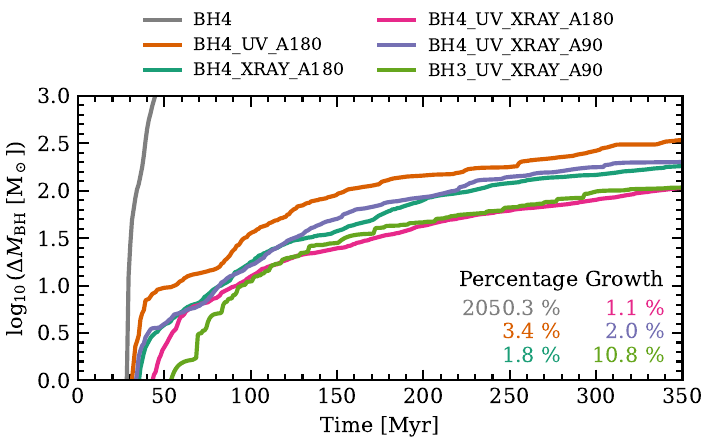}
    \caption{Amount of mass accreted over time by the IMBH in our \texttt{AGN\_RADIATION} simulations (different coloured lines) in Table~\ref{tab:simulation_suite}. For reference, the growth of the IMBH in the \texttt{BH4} simulation -- in which no AGN radiation is included -- is shown in grey. The percentage growth of each IMBH with respect to their initial masses is provided in the bottom right corner of the figure.}
    \label{fig:bh_growth_radiation}
\end{figure*}
In Fig.~\ref{fig:bh_growth_environment}, we show the amount of mass accreted over time by the initial $10^4 \Msol$ IMBH in our \texttt{ENVIRONMENT} simulations (top panel), and the corresponding time evolution of the IMBH gas accretion rate in terms of solar masses per year (middle panel) and Eddington ratio (bottom panel), $f_{\rm Edd}$. The IMBH in the simulation without magnetic fields and without an NSC (\texttt{BH4\_noMHD\_noNSC}; blue line) grows by only $\sim$1~\% of its initial mass during the simulated period, with most of the mass accreted during a brief burst of gas accretion at $t \sim 120$~Myr. This is in good agreement with our findings in \citetalias{Petersson2025} that an initial $10^4 \Msol$ IMBH struggles to grow efficiently over time due to periodic gas accretion in the radiatively inefficient regime (as a consequence of nearby SNII explosions disrupting the gas inflow). In the simulation with magnetic fields but no NSC included (\texttt{BH4\_noNSC}; orange line), the initial growth of the IMBH is lower than in the run without magnetic fields, but it ends up accreting more mass by $t = 350$~Myr due to a short phase of super-Eddington accretion close to the very end of the simulation. However, this growth is approximately two orders of magnitude lower than in the simulation with additionally including an NSC (\texttt{BH4}; green line), in which the IMBH grows by more than two orders of magnitude compared to its initial mass in just 350~Myr. This is due to several accretion episodes, each of a few tens of millions years in duration, during which the IMBH stays in the radiatively efficient regime and accretes gas at close to or above the Eddington limit.

To understand why the IMBHs grow as they do in the \texttt{ENVIRONMENT} simulations, Fig.~\ref{fig:netinflow_sf_sn_environment} shows for each simulation in Fig.~\ref{fig:bh_growth_environment} the time evolution of the cumulative net inflow of gas through a spherical shell extending from 1 to 3~pc from the IMBH (panel a), the cumulative amount and number of stars formed and SNII explosions occurring (panels b and c, respectively) within a 200~pc radius sphere centred on the IMBH, and the distance to each nearby SNII explosion with respect to the position of the IMBH (panel d). From this, it is clear that the addition of an NSC substantially increases the amount of inflowing gas onto the IMBH, contributing to its rapid growth over time. This is despite a slightly higher total amount of stars formed and more SNII explosions happening, especially in the direct vicinity of the IMBH (see green stars in panel d), whose occurrence aligns well with the time periods during which the IMBH gas accretion rate goes to zero in Fig.~\ref{fig:bh_growth_environment} for the \texttt{BH4} simulation. In other words, the (super-)Eddington accretion phases -- separated by clustered SNII explosions -- result in more efficient IMBH growth than in any simulation without an NSC. These results agree very well with the studies of \citet{Partmann2025} and \citet{Shin2025}, but also our \citetalias{Petersson2025}, and the general conclusion that the local gravitational potential determines the growth rate of IMBHs in low-mass galaxies (at least in a non-cosmological context without any AGN feedback). Regarding the inclusion of magnetic fields, we only see a minor increase in the cumulative net inflow of gas onto the IMBH, amount of stars formed, and number of nearby SNII explosions happening close to the IMBH, compared to our simulation where magnetic fields are not included (\texttt{BH4\_noNSC} versus \texttt{BH4\_noMHD\_noNSC}, respectively). Thus, as suggested by Fig.~\ref{fig:bh_growth_environment}, the gas accretion onto the IMBH remains similar irrespective of the inclusion of magnetic fields into the numerical set-up. We explain the slightly higher IMBH growth in the \texttt{BH4\_noNSC} simulation due to a strong gas inflow onto the IMBH right before the simulation stops -- a stochastic process that we expect can also happen in the \texttt{BH4\_noMHD\_noNSC} simulation, but which did not occur due to our limited run time of 350~Myr. Thus, we do not attribute the slightly higher IMBH growth in the \texttt{BH4\_noNSC} simulation to the inclusion of magnetic fields, but rather to the stochastic nature of our numerical set-up. However, we note that this could also be due to a longer time period needed for the gas to pile up in order to overcome the additional pressure exerted by the magnetic fields before the gas can be accreted onto the IMBH, somewhat similar to what is found for molecular clouds in ISM simulations \citep[see e.g.][]{Girichidis2018}. We emphasis that further investigation of this is needed before any robust claims can be made (see also Sect.~\ref{sect:comparison} for more discussions on the inclusion of MHD in our simulations).

\subsection{Strong self-regulated IMBH growth due to AGN radiation}
\label{sect:results_regulated_imbh_growth}
With the \texttt{BH4} simulation as our new baseline, i.e.\ the set-up with an initial $10^4 \Msol$ IMBH and magnetic fields and an NSC included, we now investigate AGN UV and X-ray radiation and their individual and combined effects on the growth of the central IMBH. Figure~\ref{fig:bh_growth_radiation} shows the amount of mass accreted over time by the IMBH in each of our \texttt{AGN\_RADIATION} simulations (different coloured lines). For reference, we also show the \texttt{BH4} simulation (grey line). Starting with the simulation of isotropic AGN UV radiation only (\texttt{BH4\_UV\_A180}; orange line), we can see that the final mass accreted by the central IMBH is almost three orders of magnitude lower than in the \texttt{BH4} simulation which does not include any AGN radiation. The same effect can be seen in the \texttt{BH4\_XRAY\_A180} simulation (turquoise line), with isotropic AGN X-ray radiation being able to suppress IMBH growth even slightly more than in the isotropic AGN UV-only case. When combining AGN UV and X-ray radiation -- still injected isotropically -- the growth of the IMBH is the lowest of all the simulations (\texttt{BH4\_UV\_XRAY\_A180}; pink line), only growing by $\sim$1~\% of its initial mass in 350~Myr. If we combine AGN UV and X-ray radiation, but also consider an unresolved dusty torus which leads to the radiation escaping along two cones with $90^{\circ}$ opening angles, as described in Sect.~\ref{sect:agn_rad_model} (\texttt{BH4\_UV\_XRAY\_A90}; purple line), the growth of IMBH increases slightly compared to its isotropic counterpart (\texttt{BH4\_UV\_XRAY\_A180}), but is still significantly suppressed compared to the \texttt{BH4} simulation. Finally, we have the \texttt{BH3\_UV\_XRAY\_A90} simulation in which AGN UV and X-ray radiation are both included and injected in a $90^{\circ}$ opening angle, but the initial mass of the IMBH is only $10^3 \Msol$ instead of the $10^4 \Msol$ used in the other simulations. Despite the lower initial mass of the IMBH, the total amount of mass accreted over time (green line) remains very similar to the previous simulations, with the IMBH only growing slightly less than in the equivalent simulation of an initial $10^4 \Msol$ IMBH (\texttt{BH4\_UV\_XRAY\_A90}). However, due to its lower initial mass, the relative growth of the IMBH is significantly higher: $\sim$11~\% versus $\sim$2~\% in the \texttt{BH4\_UV\_XRAY\_A90} simulation.

\begin{figure}
    \centering
    \includegraphics[width=\hsize]{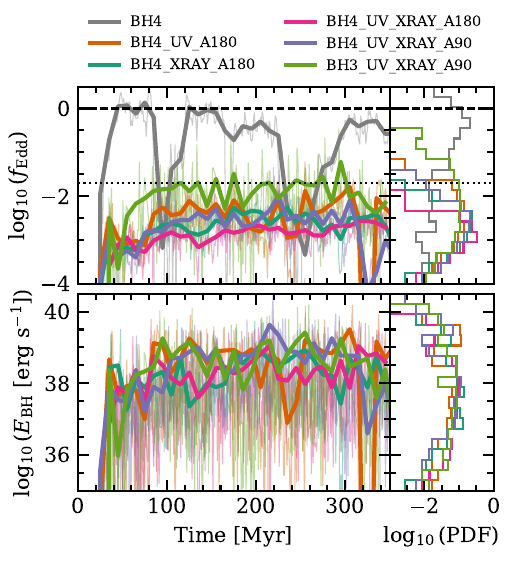}
    \caption{Gas accretion rate in terms of Eddington ratio and total energy injected per unit time into the simulation domain, for each IMBH in Fig.~\ref{fig:bh_growth_radiation}, as a function of time (top and bottom left panels, respectively). Opaque lines show the running mean values calculated over 10~Myr time bins, while transparent lines indicate the data for individual snapshots. Panels to the right show the distribution of values obtained from individual snapshots throughout the entire run time of each simulation.}
    \label{fig:bh_accretion_rate}
\end{figure}
Overall, there are no strong differences in the amount of mass accreted over time by the IMBH in our \texttt{AGN\_RADIATION} simulations in Fig.~\ref{fig:bh_growth_radiation} (a maximum factor of three in the final mass accreted between for instance the \texttt{BH4\_UV\_A180} and \texttt{BH\_UV\_XRAY\_A180} simulations). Instead, it seems that the IMBH in every simulation reaches a steady rate of gas accretion over time, irrespective of the exact configuration of AGN radiation included. To investigate this further, we show in Fig.~\ref{fig:bh_accretion_rate} the time evolution of the IMBH gas accretion rate in terms of Eddington ratio (top panel) and the amount of energy injected per unit time by the IMBH, $E_\text{BH, inj}$, into the simulation domain (bottom panel). We estimate $E_\text{BH, inj}$ by simply summing up the photon rates of each energy bin weighted by their average energy: $(E_\text{i, min} + E_\text{i, max})/2$, where $E_\text{i, min}$ and $E_\text{i, max}$ are the lower and upper limits of the energy range of each bin $i$. For the time evolution in Fig.~\ref{fig:bh_accretion_rate}, we indicate both the instantaneous values obtained from individual snapshots (transparent lines) and averaged values over 10~Myr time bins (opaque lines), and include the full distribution of values from all snapshots in the right-hand side panels. On average, in all of our \texttt{AGN\_RADIATION} simulations, the IMBH seems to consistently accrete gas in the radiatively inefficient regime -- more than two orders of magnitude lower than what the IMBH in the \texttt{BH4} simulation is able to achieve in the radiatively efficient regime. Among the \texttt{AGN\_RADIATION} simulations, minor but visible differences in the average gas accretion rate over time can be seen, e.g.\ that the simulations with a higher final mass growth in Fig.~\ref{fig:bh_growth_radiation} correlate well with an elevated Eddington ratio. Also, it is only in the run with an initial $10^3 \Msol$ IMBH where the gas accretion rate can occasionally reach high levels in the radiatively efficient regime for individual snapshots. Interestingly, the amount of energy injected per unit time by the IMBH into the surrounding medium tends to vary a lot over time, but on average stays at a similar level throughout all of the \texttt{AGN\_RADIATION} simulations (even though there can be significant variations between simulations for short periods of time). In other words, there are no clear trends for a higher or lower amount of total energy injected by the IMBH into the ISM, regardless of whether we consider UV and/or X-ray radiation from the AGN. This is especially intriguing in the case with an unresolved dusty torus, which technically absorbs half of the photons according to our prescription in Sect.~\ref{sect:agn_rad_model} when choosing a $90^{\circ}$ opening angle. This suggests that the strength of the AGN radiation field (amount of energy carried by the photons per unit volume) in the \texttt{BH4\_UV\_XRAY\_A90} simulation is on average higher than in the \texttt{BH4\_UV\_XRAY\_A180} simulation, since in the isotropic case the total amount of energy is on average the same (or even slightly lower) but distributed over a larger volume. Figure~\ref{fig:bh_growth_radiation} suggests however that these differences in the radiation field only have minor effects on the final mass growth of the central IMBH.

\subsection{The impact of AGN radiation on the multi-phase ISM}
\label{sect:results_agn_radiation_and_multiphase_ism}
\begin{figure*}
    \centering
    \includegraphics[width=17cm]{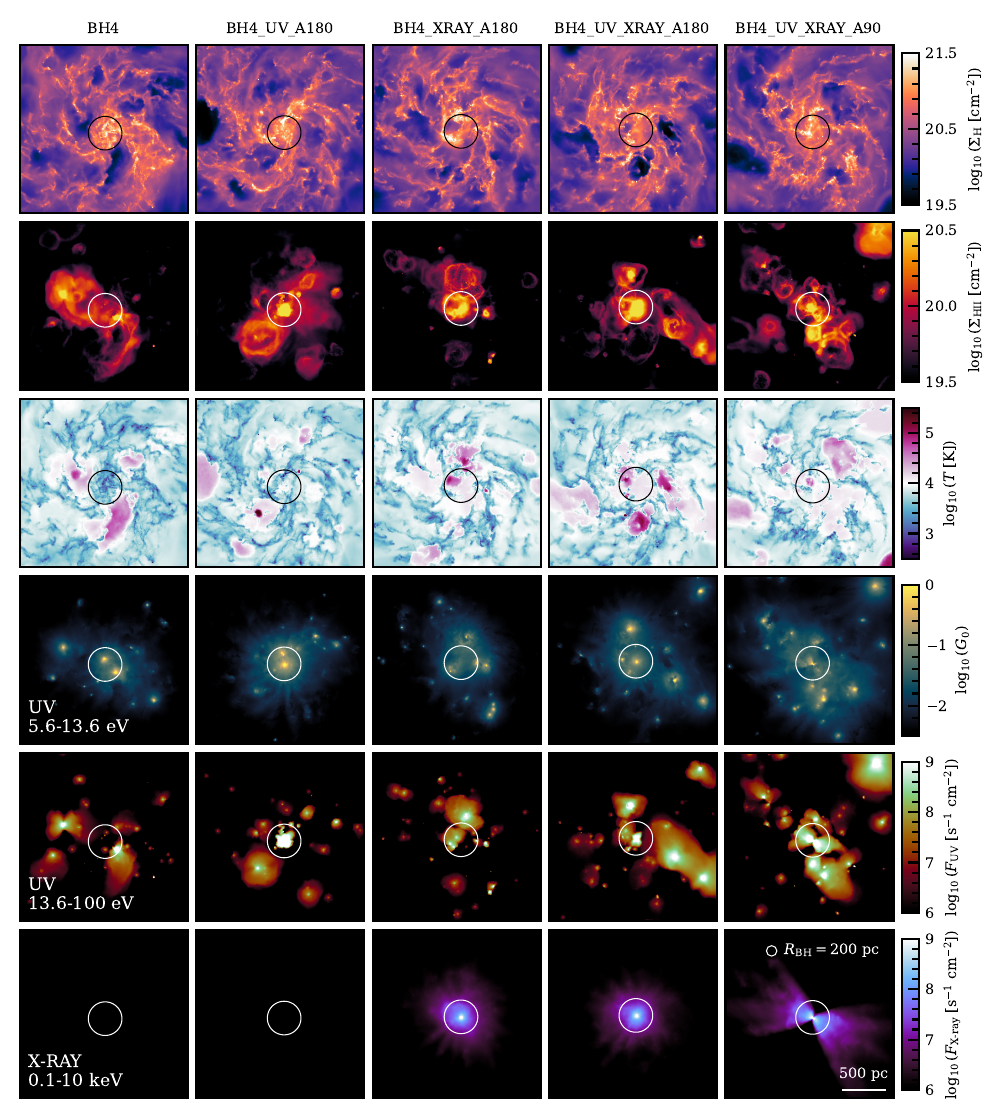}
    \caption{Face-on projections of different gas quantities and radiation field components in the low-mass galaxy at a run time of $\sim$300~Myr (when the IMBH is active in all simulations) in our fiducial simulation of no AGN radiation (\texttt{BH4}; first column) and our \texttt{AGN\_RADIATION} simulations (second to last column), except \texttt{BH3\_UV\_XRAY\_A90} since it visually looks very similar to the \texttt{BH4\_UV\_XRAY\_A90} simulation. The different projections show the following: the total and ionised hydrogen column density (first and second rows, respectively), the density-weighted gas temperature and non-ionising ISRF strength in terms of $G_0$ (third and fourth rows, respectively), and the total flux of ionising UV and X-ray photons along the line of sight (fifth and last rows, respectively). The black or white circle in each projection corresponds to a 200~pc radius sphere around the IMBH.}
    \label{fig:visualmap_radiation_faceon}
\end{figure*}
\begin{figure*}
    \centering
    \includegraphics[width=17cm]{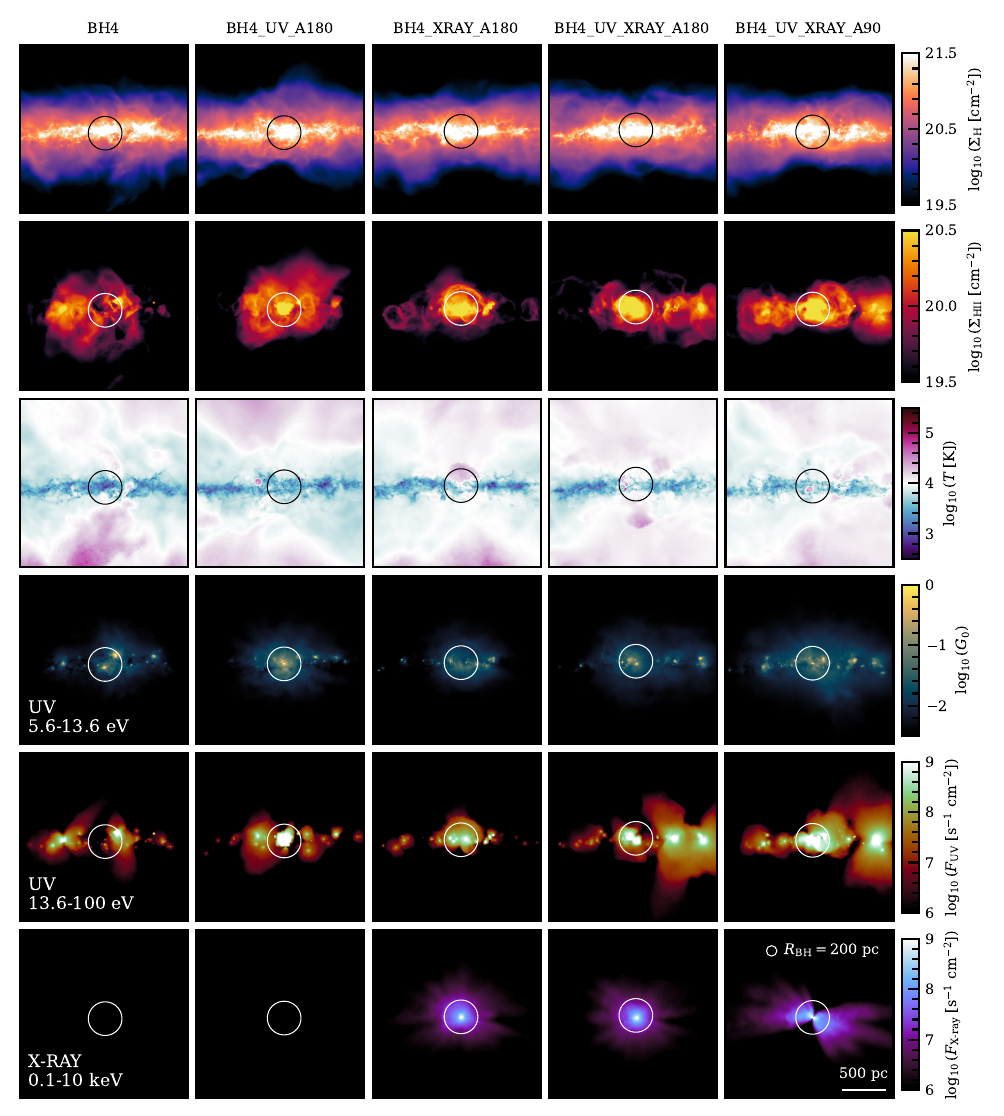}
    \caption{Same set of projections as in Fig.~\ref{fig:visualmap_radiation_faceon}, but with an edge-on view of the low-mass galaxy.}
    \label{fig:visualmap_radiation_edgeon}
\end{figure*}
\begin{figure}
    \centering
    \includegraphics[width=\hsize]{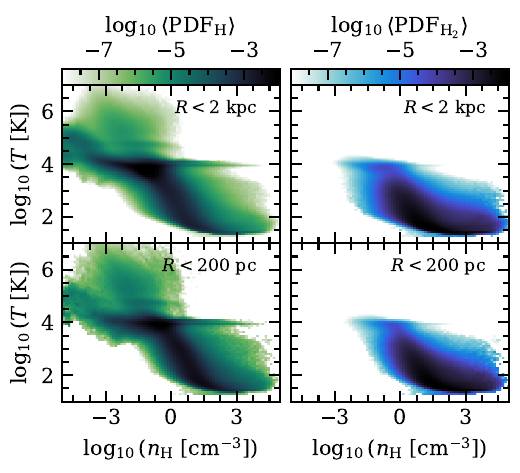}
    \caption{Temperature versus H nucleon number density of the ISM in the low-mass galaxy in our \texttt{BH4} simulation without any AGN radiation, colour-coded according to the time-averaged mass fraction (integrated over the full run time) of H nuclei and H$_2$ in each bin, i.e.\ $\text{PDF}_{\text{H/H}_2} = \text{d}M_{\text{H/H}_2}/M_{\text{H/H}_2}/(\text{d}~\log_{10}T)/(\text{d}~\log_{10}n_\text{H})$ (left and right columns, respectively), of all the gas inside a 2~kpc and 200~pc radius sphere around the IMBH (top and bottom rows, respectively).}
    \label{fig:phase_diagram_bh4_simulation}
\end{figure}
\begin{figure*}
    \centering
    \includegraphics[width=17cm]{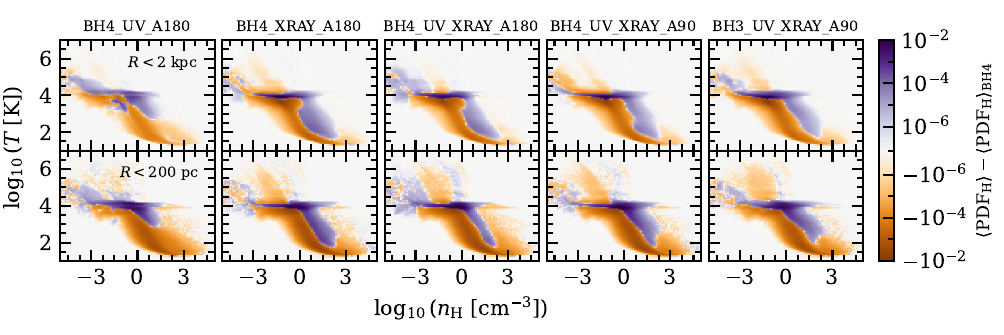}
    \caption{Phase diagrams of the gas temperature as a function of H nucleon number density in the ISM of the low-mass galaxy for each of our \texttt{AGN\_RADIATION} simulations (left to right column), colour-coded according to their
    difference in the time-averaged H nucleon mass fraction (integrated over the full run time) with respect to our fiducial no AGN radiation simulation (\texttt{BH4}; see Fig.~\ref{fig:phase_diagram_bh4_simulation}), i.e.\ $\langle\text{PDF}_\text{H}\rangle - \langle \text{PDF}_\text{H}\rangle_\text{BH4}$, where $\text{PDF}_\text{H}$ is defined in the same way as in Fig.~\ref{fig:phase_diagram_bh4_simulation}. The top and bottom rows consider all of the gas inside a 2~kpc and 200~pc radius sphere around the IMBH, respectively.}
    \label{fig:phase_diagram_average_H}
\end{figure*}
\begin{figure*}
    \centering
    \includegraphics[width=17cm]{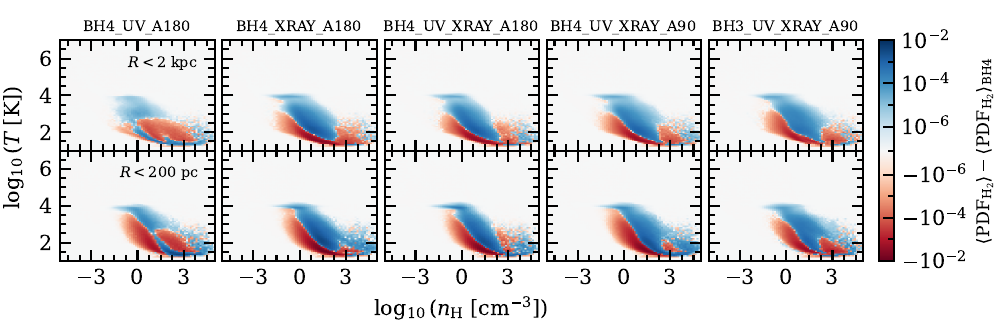}
    \caption{Same set of phase diagrams as in Fig.~\ref{fig:phase_diagram_average_H}, but now colour-coded according to their difference in the time-averaged H$_2$ mass fraction with respect to the \texttt{BH4} simulation (see Fig.~\ref{fig:phase_diagram_bh4_simulation}).}
    \label{fig:phase_diagram_average_H2}
\end{figure*}
\begin{figure*}
    \centering
    \includegraphics[width=17cm]{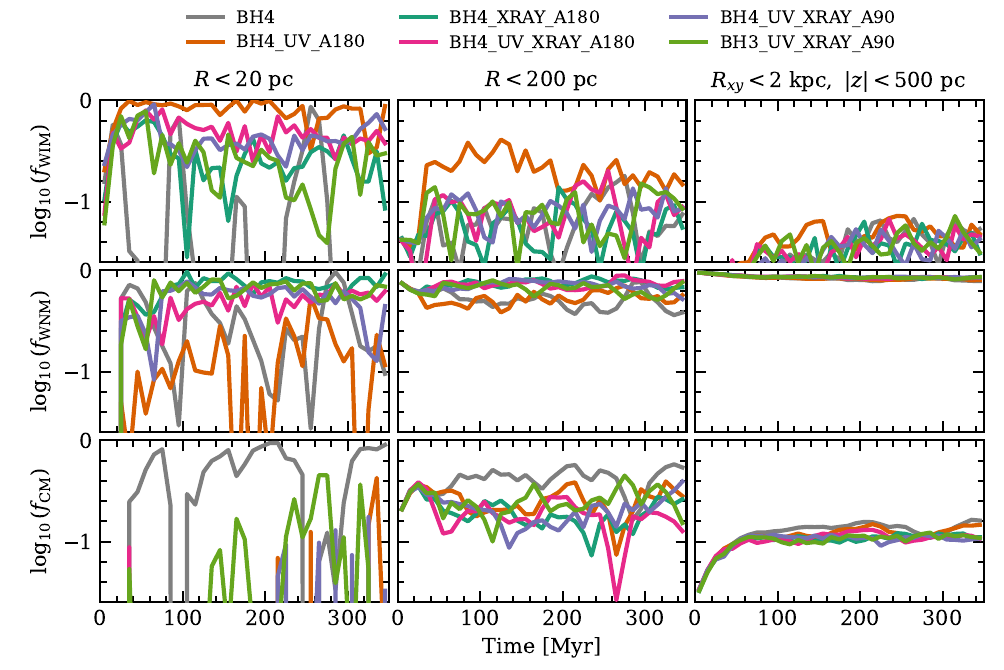}
    \caption{Time evolution of the mass fractions of the WIM, WNM, and CM phase (top, middle, and bottom rows, respectively), in the ISM for each of our \texttt{AGN\_RADIATION} simulations (different coloured lines), inside a 20~pc and 200~pc radius sphere around the IMBH (left and middle columns, respectively), and a 2~kpc radius cylinder with a height of 500~pc above and below the galactic plane (right column). All mass fractions are averaged over 10~Myr time bins for better readability. For comparison, the \texttt{BH4} simulation without any AGN radiation is shown in grey.}
    \label{:fig:time_evolution_mass_fractions}
\end{figure*}
\begin{figure*}
    \centering
    \includegraphics[width=17cm]{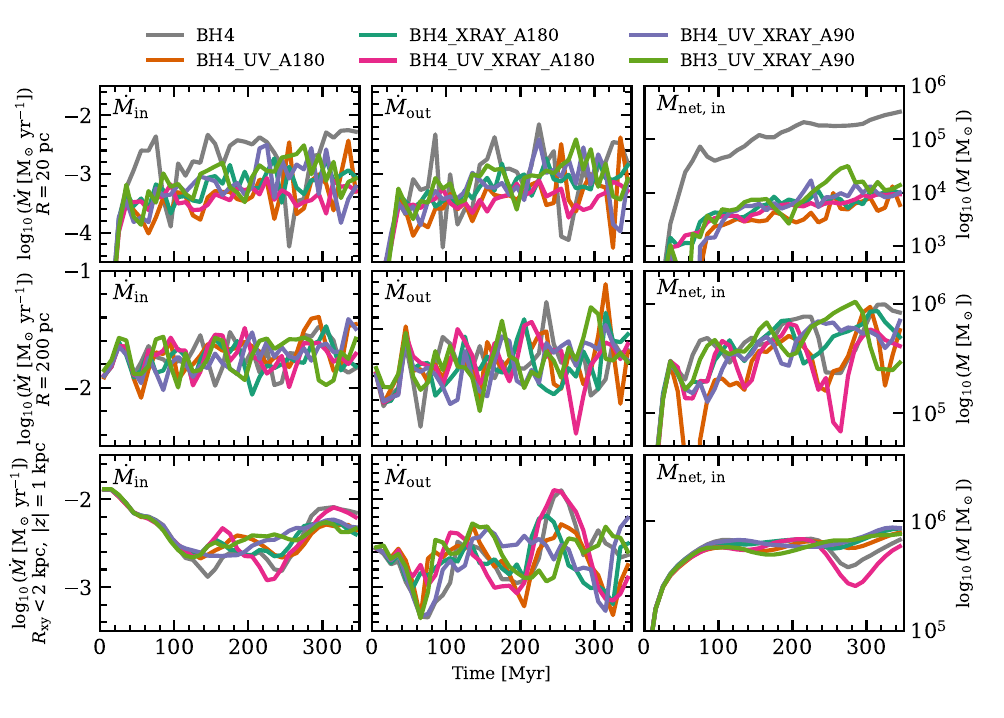}
    \caption{Gas inflow and outflow rates (left and middle columns, respectively) for each of our \texttt{AGN\_RADIATION} simulations (different coloured lines) through a spherical shell of thickness 10~pc at a radius of 20 and 200~pc from the IMBH (top and middle rows, respectively), and through a cylindrical slab of thickness 100~pc with a radius of 2~kpc at a distance of 1~kpc above and below the galactic plane (bottom row). The cumulative net inflow of gas through each shell/slab is shown in the right column. See the main text in Sect.~\ref{sect:results_agn_radiation_and_multiphase_ism} for details of how the inflow/outflow rates and cumulative net inflows are calculated. All inflow and outflow rates and cumulative net inflows are averaged over 10~Myr time bins for better readability. The \texttt{BH4} simulation without any AGN radiation is shown in grey for comparison.}
    \label{fig:inflow_outflow_rates}
\end{figure*}
The key takeaway from our \texttt{AGN\_RADIATION} simulations is that the inclusion of radiative feedback from an AGN dramatically suppresses the gas accretion onto the central IMBH, regardless of whether this feedback is in the form of UV photons, X-rays or a mixture of the two. In this section, we examine why radiative feedback has such a strong impact on the gas accretion flow. We also explore whether the different forms of radiative feedback produce clear differences in the chemical and thermal response of the gas, despite the similarity of their effects on the final IMBH mass growth. In Fig.~\ref{fig:visualmap_radiation_faceon}, we show for each \texttt{AGN\_RADIATION} simulation (different columns) face-on projections of the total H nucleon column density (first row), H$^{+}$ column density (second row), density-weighted gas temperature (third row), density-weighted strength of the non-ionising ISRF (fourth row), and fluxes of ionising UV and X-ray photons along the line of sight (fifth and sixth rows, respectively) at a run time of $\sim$300~Myr (for snapshots when the IMBH is active in all simulations). The \texttt{BH3\_UV\_XRAY\_A90} simulation is not displayed since it visually looks very similar to the \texttt{BH4\_UV\_XRAY\_A90} simulation. The strength of the non-ionising ISRF for a given gas cell is estimated via its energy density, $u_\text{ISRF}$, which is calculated by summing up the photon rates of the two lowest energy bins (5.6--11.2 and 11.2--13.6~eV), weighted by the average energy of each bin according to the same approach as in Sect.~\ref{sect:results_regulated_imbh_growth}, divided by the speed of light and surface area of the given gas cell \citep[i.e. the same calculation as in][]{Hu2017}. The strength of the ISRF is then provided in units of the energy density of the \citet{habing68} field, i.e.\ $G_0 = u_\text{ISRF} / (5.29\times 10^{-14} \ \text{erg} \ \text{cm}^{-3})$. For reference, the solar neighbourhood value in these units is approximately $G_0 = 1.7$ \citep{Draine1978}.

From visual inspection on a global scale throughout the low-mass galaxy in Fig.~\ref{fig:visualmap_radiation_faceon}, no obvious differences in the multi-phase ISM can be distinguished between the simulations beyond what is expected from widely spaced snapshots in the same simulation (e.g.\ see Fig.~\ref{fig:visualmap_radiation_timeevol_noAGN} and~\ref{fig:visualmap_radiation_timeevol_AGN} in Appendix~\ref{app:additional_figures} for the same set of projections as in Fig.~\ref{fig:visualmap_radiation_faceon} but at equally spaced snapshots in time for the \texttt{BH4} and \texttt{BH4\_UV\_XRAY\_A90} simulations, respectively). However, close to the IMBH, some distinct features can be inferred. For example, in our fiducial simulation without any AGN radiation (\texttt{BH4}; first column) the central region close to the IMBH contains more cold and dense gas than in any of the simulations with AGN radiation included. In our simulation that includes only UV feedback from the AGN (\texttt{BH4\_UV\_A180}; second column), we can see that the isotropic UV radiation originating from the IMBH heats and ionises the surrounding gas and consequently creates a prominent narrow-line-like region of ionised gas in the centre of the low-mass galaxy. A similar set of features can be distinguished in the simulation with only AGN X-ray radiation (\texttt{BH4\_XRAY\_A180}; third column), which also seemingly shows signs of a more extended region of warmer gas at a larger distance from the IMBH. In the simulation with both UV and X-rays (\texttt{BH4\_UV\_XRAY\_A180}; fourth column), no new visual features can be seen compared to the former two cases. The same is true when considering an unresolved dusty torus (\texttt{BH4\_UV\_XRAY\_A90}; last column), except for the fact that the UV and X-ray fluxes from the AGN have a clear bipolar morphology, as expected. There is a hint that this same bipolar morphology is also present in the H$^{+}$ column density distribution and the column-averaged temperature distribution, although it is much less clear here than in the flux distributions. Overall, for the simulations with AGN UV radiation included, we can see that the IMBH visually contributes a significant amount of radiation to both the non-ionising ISRF and the ionising radiation field, but does not necessarily `outshine' the contribution from OB stars. Since no X-ray radiation from the stars is included in this work, it is impossible to compare the AGN contribution to the expected output from stellar populations, e.g.\ X-ray binaries. However, what we can visually infer is that the AGN X-ray radiation is able to propagate and reach much further distances thanks to its lower cross-section than the corresponding UV radiation -- which is instead more confined to the central region of the low-mass galaxy.

In Fig.~\ref{fig:visualmap_radiation_edgeon}, we show the same set of projections as in Fig.~\ref{fig:visualmap_radiation_faceon}, but with an edge-on view of the low-mass galaxy in order to search for vertical differences in the multi-phase ISM. However, once again, we are unable to distinguish any significant visual differences on a global scale throughout the low-mass galaxy between the \texttt{AGN\_RADIATION} simulations. Also, no strong gas outflows are clearly visible, which AGN feedback is otherwise often associated with \citep[or at least for more massive BHs; see e.g.][for a review]{Veilleux2020}. Similarly as in Fig.~\ref{fig:visualmap_radiation_faceon}, the ISM seems to be slightly warmer in the simulations with AGN X-ray radiation included -- not just close to the IMBH, but also throughout the galactic disc. There even seem to be some minor hot outflows in the \texttt{BH4\_XRAY\_A180} and \texttt{BH4\_UV\_XRAY\_A180} simulations close to the IMBH, but these could also very likely be associated with supernova explosions. Again, for the \texttt{BH4\_UV\_XRAY\_A90} simulation we can clearly see that the AGN radiation is injected in a $90^{\circ}$ opening angle, and by visually combining it with Fig.~\ref{fig:visualmap_radiation_faceon}, we can infer that in this particular snapshot the AGN radiation is mainly injected parallel to the galactic disc. In fact, we are unable to infer any preferential direction for the AGN radiation in our simulations of a $90^{\circ}$ opening angle, i.e.\ on average the injected AGN radiation will be isotropically distributed over time. In Sect.~\ref{sect:comparison}, we discuss how reliable this is compared to previous studies with more sophisticated models for the angular momentum tracking of the sub-grid accretion disc (which in our model determines the direction of the AGN radiation).

To more quantitatively assess any potential differences in the structure of the multi-phase ISM between our \texttt{AGN\_RADIATION} simulations, we first show in Fig.~\ref{fig:phase_diagram_bh4_simulation} time-averaged phase diagrams of the gas temperature as a function of H nucleon number density in the \texttt{BH4} simulation (integrated over the full run time), for all of the gas inside a 2~kpc and 200~pc radius sphere around the IMBH (top and bottom rows, respectively), colour-coded according to the time-averaged mass fraction of H nuclei and H$_2$ in each bin (left and right columns, respectively). We then construct the same type of phase diagrams for each \texttt{AGN\_RADIATION} simulation, and subtract the phase diagrams for the \texttt{BH4} simulation in order to highlight the effects of AGN UV and/or X-ray radiation on the multi-phase ISM. Based on this approach, Figure~\ref{fig:phase_diagram_average_H} shows the subtracted phase diagrams for each \texttt{AGN\_RADIATION} simulation (different columns), considering all of the gas inside a 2~kpc and 200~pc radius sphere around the IMBH (top and bottom row, respectively), colour-coded according to their difference in the mass fraction of H nuclei in each bin compared to Fig.~\ref{fig:phase_diagram_bh4_simulation}. 

For the isotropic AGN UV radiation case (Fig.~\ref{fig:phase_diagram_average_H}, first column), we can see a slight increase in the H nucleon mass fraction around $\sim$$10^4 \K$ at intermediate densities -- at the expense of cold dense gas -- on a global scale. However, this increase becomes more prominent close to the IMBH. A similar trend can be seen in the simulation of isotropic AGN X-ray radiation (second column), but with the difference that we now see elevated H nucleon mass fractions at higher temperatures also at higher densities. Again, these are more prominent close to the IMBH, but also on a global scale compared to the former case of only AGN UV radiation. In the run with both UV and X-rays injected isotropically (third column), the overall features on a global scale remain similar to the \texttt{BH4\_XRAY\_A180} simulation. Close the IMBH, we see the range of elevated H nucleon mass fractions at higher temperatures is slightly narrower for a given density. However, this narrow range disappears again once we consider an unresolved dusty torus with a $90^{\circ}$ opening angle (fourth column). We attribute this difference to the change in strength of the X-ray radiation field. Based on Fig.~\ref{fig:bh_accretion_rate}, we have on average the same energy output over time in all simulations. As a reminder, when we go from only X-ray to combined UV and X-ray radiation, the energy budget for the X-rays will be lower since the total energy budget now has to be shared with the UV photons as well. And as stated before, once we consider a $90^{\circ}$ opening angle, the total strength of the AGN radiation field per unit volume will increase, and hence compensate for the fact that the UV and X-ray photons have to share the total energy budget. Lastly, we note there are no visual differences in the phase diagrams for our \texttt{BH3\_UV\_XRAY\_A90} simulation (last column) compared to \texttt{BH4\_UV\_XRAY\_A90}, i.e.\ even an initial $10^3 \Msol$ IMBH is able to elevate the H nucleon mass fraction towards higher temperatures at a wide range of gas densities via AGN UV and X-ray radiation.

Figure~\ref{fig:phase_diagram_average_H2} shows the same set of phase diagrams as in Fig.~\ref{fig:phase_diagram_average_H}, but now colour-coded according to their difference in the time-averaged mass fraction of H$_2$ in each bin (compared to Fig.~\ref{fig:phase_diagram_bh4_simulation}). In the case of isotropic AGN UV radiation (first column), we can see a broad suppression of the H$_2$ mass fraction in the cold dense gas. This effect is minor but distinct on a global scale, but is more prominent close to the IMBH. For all of the remaining simulations (second to last column), which all include only AGN X-ray radiation or a combination of AGN UV and X-ray radiation with or without considering an unresolved dusty torus, no clear differences can be distinguished among the simulations. The main difference these simulations have to the former isotropic AGN UV radiation case, is that we no longer see the same type of broad suppression of the H$_2$ mass fractions in the cold dense gas. However, we still see significantly lower mass fractions of H$_2$ at low temperatures for a given density, i.e.\ similarly as in Fig.~\ref{fig:phase_diagram_average_H} where we see a general shift towards higher gas temperatures in the ISM of the low-mass galaxy, especially close to the IMBH.

Figures~\ref{fig:phase_diagram_average_H} and~\ref{fig:phase_diagram_average_H2} clearly indicate a shift towards higher gas temperatures in the structure of the multi-phase ISM in the low-mass galaxy when AGN UV and/or X-ray radiation is included. This is especially true the closer we get to the IMBH. However, since the phase diagrams are colour-coded according to normalised mass fractions, it remains unclear how the gas more quantitatively evolves throughout the phase diagram. To investigate this further, Fig.~\ref{:fig:time_evolution_mass_fractions} shows for each \texttt{AGN\_RADIATION} simulation (and the \texttt{BH4} simulation as a reference) the time evolution of three different ISM-phase mass fractions (different rows) inside a 20~pc and 200~pc radius sphere around the IMBH and a 2~kpc radius cylinder 500~pc above and below the position of the IMBH (left to right column, respectively). We consider the following ISM phases defined as \citep[adopted from][]{Brugaletta2025}:
\begin{itemize}
    \item Warm ionised medium (WIM): $300 < T < 5\times 10^5 \K$ and $\chi_\text{HII} > 0.5$,
    \item Warm neutral medium (WNM): $300 < T < 5\times 10^5 \K$ and $\chi_\text{HI} > 0.5$,
    \item Cold medium (CM): $T \leq 300 \K$,
\end{itemize}
where $T$, $\chi_\text{HII}$, and $\chi_\text{HI}$ are the gas temperature, HII and HI abundances, respectively. Hydrogen abundances are defined such that the following relation always holds: $\chi_\text{HI} = 1 - 2\chi_{\text{H}_2} - \chi_\text{HII}$. We do not consider or show the hot ionised medium (HIM; $T \geq 3 \times 10^5 \K$) since neither the AGN UV nor X-ray radiation affects this ISM phase. Starting with the isotropic AGN UV radiation case (orange line), it is very clear from Fig.~\ref{:fig:time_evolution_mass_fractions} that almost the entire central region is completely dominated by the WIM phase within 20~pc of the IMBH. This phase is also significantly elevated out to at least 200~pc from the IMBH compared to the \texttt{BH4} simulation (grey line). When considering isotropic AGN X-ray radiation (turquoise line), the central region is still elevated with a higher mass fraction of the WIM phase than in the \texttt{BH4} simulation. However, the WIM only accounts for around 25\% of the mass within the central 20~pc in this run, and the mass budget in this region is instead dominated by the WNM phase. This continues to dominate out to at least 200~pc, even as the WIM phase becomes less important. In the runs with both UV and X-ray radiation (pink and purple lines for the isotropic and anisotropic cases, respectively), the mass fraction of the WIM phase increases slightly compared to the X-ray only case, but remains smaller than in the UV-only case. In these runs, the central region remains dominated by the WNM phase. 

A common feature of all simulations that include radiative feedback from the AGN is that they all substantially suppress the mass fraction of the CM phase in the direct vicinity of the IMBH (within 20~pc), at most times by a factor of ten or more. As shown in \citetalias{Petersson2025}, the cold phases of the ISM is important for efficiently growing the central IMBH. Suppression of the CM phase is also visible on larger scales (out to 200~pc), but on these scales the effect is smaller, amounting to a factor of 2--3 decrease in the CM mass fraction. Interestingly, we see slightly higher mass fractions of the CM phase in the simulation of an initial $10^3 \Msol$ IMBH (green line) compared to when the IMBH is initially $10^4 \Msol$ (\texttt{BH4\_UV\_XRAY\_A90}). Since the total energy output is on average the same between all of the simulations according to our analysis in Sect.~\ref{sect:results_regulated_imbh_growth}, we speculate that this difference is due to a harder SED for a $10^3 \Msol$ IMBH than for a $10^4 \Msol$ IMBH at a fixed Eddington ratio (see Fig.~\ref{fig:demo_seds}). Since more energetic photons have on average a lower cross-section, it may be that cold gas clouds have a higher probability to remain cold and get close to the IMBH before the AGN radiation eventually heats the cloud. However, a dedicated study on this topic would be needed in order to confirm this scenario. Lastly, we note there are no distinct differences in the mass fractions on a global scale throughout the low-mass galaxy between the simulations. In other words, our results suggest that the UV and/or X-ray radiation from a $10^{3}$ or $10^{4} \Msol$ IMBH mainly alters the multi-phase ISM in the centre of a low-mass galaxy, without significantly affecting the host galaxy on larger scales.

So far, our analysis has clearly shown that AGN UV and/or X-ray radiation can significantly alter the thermo-chemical evolution of the gas mainly in the direct vicinity of the IMBH, but also at distances of up to (at least) 200~pc from the IMBH. Even though Fig.~\ref{fig:visualmap_radiation_edgeon} does not hint towards any strong gas outflows due to AGN radiation, it still remains unanswered how the AGN UV and X-ray radiation affect the gas inflow and outflow rates close to the IMBH. To explore this, we show in Fig.~\ref{fig:inflow_outflow_rates} the gas inflow and outflow rates as a function of time (first and second columns, respectively), through a spherical shell at a radial distance of 20 and 200~pc of the IMBH (first and second rows, respectively), for the same set of simulations as in Fig.~\ref{:fig:time_evolution_mass_fractions} (different coloured lines). We also indicate the gas inflow and outflow rates through a cylindrical slab with a radius of 2~kpc at a distance of 1~kpc above and below the galactic plane (last row), and the cumulative net inflow of gas over time at each distance (third column). The gas inflow and outflow rates are calculated in the same way as in \citet{Hu2016}, i.e.\ $\dot{M}_\text{in/out} = \sum_i m_\text{gas}^i \vec{v}^i \cdot \hat{n} / \Delta x$, where $m_\text{gas}^i$ and $\vec{v}^i$ are the mass and velocity for a gas cell $i$, respectively, and $\hat{n}$ and $\Delta x$ are the normal direction and thickness of the surface, respectively. The summation is only done for gas cells inside the shell or slab, and inflowing and outflowing gas are defined as gas cells with $\vec{v}^i \cdot \hat{n} < 0$ and $\vec{v}^i \cdot \hat{n} > 0$, respectively. The cumulative net inflow of gas is then defined as: $M_\text{net, in}(t) = \sum_t \dot{M}_\text{net, in}(t) \Delta t$, where $\dot{M}_\text{net, in}(t) = \dot{M}_\text{in}(t) - \dot{M}_\text{out}(t)$ is the net inflow rate for a given snapshot at time $t$ and $\Delta t$ is the time interval between snapshots. As expected from the amount of mass accreted by the IMBHs in Fig.~\ref{fig:bh_growth_radiation}, we see the highest gas inflow rates for the \texttt{BH4} simulation (grey line) close to the IMBH (top left panel). This contributes to the \texttt{BH4} simulation also having the highest cumulative net inflow of gas at 20~pc from the IMBH (top right panel). However, as soon as AGN UV and/or X-ray radiation is included, the gas inflow rate decreases and so does the cumulative net inflow of gas close to the IMBH. The gas outflow rates at 20~pc from the IMBH remain similar with or without AGN radiation (top middle panel). At larger distances from the IMBH, no clear trends or distinct differences can be discerned with or without AGN radiation, or among the simulations with AGN UV and/or X-ray radiation with or without an unresolved dusty torus, or when considering a lower initial IMBH mass. In other words, AGN radiation is able to suppress gas inflows in the direct vicinity of the IMBH, but does not strongly affect the gas dynamics on larger scales and does not generate gas outflows on any scale. Thus, we can conclude that AGN radiation is able to suppress and self-regulate the gas accretion onto the central IMBH in a low-mass galaxy primarily by heating and ionising the surrounding gas, making it less likely to fulfil the accretion criteria of the IMBH (see Fig.~12 in \citetalias{Petersson2025}). This ISM phase transition hinders gas of the CM phase from reaching the central IMBH, since it will be heated and ionised along its way to the IMBH by the AGN radiation, thus reducing the cumulative net inflow of gas (which otherwise is typically dominated by the cold phases of the ISM; see Fig.~13 in \citetalias{Petersson2025}) close to the IMBH as seen in Fig.~\ref{fig:inflow_outflow_rates} at the 20~pc distance.

\section{Discussion}
\label{sect:discussion}
Next, in Sect.~\ref{sect:comparison} we compare our results with those of previous studies. Following that, in Sect.~\ref{sect:caveats} we address some of the numerical caveats currently present in our set-up, and discuss what implications they might have for our results and what type of development is needed to overcome these limitations for future studies.

\subsection{Comparison to previous studies}
\label{sect:comparison}
Our results from Sect.~\ref{sect:results_environment} show that the inclusion of an NSC substantially boosts the gas accretion onto the central IMBH in an isolated low-mass galaxy simulation. This agrees well with the recent works of \citet{Partmann2025} and \citet{Shin2025}. However, there are some differences in the total amount of mass accreted by the central IMBH. For an initial $10^4 \Msol$ IMBH, \citet{Partmann2025} found that the central IMBH grows by $\sim$100~\% of its initial mass in 350~Myr, while the growth in an equivalent set-up in \citet{Shin2025} is only $\sim$10~\% during 200~Myr. This is one to two orders of magnitude lower than what we find in Sect.~\ref{sect:results_environment} -- despite our and their works all assuming an NSC of a similar initial mass and scale radius. We explain this discrepancy due to an overall higher gas mass resolution in \citet{Partmann2025} (4 versus $20 \Msol$ in this work) and a higher spatial resolution in the direct vicinity of the IMBH in \citet{Shin2025} due to their super-Lagrangian refinement scheme (reaching a maximum spatial resolution of $10^{-2}$ versus 0.1--1~pc in our work). In fact, when we tested increasing the spatial resolution of gas cells around the central IMBH in our simulations, we also found a lower amount of mass accreted by the IMBH (up to an order of magnitude lower gas accretion rate in extreme cases), mainly due to a higher central SFR which consumes gas and consequently produces a higher rate of nearby supernova explosions which can disrupt the gas inflow onto the IMBH. However, running a full suite of RMHD simulations at a much higher resolution than in our current set-up proved to be computationally too expensive due to the AGN radiation heating the highly spatially resolved gas cells close to the IMBH (which slows down the simulation due to the Courant timestep criterion in \arepo). Nevertheless, we do not expect this difference in the final mass growth to have any significant qualitative effects on our results from the \texttt{AGN\_RADIATION} simulations. Indeed, when we tested including AGN radiation at a higher spatial resolution (more than one order of magnitude higher than in our fiducial set-up but for a limited run time of a few tens of millions of years) close to the IMBH we found a similar gas accretion rate as in the \texttt{AGN\_RADIATION} simulations. This agrees well with our results in Sect.~\ref{sect:results}, where we show that AGN radiation strongly self-regulates the gas accretion onto the central IMBH (irrespective of considering UV and/or X-ray radiation or an unresolved dusty torus).

Neither \citet{Partmann2025} nor \citet{Shin2025, Shin2026} had magnetic fields included in their numerical set-ups. Hence, it is impossible for us to make a fair comparison to these recent works regarding our results on the impact of magnetic fields on IMBH growth in isolated low-mass galaxies (Sect.~\ref{sect:results_environment}). We can however compare our results to other low-mass galaxy simulations without MBHs, such as \citet{Whitworth2023}, and their study of magnetic fields in an isolated galaxy of similar mass as in our system. They found, for instance, that magnetic fields only have a minor impact on the global SFR in the low-mass galaxy, which is in tension with some previous studies of magnetic fields at smaller scales of individual clouds \citep[e.g.][]{Hennebelle2019, Krumholz2019}, but is in agreement with our finding that magnetic fields do not have a significant impact on the cumulative amount of stars formed in the centre of the low-mass galaxy (see Fig.~\ref{fig:netinflow_sf_sn_environment} in Sect.~\ref{sect:results_environment} for more details). Instead, we actually see a slightly higher amount of stars formed in the low-mass galaxy centre, but this is most likely due to the fact that the IC are slightly different, and that we have a relatively limited run time of 350~Myr, which makes our results more susceptible for stochastic processes. Nonetheless, based on our analysis in \citetalias{Petersson2025}, where we showed that the gas accretion onto an initial $10^4 \Msol$ IMBH is regulated by nearby star formation and supernova explosions, it is reasonable to assume that if magnetic fields do not alter the star formation process close to the IMBH, the gas accretion onto the IMBH will also remain unaltered\footnote{This could remain true even if magnetic fields actually help to funnel gas towards the centre, due to stellar feedback self-regulating the star formation process.}. We want to stress that the focus of this work was not to primarily study the impact of magnetic fields on IMBH growth, and that a dedicated investigation of this is necessary to make any robust claims. In such a study, resolution is probably once again an important factor to consider. For example, \citet{Hopkins2024} found that on scales of the BH accretion disc, magnetic field pressure is able to stabilise the gas and hinder it from collapsing and forming new stars.

To our understanding, this is the first study of its kind investigating the impact of AGN UV and X-ray radiation on the growth of IMBHs in the low-mass galaxy regime at this level of numerical detail including on-the-fly RT and a fully coupled non-equilibrium chemical network for the multi-phase ISM. This makes it challenging to make fair and robust comparisons to previous works of similar physical set-ups. \citet{Sanati2025} used cosmological zoom-in simulations of $10^5 \Msol$ MBH seeds and explored how their growth is regulated by AGN feedback, including also AGN UV radiation. Even though they only included AGN UV radiation on top of already existing AGN thermal and kinetic feedback and therefore did not explore the individual impact of AGN UV radiation, they found that AGN feedback overall can self-regulate the growth of MBHs, and that AGN UV radiation can have both a positive and a negative impact on the final growth of the MBH during a time period of $\sim 400 \Myr$, depending on the strength of the AGN kinetic feedback. Interestingly, they also found that AGN UV radiation is able to produce strong galactic outflows during super-Eddington accretion events. Other studies such as \citet{Bieri2017} and \citet{Costa2018} have also found that AGN radiation -- especially AGN infrared (IR) radiation -- can drive galactic outflows, but in more idealised set-ups of a fixed quasar luminosity or for SMBHs accreting at their Eddington limits, i.e.\ in environments more extreme than in our low surface density low-mass galaxy. Lastly, \citet{Kim2011} conducted a set of cosmological zoom-in simulations of a galaxy with an initial $10^5 \Msol$ MBH, accounting for both mechanical and radiative AGN feedback, where the latter was explicitly modelled via adaptive ray tracing of monochromatic X-ray photons at 2~keV. Despite a limited resolution of 15.2~pc (at maximum), they were still able to achieve a multi-phase ISM thanks to their non-equilibrium chemical network. Even though their set-up is very different from ours, their results agree surprisingly well with what we find in our simulations. For example, they found that AGN feedback, and especially the X-ray radiation, heats the gas surrounding the MBH, and keeps it heated for an extended period of time -- effectively self-regulating the growth of the MBH and suppressing it by more than an order of magnitude compared to the no AGN feedback case. Indeed, this is very similar to what we find in Sect.~\ref{sect:results}, even though we find an even stronger suppression of IMBH growth, but this is likely related to the different initial BH masses ($10^5$ versus $10^3$ or $10^4 \Msol$ in our set-up) and environmental set-ups (e.g. with or without an NSC and in an isolated versus cosmological environment).

\subsection{Numerical caveats}
\label{sect:caveats}
\begin{figure}
    \centering
    \includegraphics[width=\hsize]{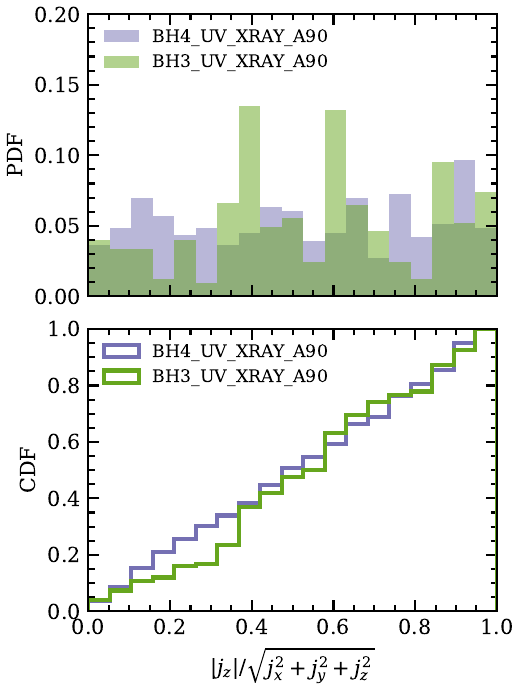}
    \caption{Probability density function of the fraction of the total angular momentum in the $z$-direction of the IMBH sub-grid accretion disc (top panel), and the corresponding cumulative distribution function (bottom panel), for our two simulations accounting for an unresolved dusty torus which absorbs and injects the AGN radiation in a $90^{\circ}$ opening angle in the direction of the angular momentum of the sub-grid accretion disc.}
    \label{fig:direction_agn_radiation}
\end{figure}
We now discuss the limitations of our work, starting with our AGN radiation model (described in detail in Sect.~\ref{sect:agn_rad_model}). When an unresolved dusty torus is accounted for in the AGN radiation, an opening angle for the unabsorbed radiation has to be assumed. It is through this opening angle that AGN radiation is then injected into the simulation domain in the direction of the angular momentum of the sub-grid accretion disc. First, we note that our choice of a $90^{\circ}$ opening angle in the \texttt{BH4\_UV\_XRAY\_A90} and \texttt{BH3\_UV\_XRAY\_A90} simulations is somewhat arbitrary, and that a more extensive parameter exploration would be needed in order to assess its full impact on IMBH gas accretion. Secondly, we acknowledge that our approach to track the angular momentum of the sub-grid accretion disc is an approximation with limitations, neglecting important processes such as the angular momentum transport from the accretion disc onto the IMBH. In Fig.~\ref{fig:direction_agn_radiation}, we show for our two simulations with a $90^{\circ}$ opening angle (\texttt{BH4\_UV\_XRAY\_A90} in purple and \texttt{BH3\_UV\_XRAY\_A90} in green), the probability density function (top panel) and the cumulative distribution function (bottom panel) of the fraction of angular momentum in the $z$-direction in the sub-grid accretion disc. From this, it is clear that neither an initial $10^3$ nor $10^4 \Msol$ IMBH has a preferential direction, i.e.\ the AGN radiation is on average as likely to be injected along the galactic disc as in the $z$-direction above and below the low-mass galaxy. This agrees broadly with \citet{Shin2025}, who find that in the case of an NSC with a similar scale radius as in our set-up, the angular momentum of the inflowing gas from a circum-nuclear disc around the IMBH can be misaligned and oscillate around $30^{\circ}$ to $110^{\circ}$ with respect to the angular momentum of the galactic disc. This is reassuring for our simpler model, since \citet{Shin2025} include a much more sophisticated tracking of the angular momentum transport through the sub-grid accretion disc and onto the BH itself. That said, it should be noted that \citet{Shin2025} do not include any AGN feedback, and that this may have implications for to what extent the angular momentum of the sub-grid accretion disc and galactic disc are aligned -- a topic that will need further investigation in future studies.

Another important caveat regarding our AGN radiation model is the assumptions that go into generating the grid of SEDs for different IMBH masses and Eddington ratios. These SEDs are generated based on a set of free parameters, and even though we use the fiducial set of values recommended by the authors \citep{Kubota2019, Hagen2023}, it is important to note that each parameter has its own intrinsic uncertainty. However, a complete parameter exploration of this goes far beyond the scope of this paper. On top of that, there is also the uncertainty of how applicable these SEDs are to IMBHs, since the models have been calibrated on SMBHs of $\gtrsim 10^6 \Msol$. That said, we are confident that we do not overestimate the AGN radiation output, since we obtain realistic AGN X-ray luminosities and on average actually fall below the observational regime since many of the observed AGN X-ray candidates are possible outliers with X-ray luminosities higher than the average AGN population in low-mass galaxies\footnote{In our simulations with AGN X-ray radiation included, we obtain a median AGN X-ray luminosity of $\sim$$10^{36}$~erg~s$^{-1}$, while the typical luminosity of AGN X-ray active low-mass galaxies is $> 10^{38}$~erg~s$^{-1}$ \citep{Bykov2024}.} \citep[see e.g.][]{Bykov2024}. This, together with an in-depth analysis of how the star formation process alters in the presence of AGN UV and X-ray radiation -- especially in the centre of the low-mass galaxy -- will be presented and discussed in a separate letter \citep{Petersson2026}. We expect therefore the uncertainty to be in the shape of the SEDs for IMBHs, rather than the total luminosity. Nevertheless, a potential improvement for future work would be to calibrate these SED models to lower mass BHs. Also, dedicated models for the SED at lower Eddington ratios in the radiatively inefficient regime would be an additional great improvement, since right now we are constrained to the SED at an Eddington ratio of $\log_{10}(f_\text{Edd}) = -1.6$ scaled down according to the theoretical decrease of the radiative efficiency in a hot accretion flow (see Sect.~\ref{sect:agn_rad_model} for more details).

Lastly, we acknowledge that we consider SEDs specifically designed for the super-Eddington regime, but lack at the moment a dedicated sub-grid prescription for the accretion disc in this regime, and instead just assume the same geometrically thin and optically thick accretion disc model as in the radiatively efficient regime. For example, \citet{Kao2026} recently developed a sub-grid model for super-Eddington accretion where the accretion flow is described via a slim disc solution \citep{Abramowicz1988}. That said, in our current set-up we do not expect this to have an impact on our results on how AGN radiation self-regulates the growth of IMBHs in low-mass galaxies, since all of the IMBHs in our \texttt{AGN\_RADIATION} simulations accrete gas at a rate far below their Eddington limits. However, this may change in a cosmological environment, where higher gas densities, strong gas inflows from the cosmic web, and galaxy interactions can potentially make IMBHs grow significantly more and accrete gas in the super-Eddington regime \citep[recently shown by e.g.][but for an initial $10^5 \Msol$ MBH]{Lupi2024}.

\section{Conclusions}
\label{sect:conclusions}
In this work, we have conducted a suite of RMHD simulations of an isolated low-mass galaxy using the \areponoctua numerical framework. We first studied the impact of magnetic fields and a $5\times 10^5 \Msol$ NSC on the growth of an initial $10^4 \Msol$ IMBH in the centre of the low-mass galaxy. We then used this set-up as a baseline to study the effects of AGN UV and X-ray radiation on the gas accretion onto an initial $10^3$ or $10^4 \Msol$ IMBH, with and without considering an unresolved dusty torus which absorbs and injects the AGN radiation in a $90^{\circ}$ opening angle in the direction of the angular momentum of the IMBH sub-grid accretion disc. The AGN UV and X-ray radiation was modelled via on-the-fly RT, using a grid of SEDs for different IMBH masses and accretion rates to estimate the photon rate in each energy bin. We included photoionisation and heating processes specifically important in the X-ray energy range, such as secondary ionisation/dissociation of atoms/molecules and Coulomb heating, and coupled these processes (along with the UV) to the non-equilibrium chemistry of the gas. To our knowledge, this is the first study of its kind investigating the impact of AGN X-ray radiation on the growth of IMBHs in low-mass galaxies at this level of numerical detail and resolution with a well-resolved multi-phase ISM. The main conclusions from our suite of simulations are as follows:
\begin{enumerate}
    \item Even without radiative feedback from the AGN, accretion onto an isolated $10^4 \Msol$ IMBH is slow, regardless of whether or not we include a magnetic field in the simulation, with the IMBH growing by only a few percent over hundreds of millions of years. Including a $5 \times 10^5 \Msol$ NSC dramatically boosts the accretion rate, allowing the IMBH to increase its mass by more than 2000~\% in just 350~Myr via episodes of (super-)Eddington accretion, despite recurring disruptions of the gas accretion flow due to nearby supernova explosions.
    \item With the presence of magnetic fields and an NSC as our baseline, we find that AGN UV and X-ray radiation -- individually or together -- can suppress the growth of the central IMBH by close to three orders of magnitude, and self-regulate its growth by on average always injecting the same amount of energy into the surrounding medium. This remains true even when considering an unresolved dusty torus, which absorbs and injects the radiation in a $90^{\circ}$ opening angle along the direction of the angular momentum of the IMBH sub-grid accretion disc.
    \item UV radiative feedback from the AGN primarily ionises the ISM close to the IMBH, whereas X-ray feedback heats the gas over a more extended region but produces less ionisation. In both cases, however, the temperature of the ISM close to the IMBH increases to $\sim$$10^{4} \K$. In the runs with both UV and X-ray feedback, warm neutral gas dominates close to the IMBH. In every situation with UV and/or X-ray feedback, the increased warm fraction comes at the expense of the cold medium phase (the mass fraction of which is decreased by an order of magnitude or more). This behaviour also holds true if we consider a smaller initial mass of $10^3 \Msol$ for the IMBH, even if it is to a lesser extent.
    \item In this particular set-up of an initial $10^3$ or $10^4 \Msol$ IMBH in an isolated low surface density low-mass galaxy, we do not find any indications of galactic-scale outflows produced by AGN UV and/or X-ray radiation. This is despite accounting for the direct pressure exerted on the gas by the UV and X-ray photons in their radiation transport through the simulation domain.
    \item Even though the inclusion of AGN UV and/or X-ray radiation makes it extremely challenging to efficiently grow the central IMBH in our isolated low-mass galaxy, the deep gravitational potential provided by the NSC keeps the inflow of gas high, and enables the IMBH to still accrete gas at a high enough rate for the AGN radiation to affect the thermo-chemical evolution of the gas in the multi-phase ISM, primarily in the centre of the low-mass galaxy. Thus, our results suggest that AGN feedback may have an important role in the evolution of low-mass galaxies, supporting the conclusions of previous studies, such as \citet{Sharma2020} and \citet{Koudmani2022}. 
\end{enumerate}

We note that in this study we did not investigate the impact of AGN UV and X-ray radiation on the star formation process throughout our low-mass galaxy. Instead, this will be presented in a separate letter \citep{Petersson2026}. In the future, we plan to continue to develop our AGN radiation model and include more energy bins, e.g.\ in the IR range, which has been shown to be important in producing AGN-driven gas outflows for quasar luminosities and SMBHs \citep[see e.g.][]{Bieri2017, Costa2018}. We would also like to track the spin of the IMBH more self-consistently \citep[similarly as e.g.][]{Fiacconi2018, Cenci2021}, and from that utilise a time-dependent radiative efficiency which we can then couple to our grid of AGN SEDs (in which right now the radiative efficiency is a constant parameter). We also plan to perform high-resolution cosmological zoom-in simulations of IMBHs in low-mass galaxies using the cosmological version of \areponoctua (Hirling et al. in prep), account for AGN winds using the \mistral model \citep{Farcy2025}, and add sources for X-ray radiation in the star particles, e.g.\ via X-ray binaries. This type of work is not only essential to our understanding of IMBHs and AGN feedback in low-redshift dwarf galaxies \citep[see e.g.][]{Pucha2026}, but is also important to our knowledge of how IMBHs grow in the early Universe, and may therefore potentially provide insights to some of the recent enigmas revealed by the \textit{James Webb Space Telescope} \citep[for a review, see e.g.][]{Banados2026}.

\begin{acknowledgements}
We thank Gustavo Bruzual and St\'ephane Charlot for sharing their stellar population synthesis model of the updated version of the SSP models of Bruzual \& Charlot (2003) (Charlot \& Bruzual in prep.). The authors acknowledge helpful discussions with B.~Gaches regarding the absorption of X-rays by metals in the ISM. This work was supported by a grant from the Swiss National Supercomputing Centre (CSCS) under project ID s1325 and s1342 on Alps. JP, MH, AP, and MF acknowledge funding from the Swiss National Science Foundation (SNF) via a PRIMA grant PR00P2 193577 `From cosmic dawn to high noon: the role of BHs for young galaxies'. SCOG and RSK acknowledge financial support from the European Research Council via Synergy Grant ``ECOGAL'' (project ID 855130) and from the German Excellence Strategy via the Heidelberg Cluster ``STRUCTURES'' (EXC 2181 - 390900948). RSK also thanks for funding via the MSCA DN ``StarTrails'' (project ID 101310338) and via the DFG and ANR project ``STARCLUSTERS'' (funding ID KL 1358/22-1). The team in Heidelberg is grateful for the computing resources provided through bwHPC by the State of Baden-W\"{u}rttemberg and the DFG under grants INST 35/1597-1 FUGG and 455787709, and for access to the data storage infrastructure SDS@hd funded through grants INST 35/1803-1 FUGG and INST 35/1804-1 LAGG.
\end{acknowledgements}

\bibliographystyle{aa}
\bibliography{references}

@ARTICLE{Petersson2025,
       author = {{Petersson}, Jonathan and {Hirschmann}, Michaela and {Tress}, Robin G. and {Farcy}, Marion and {Glover}, Simon C.~O. and {Klessen}, Ralf S. and {Naab}, Thorsten and {Partmann}, Christian and {Whitworth}, David J.},
        title = "{NOCTUA suite of simulations: The difficulty of growing massive black holes in low-mass dwarf galaxies}",
      journal = {\aap},
         year = 2025,
        month = dec,
       volume = {704},
          eid = {A177},
        pages = {A177},
          doi = {10.1051/0004-6361/202555130},
archivePrefix = {arXiv},
       eprint = {2504.08035},
 primaryClass = {astro-ph.GA},
       adsurl = {https://ui.adsabs.harvard.edu/abs/2025A&A...704A.177P}
}

@ARTICLE{Springel2010,
       author = {{Springel}, Volker},
        title = "{E pur si muove: Galilean-invariant cosmological hydrodynamical simulations on a moving mesh}",
      journal = {\mnras},
         year = 2010,
        month = jan,
       volume = {401},
       number = {2},
        pages = {791-851},
          doi = {10.1111/j.1365-2966.2009.15715.x},
archivePrefix = {arXiv},
       eprint = {0901.4107},
 primaryClass = {astro-ph.CO},
       adsurl = {https://ui.adsabs.harvard.edu/abs/2010MNRAS.401..791S}
}

@ARTICLE{Pakmor2016,
       author = {{Pakmor}, R{\"u}diger and {Springel}, Volker and {Bauer}, Andreas and {Mocz}, Philip and {Munoz}, Diego J. and {Ohlmann}, Sebastian T. and {Schaal}, Kevin and {Zhu}, Chenchong},
        title = "{Improving the convergence properties of the moving-mesh code AREPO}",
      journal = {\mnras},
         year = 2016,
        month = jan,
       volume = {455},
       number = {1},
        pages = {1134-1143},
          doi = {10.1093/mnras/stv2380},
archivePrefix = {arXiv},
       eprint = {1503.00562},
 primaryClass = {astro-ph.GA},
       adsurl = {https://ui.adsabs.harvard.edu/abs/2016MNRAS.455.1134P}
}

@software{Revaz2013,
       author = {{Revaz}, Yves},
        title = "{pNbody: A python parallelized N-body reduction toolbox}",
 howpublished = {Astrophysics Source Code Library, record ascl:1302.004},
         year = 2013,
        month = feb,
          eid = {ascl:1302.004},
archivePrefix = {ascl},
       eprint = {1302.004},
       adsurl = {https://ui.adsabs.harvard.edu/abs/2013ascl.soft02004R}
}

@ARTICLE{Powell1999,
       author = {{Powell}, Kenneth G. and {Roe}, Philip L. and {Linde}, Timur J. and {Gombosi}, Tamas I. and {De Zeeuw}, Darren L.},
        title = "{A Solution-Adaptive Upwind Scheme for Ideal Magnetohydrodynamics}",
      journal = {Journal of Computational Physics},
         year = 1999,
        month = sep,
       volume = {154},
       number = {2},
        pages = {284-309},
          doi = {10.1006/jcph.1999.6299},
       adsurl = {https://ui.adsabs.harvard.edu/abs/1999JCoPh.154..284P}
}

@ARTICLE{Miyoshi2005,
       author = {{Miyoshi}, Takahiro and {Kusano}, Kanya},
        title = "{A multi-state HLL approximate Riemann solver for ideal magnetohydrodynamics}",
      journal = {Journal of Computational Physics},
         year = 2005,
        month = sep,
       volume = {208},
       number = {1},
        pages = {315-344},
          doi = {10.1016/j.jcp.2005.02.017},
       adsurl = {https://ui.adsabs.harvard.edu/abs/2005JCoPh.208..315M}
}

@ARTICLE{Navarro1996,
       author = {{Navarro}, Julio F. and {Frenk}, Carlos S. and {White}, Simon D.~M.},
        title = "{The Structure of Cold Dark Matter Halos}",
      journal = {\apj},
         year = 1996,
        month = may,
       volume = {462},
        pages = {563},
          doi = {10.1086/177173},
archivePrefix = {arXiv},
       eprint = {astro-ph/9508025},
 primaryClass = {astro-ph},
       adsurl = {https://ui.adsabs.harvard.edu/abs/1996ApJ...462..563N}
}

@ARTICLE{Miyamoto1975,
       author = {{Miyamoto}, M. and {Nagai}, R.},
        title = "{Three-Dimensional Models for the Distribution of Mass in Galaxies}",
      journal = {\pasj},
         year = 1975,
        month = dec,
       volume = {27},
       number = {4},
        pages = {533-543},
          doi = {10.1093/pasj/27.4.533},
       adsurl = {https://ui.adsabs.harvard.edu/abs/1975PASJ...27..533M}
}

@ARTICLE{Moster2013,
       author = {{Moster}, Benjamin P. and {Naab}, Thorsten and {White}, Simon D.~M.},
        title = "{Galactic star formation and accretion histories from matching galaxies to dark matter haloes}",
      journal = {\mnras},
         year = 2013,
        month = feb,
       volume = {428},
       number = {4},
        pages = {3121-3138},
          doi = {10.1093/mnras/sts261},
archivePrefix = {arXiv},
       eprint = {1205.5807},
 primaryClass = {astro-ph.CO},
       adsurl = {https://ui.adsabs.harvard.edu/abs/2013MNRAS.428.3121M}
}

@ARTICLE{Yuan2018,
       author = {{Yuan}, Feng and {Yoon}, DooSoo and {Li}, Ya-Ping and {Gan}, Zhao-Ming and {Ho}, Luis C. and {Guo}, Fulai},
        title = "{Active Galactic Nucleus Feedback in an Elliptical Galaxy with the Most Updated AGN Physics. I. Low Angular Momentum Case}",
      journal = {\apj},
         year = 2018,
        month = apr,
       volume = {857},
       number = {2},
          eid = {121},
        pages = {121},
          doi = {10.3847/1538-4357/aab8f8},
archivePrefix = {arXiv},
       eprint = {1712.04964},
 primaryClass = {astro-ph.HE},
       adsurl = {https://ui.adsabs.harvard.edu/abs/2018ApJ...857..121Y}
}

@INPROCEEDINGS{Ciotti2012,
       author = {{Ciotti}, Luca and {Ostriker}, Jeremiah P.},
        title = "{AGN Feedback in Elliptical Galaxies: Numerical Simulations}",
    booktitle = {Astrophysics and Space Science Library},
         year = 2012,
       editor = {{Kim}, Dong-Woo and {Pellegrini}, Silvia},
       series = {Astrophysics and Space Science Library},
       volume = {378},
        month = jan,
        pages = {83},
          doi = {10.1007/978-1-4614-0580-1_4},
archivePrefix = {arXiv},
       eprint = {1104.2238},
 primaryClass = {astro-ph.GA},
       adsurl = {https://ui.adsabs.harvard.edu/abs/2012ASSL..378...83C}
}

@ARTICLE{Shakura1973,
       author = {{Shakura}, N.~I. and {Sunyaev}, R.~A.},
        title = "{Black holes in binary systems. Observational appearance.}",
      journal = {\aap},
         year = 1973,
        month = jan,
       volume = {24},
        pages = {337-355},
       adsurl = {https://ui.adsabs.harvard.edu/abs/1973A&A....24..337S}
}

@BOOK{Kato2008,
       author = {{Kato}, S. and {Fukue}, J. and {Mineshige}, S.},
        title = "{Black-Hole Accretion Disks --- Towards a New Paradigm ---}",
         year = 2008,
       adsurl = {https://ui.adsabs.harvard.edu/abs/2008bhad.book.....K},
    publisher = "{Kyoto: Kyoto University Press}"
}

@ARTICLE{Bu2014,
       author = {{Bu}, De-Fu and {Yuan}, Feng},
        title = "{Does the circularization radius exist or not for low-angular-momentum accretion?}",
      journal = {\mnras},
         year = 2014,
        month = jul,
       volume = {442},
       number = {1},
        pages = {917-920},
          doi = {10.1093/mnras/stu917},
archivePrefix = {arXiv},
       eprint = {1405.1489},
 primaryClass = {astro-ph.HE},
       adsurl = {https://ui.adsabs.harvard.edu/abs/2014MNRAS.442..917B}
}

@ARTICLE{Narayan1995,
       author = {{Narayan}, Ramesh and {Yi}, Insu},
        title = "{Advection-dominated Accretion: Underfed Black Holes and Neutron Stars}",
      journal = {\apj},
         year = 1995,
        month = oct,
       volume = {452},
        pages = {710},
          doi = {10.1086/176343},
archivePrefix = {arXiv},
       eprint = {astro-ph/9411059},
 primaryClass = {astro-ph},
       adsurl = {https://ui.adsabs.harvard.edu/abs/1995ApJ...452..710N}
}

@ARTICLE{band90,
       author = {{Band}, I.~M. and {Trzhaskovskaia}, M.~B. and {Verner}, D.~A. and {Iakovlev}, D.~G.},
        title = "{K-shell photoionization cross sections - Calculations and simple fitting formulae}",
      journal = {\aap},
         year = 1990,
        month = oct,
       volume = {237},
       number = {1},
        pages = {267-269},
       adsurl = {https://ui.adsabs.harvard.edu/abs/1990A&A...237..267B}
}

@ARTICLE{gaches23,
       author = {{Gaches}, Brandt A.~L. and {Walch}, Stefanie and {W{\"u}nsch}, Richard and {Mackey}, Jonathan},
        title = "{Tree-based solvers for adaptive mesh refinement code FLASH - IV. An X-ray radiation scheme to couple discrete and diffuse X-ray emission sources to the thermochemistry of the interstellar medium}",
      journal = {\mnras},
         year = 2023,
        month = jul,
       volume = {522},
       number = {3},
        pages = {4674-4690},
          doi = {10.1093/mnras/stad1206},
archivePrefix = {arXiv},
       eprint = {2301.13237},
 primaryClass = {astro-ph.IM},
       adsurl = {https://ui.adsabs.harvard.edu/abs/2023MNRAS.522.4674G}
}

@ARTICLE{yan98,
       author = {{Yan}, M. and {Sadeghpour}, H.~R. and {Dalgarno}, A.},
        title = "{Photoionization Cross Sections of He and H$_{2}$}",
      journal = {\apj},
         year = 1998,
        month = mar,
       volume = {496},
       number = {2},
        pages = {1044-1050},
          doi = {10.1086/305420},
       adsurl = {https://ui.adsabs.harvard.edu/abs/1998ApJ...496.1044Y}
}

@ARTICLE{yan01,
       author = {{Yan}, M. and {Sadeghpour}, H.~R. and {Dalgarno}, A.},
        title = "{Erratum: Photoionization Cross Sections of He and H$_{2}$}",
      journal = {\apj},
         year = 2001,
        month = oct,
       volume = {559},
       number = {2},
        pages = {1194-1194},
          doi = {10.1086/322775},
       adsurl = {https://ui.adsabs.harvard.edu/abs/2001ApJ...559.1194Y}
}

@ARTICLE{verner95,
       author = {{Verner}, D.~A. and {Yakovlev}, D.~G.},
        title = "{Analytic FITS for partial photoionization cross sections.}",
      journal = {\aaps},
         year = 1995,
        month = jan,
       volume = {109},
        pages = {125-133},
       adsurl = {https://ui.adsabs.harvard.edu/abs/1995A&AS..109..125V}
}

@ARTICLE{chianti,
       author = {{Dere}, K.~P. and {Landi}, E. and {Mason}, H.~E. and {Monsignori Fossi}, B.~C. and {Young}, P.~R.},
        title = "{CHIANTI - an atomic database for emission lines}",
      journal = {\aaps},
         year = 1997,
        month = oct,
       volume = {125},
        pages = {149-173},
          doi = {10.1051/aas:1997368},
       adsurl = {https://ui.adsabs.harvard.edu/abs/1997A&AS..125..149D}
}

@ARTICLE{chianti_v11,
       author = {{Dufresne}, R.~P. and {Del Zanna}, G. and {Young}, P.~R. and {Dere}, K.~P. and {Deliporanidou}, E. and {Barnes}, W.~T. and {Landi}, E.},
        title = "{CHIANTI{\textemdash}An Atomic Database for Emission Lines{\textemdash}Paper. XVIII. Version 11, Advanced Ionization Equilibrium Models: Density and Charge Transfer Effects}",
      journal = {\apj},
         year = 2024,
        month = oct,
       volume = {974},
       number = {1},
          eid = {71},
        pages = {71},
          doi = {10.3847/1538-4357/ad6765},
archivePrefix = {arXiv},
       eprint = {2403.16922},
 primaryClass = {astro-ph.SR},
       adsurl = {https://ui.adsabs.harvard.edu/abs/2024ApJ...974...71D}
}

@ARTICLE{lodders09,
       author = {{Lodders}, K. and {Palme}, H. and {Gail}, H.-P.},
        title = "{Abundances of the Elements in the Solar System}",
      journal = {Landolt B{\"o}rnstein},
         year = 2009,
        month = jan,
       volume = {4B},
        pages = {712},
          doi = {10.1007/978-3-540-88055-4_34},
archivePrefix = {arXiv},
       eprint = {0901.1149},
 primaryClass = {astro-ph.EP},
       adsurl = {https://ui.adsabs.harvard.edu/abs/2009LanB...4B..712L}
}

@ARTICLE{draine03a,
       author = {{Draine}, B.~T.},
        title = "{Interstellar Dust Grains}",
      journal = {\araa},
         year = 2003,
        month = jan,
       volume = {41},
        pages = {241-289},
          doi = {10.1146/annurev.astro.41.011802.094840},
archivePrefix = {arXiv},
       eprint = {astro-ph/0304489},
 primaryClass = {astro-ph},
       adsurl = {https://ui.adsabs.harvard.edu/abs/2003ARA&A..41..241D}
}

@ARTICLE{draine03b,
       author = {{Draine}, B.~T.},
        title = "{Scattering by Interstellar Dust Grains. I. Optical and Ultraviolet}",
      journal = {\apj},
         year = 2003,
        month = dec,
       volume = {598},
       number = {2},
        pages = {1017-1025},
          doi = {10.1086/379118},
archivePrefix = {arXiv},
       eprint = {astro-ph/0304060},
 primaryClass = {astro-ph},
       adsurl = {https://ui.adsabs.harvard.edu/abs/2003ApJ...598.1017D}
}

@ARTICLE{draine03c,
       author = {{Draine}, B.~T.},
        title = "{Scattering by Interstellar Dust Grains. II. X-Rays}",
      journal = {\apj},
         year = 2003,
        month = dec,
       volume = {598},
       number = {2},
        pages = {1026-1037},
          doi = {10.1086/379123},
archivePrefix = {arXiv},
       eprint = {astro-ph/0308251},
 primaryClass = {astro-ph},
       adsurl = {https://ui.adsabs.harvard.edu/abs/2003ApJ...598.1026D}
}

@ARTICLE{mackey19,
       author = {{Mackey}, Jonathan and {Walch}, Stefanie and {Seifried}, Daniel and {Glover}, Simon C.~O. and {W{\"u}nsch}, Richard and {Aharonian}, Felix},
        title = "{Non-equilibrium chemistry and destruction of CO by X-ray flares}",
      journal = {\mnras},
         year = 2019,
        month = jun,
       volume = {486},
       number = {1},
        pages = {1094-1122},
          doi = {10.1093/mnras/stz902},
archivePrefix = {arXiv},
       eprint = {1803.10367},
 primaryClass = {astro-ph.GA},
       adsurl = {https://ui.adsabs.harvard.edu/abs/2019MNRAS.486.1094M}
}

@ARTICLE{dalgarno99,
       author = {{Dalgarno}, A. and {Yan}, Min and {Liu}, Weihong},
        title = "{Electron Energy Deposition in a Gas Mixture of Atomic and Molecular Hydrogen and Helium}",
      journal = {\apjs},
         year = 1999,
        month = nov,
       volume = {125},
       number = {1},
        pages = {237-256},
          doi = {10.1086/313267},
       adsurl = {https://ui.adsabs.harvard.edu/abs/1999ApJS..125..237D}
}

@ARTICLE{glover03,
       author = {{Glover}, Simon C.~O.},
        title = "{Comparing Gas-Phase and Grain-catalyzed H$_{2}$ Formation}",
      journal = {\apj},
         year = 2003,
        month = feb,
       volume = {584},
       number = {1},
        pages = {331-338},
          doi = {10.1086/345684},
archivePrefix = {arXiv},
       eprint = {astro-ph/0210493},
 primaryClass = {astro-ph},
       adsurl = {https://ui.adsabs.harvard.edu/abs/2003ApJ...584..331G}
}

@ARTICLE{palla83,
       author = {{Palla}, F. and {Salpeter}, E.~E. and {Stahler}, S.~W.},
        title = "{Primordial star formation - The role of molecular hydrogen}",
      journal = {\apj},
         year = 1983,
        month = aug,
       volume = {271},
        pages = {632-641},
          doi = {10.1086/161231},
       adsurl = {https://ui.adsabs.harvard.edu/abs/1983ApJ...271..632P}
}

@ARTICLE{gc12,
       author = {{Glover}, Simon C.~O. and {Clark}, Paul C.},
        title = "{Approximations for modelling CO chemistry in giant molecular clouds: a comparison of approaches}",
      journal = {\mnras},
         year = 2012,
        month = mar,
       volume = {421},
       number = {1},
        pages = {116-131},
          doi = {10.1111/j.1365-2966.2011.20260.x},
archivePrefix = {arXiv},
       eprint = {1102.0670},
 primaryClass = {astro-ph.GA},
       adsurl = {https://ui.adsabs.harvard.edu/abs/2012MNRAS.421..116G}
}

@ARTICLE{nl97,
       author = {{Nelson}, Richard P. and {Langer}, William D.},
        title = "{The Dynamics of Low-Mass Molecular Clouds in External Radiation Fields}",
      journal = {\apj},
         year = 1997,
        month = jun,
       volume = {482},
       number = {2},
        pages = {796-826},
          doi = {10.1086/304167},
       adsurl = {https://ui.adsabs.harvard.edu/abs/1997ApJ...482..796N}
}

@ARTICLE{gm07,
       author = {{Glover}, Simon C.~O. and {Mac Low}, Mordecai-Mark},
        title = "{Simulating the Formation of Molecular Clouds. I. Slow Formation by Gravitational Collapse from Static Initial Conditions}",
      journal = {\apjs},
         year = 2007,
        month = apr,
       volume = {169},
       number = {2},
        pages = {239-268},
          doi = {10.1086/512238},
archivePrefix = {arXiv},
       eprint = {astro-ph/0605120},
 primaryClass = {astro-ph},
       adsurl = {https://ui.adsabs.harvard.edu/abs/2007ApJS..169..239G}
}

@ARTICLE{abel97,
       author = {{Abel}, Tom and {Anninos}, Peter and {Zhang}, Yu and {Norman}, Michael L.},
        title = "{Modeling primordial gas in numerical cosmology}",
      journal = {\na},
         year = 1997,
        month = aug,
       volume = {2},
       number = {3},
        pages = {181-207},
          doi = {10.1016/S1384-1076(97)00010-9},
archivePrefix = {arXiv},
       eprint = {astro-ph/9608040},
 primaryClass = {astro-ph},
       adsurl = {https://ui.adsabs.harvard.edu/abs/1997NewA....2..181A}
}

@PROCEEDINGS{janev87,
        title = "{Elementary processes in hydrogen-helium plasmas: Cross sections and reaction rate coefficients}",
    booktitle = {Research supported by DOE},
         year = 1987,
       editor = {{Janev}, Ratko K. and {Langer}, William D. and {Post}, Jr., Douglas E. and {Evans}, Jr., Kenneth},
       volume = {4},
        month = jan,
       adsurl = {https://ui.adsabs.harvard.edu/abs/1987sv......4.....J}
}

@ARTICLE{fer92,
       author = {{Ferland}, G.~J. and {Peterson}, B.~M. and {Horne}, K. and {Welsh}, W.~F. and {Nahar}, S.~N.},
        title = "{Anisotropic Line Emission and the Geometry of the Broad-Line Region in Active Galactic Nuclei}",
      journal = {\apj},
         year = 1992,
        month = mar,
       volume = {387},
        pages = {95},
          doi = {10.1086/171063},
       adsurl = {https://ui.adsabs.harvard.edu/abs/1992ApJ...387...95F}
}

@ARTICLE{wd01a,
       author = {{Weingartner}, Joseph C. and {Draine}, B.~T.},
        title = "{Electron-Ion Recombination on Grains and Polycyclic Aromatic Hydrocarbons}",
      journal = {\apj},
         year = 2001,
        month = dec,
       volume = {563},
       number = {2},
        pages = {842-852},
          doi = {10.1086/324035},
archivePrefix = {arXiv},
       eprint = {astro-ph/0105237},
 primaryClass = {astro-ph},
       adsurl = {https://ui.adsabs.harvard.edu/abs/2001ApJ...563..842W}
}

@ARTICLE{wd01b,
       author = {{Weingartner}, Joseph C. and {Draine}, B.~T.},
        title = "{Dust Grain-Size Distributions and Extinction in the Milky Way, Large Magellanic Cloud, and Small Magellanic Cloud}",
      journal = {\apj},
         year = 2001,
        month = feb,
       volume = {548},
       number = {1},
        pages = {296-309},
          doi = {10.1086/318651},
archivePrefix = {arXiv},
       eprint = {astro-ph/0008146},
 primaryClass = {astro-ph},
       adsurl = {https://ui.adsabs.harvard.edu/abs/2001ApJ...548..296W}
}

@ARTICLE{wish79,
       author = {{Wishart}, A.~W.},
        title = "{The bound-free photo-detachment cross-section of H-}",
      journal = {\mnras},
         year = 1979,
        month = may,
       volume = {187},
        pages = {59P-61},
          doi = {10.1093/mnras/187.1.59P},
       adsurl = {https://ui.adsabs.harvard.edu/abs/1979MNRAS.187P..59W}
}

@ARTICLE{kreckel10,
       author = {{Kreckel}, H. and {Bruhns}, H. and {{\v{C}}{\'\i}{\v{z}}ek}, M. and {Glover}, S.~C.~O. and {Miller}, K.~A. and {Urbain}, X. and {Savin}, D.~W.},
        title = "{Experimental Results for H$_{2}$ Formation from H$^{-}$ and H and Implications for First Star Formation}",
      journal = {Science},
         year = 2010,
        month = jul,
       volume = {329},
       number = {5987},
        pages = {69},
          doi = {10.1126/science.1187191},
       adsurl = {https://ui.adsabs.harvard.edu/abs/2010Sci...329...69K}
}

@ARTICLE{croft99,
       author = {{Croft}, H. and {Dickinson}, A.~S. and {Gadea}, F.~X.},
        title = "{Rate coefficients for the Li\^+/H\^- and Li\^-/H\^+ mutual neutralization reactions}",
      journal = {\mnras},
         year = 1999,
        month = apr,
       volume = {304},
       number = {2},
        pages = {327-329},
          doi = {10.1046/j.1365-8711.1999.02346.x},
       adsurl = {https://ui.adsabs.harvard.edu/abs/1999MNRAS.304..327C}
}

@ARTICLE{peter23,
       author = {{Peter}, Toni and {Klessen}, Ralf S. and {Kanschat}, Guido and {Glover}, Simon C.~O. and {Bastian}, Peter},
        title = "{The sweep method for radiative transfer in AREPO}",
      journal = {\mnras},
         year = 2023,
        month = mar,
       volume = {519},
       number = {3},
        pages = {4263-4278},
          doi = {10.1093/mnras/stac3034},
archivePrefix = {arXiv},
       eprint = {2207.12848},
 primaryClass = {astro-ph.IM},
       adsurl = {https://ui.adsabs.harvard.edu/abs/2023MNRAS.519.4263P}
}

@ARTICLE{gp98,
       author = {{Galli}, Daniele and {Palla}, Francesco},
        title = "{The chemistry of the early Universe}",
      journal = {\aap},
         year = 1998,
        month = jul,
       volume = {335},
        pages = {403-420},
          doi = {10.48550/arXiv.astro-ph/9803315},
archivePrefix = {arXiv},
       eprint = {astro-ph/9803315},
 primaryClass = {astro-ph},
       adsurl = {https://ui.adsabs.harvard.edu/abs/1998A&A...335..403G}
}

@ARTICLE{coppola11,
       author = {{Coppola}, Carla M. and {Longo}, Savino and {Capitelli}, Mario and {Palla}, Francesco and {Galli}, Daniele},
        title = "{Vibrational Level Population of H$_{2}$ and H$^{+}$ $_{2}$ in the Early Universe}",
      journal = {\apjs},
         year = 2011,
        month = mar,
       volume = {193},
       number = {1},
          eid = {7},
        pages = {7},
          doi = {10.1088/0067-0049/193/1/7},
archivePrefix = {arXiv},
       eprint = {1103.3586},
 primaryClass = {astro-ph.CO},
       adsurl = {https://ui.adsabs.harvard.edu/abs/2011ApJS..193....7C}
}

@ARTICLE{hp06,
       author = {{Hirata}, Christopher M. and {Padmanabhan}, Nikhil},
        title = "{Cosmological production of H$_{2}$ before the formation of the first galaxies}",
      journal = {\mnras},
         year = 2006,
        month = nov,
       volume = {372},
       number = {3},
        pages = {1175-1186},
          doi = {10.1111/j.1365-2966.2006.10924.x},
archivePrefix = {arXiv},
       eprint = {astro-ph/0606437},
 primaryClass = {astro-ph},
       adsurl = {https://ui.adsabs.harvard.edu/abs/2006MNRAS.372.1175H}
}

@ARTICLE{p78,
       author = {{Poulaert}, G. and {Brouillard}, F. and {Claeys}, W. and {McGowan}, J.~W. and {Van Wassenhove}, G.},
        title = "{H$_{2}$$^{+}$ formation in low energy H$^{+}$-H$^{-}$ collisions}",
      journal = {Journal of Physics B Atomic Molecular Physics},
         year = 1978,
        month = nov,
       volume = {11},
       number = {21},
        pages = {L671-L673},
          doi = {10.1088/0022-3700/11/21/006},
       adsurl = {https://ui.adsabs.harvard.edu/abs/1978JPhB...11L.671P}
}

@ARTICLE{latif15,
       author = {{Latif}, M.~A. and {Bovino}, S. and {Grassi}, T. and {Schleicher}, D.~R.~G. and {Spaans}, M.},
        title = "{How realistic UV spectra and X-rays suppress the abundance of direct collapse black holes}",
      journal = {\mnras},
         year = 2015,
        month = jan,
       volume = {446},
       number = {3},
        pages = {3163-3177},
          doi = {10.1093/mnras/stu2244},
archivePrefix = {arXiv},
       eprint = {1408.3061},
 primaryClass = {astro-ph.GA},
       adsurl = {https://ui.adsabs.harvard.edu/abs/2015MNRAS.446.3163L}
}

@ARTICLE{hs98,
       author = {{Hummer}, D.~G. and {Storey}, P.~J.},
        title = "{Recombination of helium-like ions - I. Photoionization cross-sections and total recombination and cooling coefficients for atomic helium}",
      journal = {\mnras},
         year = 1998,
        month = jul,
       volume = {297},
       number = {4},
        pages = {1073-1078},
          doi = {10.1046/j.1365-8711.1998.2970041073.x},
       adsurl = {https://ui.adsabs.harvard.edu/abs/1998MNRAS.297.1073H}
}

@ARTICLE{s94,
       author = {{Schneider}, I.~F. and {Dulieu}, O. and {Giusti-Suzor}, A. and {Roueff}, E.},
        title = "{Dissociative Recombination of H + 2 Molecular Ions in Hydrogen Plasmas between 20 K and 4000 K}",
      journal = {\apj},
         year = 1994,
        month = apr,
       volume = {424},
        pages = {983},
          doi = {10.1086/173948},
       adsurl = {https://ui.adsabs.harvard.edu/abs/1994ApJ...424..983S}
}

@ARTICLE{clark11,
       author = {{Clark}, Paul C. and {Glover}, Simon C.~O. and {Klessen}, Ralf S. and {Bromm}, Volker},
        title = "{Gravitational Fragmentation in Turbulent Primordial Gas and the Initial Mass Function of Population III Stars}",
      journal = {\apj},
         year = 2011,
        month = feb,
       volume = {727},
       number = {2},
          eid = {110},
        pages = {110},
          doi = {10.1088/0004-637X/727/2/110},
archivePrefix = {arXiv},
       eprint = {1006.1508},
 primaryClass = {astro-ph.GA},
       adsurl = {https://ui.adsabs.harvard.edu/abs/2011ApJ...727..110C}
}

@ARTICLE{hm79,
       author = {{Hollenbach}, D. and {McKee}, C.~F.},
        title = "{Molecule formation and infrared emission in fast interstellar shocks. I. Physical processes.}",
      journal = {\apjs},
         year = 1979,
        month = nov,
       volume = {41},
        pages = {555-592},
          doi = {10.1086/190631},
       adsurl = {https://ui.adsabs.harvard.edu/abs/1979ApJS...41..555H}
}

@article{tt02,
    author = {{Trevisan}, C.~S. and {Tennyson}, J.},
    title = {},
    journal = {Plasma Phys.\ Control.\ Fusion},
    year = {2002},
    volume = 44,
    pages = 1263
}

@ARTICLE{kah79,
       author = {{Karpas}, Z. and {Anicich}, V. and {Huntress}, W.~T.},
        title = "{An ion cyclotron resonance study of reactions of ions with hydrogen atoms}",
      journal = {\jcp},
         year = 1979,
        month = mar,
       volume = {70},
       number = {6},
        pages = {2877-2881},
          doi = {10.1063/1.437823},
       adsurl = {https://ui.adsabs.harvard.edu/abs/1979JChPh..70.2877K}
}

@ARTICLE{savin04b,
       author = {{Savin}, Daniel Wolf and {Krsti{\'c}}, Predrag S. and {Haiman}, Zolt{\'a}n and {Stancil}, Phillip C.},
        title = "{Erratum: ``Rate Coefficient for H$^{+}$ + H$_{2}$(X$^{1}${\ensuremath{\Sigma}}$^{+}$$_{g}$, {\ensuremath{\nu}} = 0, J = 0) --> H(1s) + H$^{+}$$_{2}$ Charge Transfer and Some Cosmological Implications`` (<A href=''/abs/2004ApJ...606L.167S''>ApJ, 606, L167 [2004]</A>)}",
      journal = {\apjl},
         year = 2004,
        month = jun,
       volume = {607},
       number = {2},
        pages = {L147-L147},
          doi = {10.1086/421873},
       adsurl = {https://ui.adsabs.harvard.edu/abs/2004ApJ...607L.147S}
}

@ARTICLE{savin04a,
       author = {{Savin}, Daniel Wolf and {Krsti{\'c}}, Predrag S. and {Haiman}, Zolt{\'a}n and {Stancil}, Phillip C.},
        title = "{Rate Coefficient for H$^{+}$ + H$_{2}$(X$^{1}${\ensuremath{\Sigma}}$^{+}$$_{g}$, {\ensuremath{\nu}} = 0, J = 0) --> H(1s) + H$^{+}$$_{2}$ Charge Transfer and Some Cosmological Implications}",
      journal = {\apjl},
         year = 2004,
        month = may,
       volume = {606},
       number = {2},
        pages = {L167-L170},
          doi = {10.1086/421108},
archivePrefix = {arXiv},
       eprint = {astro-ph/0404288},
 primaryClass = {astro-ph},
       adsurl = {https://ui.adsabs.harvard.edu/abs/2004ApJ...606L.167S}
}

@ARTICLE{sa67,
       author = {{Schulz}, G.~J. and {Asundi}, R.~K.},
        title = "{Isotope Effect in the Dissociative Attachment in H$_{2}$ at Low Energy}",
      journal = {Physical Review},
         year = 1967,
        month = jun,
       volume = {158},
       number = {1},
        pages = {25-29},
          doi = {10.1103/PhysRev.158.25},
       adsurl = {https://ui.adsabs.harvard.edu/abs/1967PhRv..158...25S}
}

@ARTICLE{ms86,
       author = {{Mac Low}, M.-M. and {Shull}, J.~M.},
        title = "{Molecular Processes and Gravitational Collapse in Intergalactic Shocks}",
      journal = {\apj},
         year = 1986,
        month = mar,
       volume = {302},
        pages = {585},
          doi = {10.1086/164017},
       adsurl = {https://ui.adsabs.harvard.edu/abs/1986ApJ...302..585M}
}

@ARTICLE{mkm98,
       author = {{Martin}, P.~G. and {Keogh}, W.~J. and {Mandy}, M.~E.},
        title = "{Collision-induced Dissociation of Molecular Hydrogen at Low Densities}",
      journal = {\apj},
         year = 1998,
        month = may,
       volume = {499},
       number = {2},
        pages = {793-798},
          doi = {10.1086/305665},
       adsurl = {https://ui.adsabs.harvard.edu/abs/1998ApJ...499..793M}
}

@ARTICLE{msm96,
       author = {{Martin}, P.~G. and {Schwarz}, D.~H. and {Mandy}, M.~E.},
        title = "{Master Equation Studies of the Collisional Excitation and Dissociation of H$_{2}$ Molecules by H Atoms}",
      journal = {\apj},
         year = 1996,
        month = apr,
       volume = {461},
        pages = {265},
          doi = {10.1086/177053},
       adsurl = {https://ui.adsabs.harvard.edu/abs/1996ApJ...461..265M}
}

@PHDTHESIS{b84,
       author = {{Barlow}, Stephan E.},
        title = "{The Dynamics of Stored Ions and Low Temperature Ion-Molecule Reactions}",
       school = {University of Colorado, Boulder},
         year = 1984,
        month = jan,
       adsurl = {https://ui.adsabs.harvard.edu/abs/1984PhDT.......142B}
}

@ARTICLE{b06,
       author = {{Badnell}, N.~R.},
        title = "{Radiative Recombination Data for Modeling Dynamic Finite-Density Plasmas}",
      journal = {\apjs},
         year = 2006,
        month = dec,
       volume = {167},
       number = {2},
        pages = {334-342},
          doi = {10.1086/508465},
archivePrefix = {arXiv},
       eprint = {astro-ph/0604144},
 primaryClass = {astro-ph},
       adsurl = {https://ui.adsabs.harvard.edu/abs/2006ApJS..167..334B}
}

@ARTICLE{z89,
       author = {{Zygelman}, B. and {Dalgarno}, A. and {Kimura}, M. and {Lane}, N.~F.},
        title = "{Radiative and nonradiative charge transfer in He$^{ + }$+H collisions at low energy}",
      journal = {\pra},
         year = 1989,
        month = sep,
       volume = {40},
       number = {5},
        pages = {2340-2345},
          doi = {10.1103/PhysRevA.40.2340},
       adsurl = {https://ui.adsabs.harvard.edu/abs/1989PhRvA..40.2340Z}
}

@ARTICLE{k93,
       author = {{Kimura}, M. and {Lane}, N.~F. and {Dalgarno}, A. and {Dixson}, R.~G.},
        title = "{Rate Coefficients for Momentum Transfer, Charge Transfer, and Radiative Association Processes in Collisions of H + with He below 10 5 K}",
      journal = {\apj},
         year = 1993,
        month = mar,
       volume = {405},
        pages = {801},
          doi = {10.1086/172410},
       adsurl = {https://ui.adsabs.harvard.edu/abs/1993ApJ...405..801K}
}

@ARTICLE{pdan89,
       author = {{Petuchowski}, S.~J. and {Dwek}, E. and {Allen}, Jr., J.~E. and {Nuth}, III, J.~A.},
        title = "{CO Formation in the Metal-rich Ejecta of SN 1987A}",
      journal = {\apj},
         year = 1989,
        month = jul,
       volume = {342},
        pages = {406},
          doi = {10.1086/167601},
       adsurl = {https://ui.adsabs.harvard.edu/abs/1989ApJ...342..406P}
}

@ARTICLE{glover10,
       author = {{Glover}, S.~C.~O. and {Federrath}, C. and {Mac Low}, M.-M. and {Klessen}, R.~S.},
        title = "{Modelling CO formation in the turbulent interstellar medium}",
      journal = {\mnras},
         year = 2010,
        month = may,
       volume = {404},
       number = {1},
        pages = {2-29},
          doi = {10.1111/j.1365-2966.2009.15718.x},
archivePrefix = {arXiv},
       eprint = {0907.4081},
 primaryClass = {astro-ph.SR},
       adsurl = {https://ui.adsabs.harvard.edu/abs/2010MNRAS.404....2G}
}

@ARTICLE{prasad83,
       author = {{Prasad}, S.~S. and {Tarafdar}, S.~P.},
        title = "{UV radiation field inside dense clouds - Its possible existence and chemical implications}",
      journal = {\apj},
         year = 1983,
        month = apr,
       volume = {267},
        pages = {603-609},
          doi = {10.1086/160896},
       adsurl = {https://ui.adsabs.harvard.edu/abs/1983ApJ...267..603P}
}

@ARTICLE{ph94,
       author = {{Peart}, B. and {Hayton}, D.~A.},
        title = "{Merged beam measurements of the mutual neutralization of He$^{+}$/H$^{-}$ and Li$^{+}$/D$^{-}$ ions}",
      journal = {Journal of Physics B Atomic Molecular Physics},
         year = 1994,
        month = jun,
       volume = {27},
       number = {12},
        pages = {2551-2556},
          doi = {10.1088/0953-4075/27/12/013},
       adsurl = {https://ui.adsabs.harvard.edu/abs/1994JPhB...27.2551P}
}

@ARTICLE{umist12,
       author = {{McElroy}, D. and {Walsh}, C. and {Markwick}, A.~J. and {Cordiner}, M.~A. and {Smith}, K. and {Millar}, T.~J.},
        title = "{The UMIST database for astrochemistry 2012}",
      journal = {\aap},
         year = 2013,
        month = feb,
       volume = {550},
          eid = {A36},
        pages = {A36},
          doi = {10.1051/0004-6361/201220465},
archivePrefix = {arXiv},
       eprint = {1212.6362},
 primaryClass = {astro-ph.SR},
       adsurl = {https://ui.adsabs.harvard.edu/abs/2013A&A...550A..36M}
}

@ARTICLE{jaura20,
       author = {{Jaura}, Ondrej and {Magg}, Mattis and {Glover}, Simon C.~O. and {Klessen}, Ralf S.},
        title = "{SPRAI-II: multifrequency radiative transfer for variable gas densities}",
      journal = {\mnras},
         year = 2020,
        month = dec,
       volume = {499},
       number = {3},
        pages = {3594-3609},
          doi = {10.1093/mnras/staa3054},
       adsurl = {https://ui.adsabs.harvard.edu/abs/2020MNRAS.499.3594J}
}

@ARTICLE{db96,
       author = {{Draine}, B.~T. and {Bertoldi}, Frank},
        title = "{Structure of Stationary Photodissociation Fronts}",
      journal = {\apj},
         year = 1996,
        month = sep,
       volume = {468},
        pages = {269},
          doi = {10.1086/177689},
archivePrefix = {arXiv},
       eprint = {astro-ph/9603032},
 primaryClass = {astro-ph},
       adsurl = {https://ui.adsabs.harvard.edu/abs/1996ApJ...468..269D}
}

@ARTICLE{liu12,
       author = {{Liu}, Xianming and {Shemansky}, Donald E.},
        title = "{Nondissociative electron and photon ionization cross sections of molecular hydrogen and deuterium}",
      journal = {Journal of Physics B Atomic Molecular Physics},
         year = 2012,
        month = may,
       volume = {45},
       number = {9},
          eid = {095203},
        pages = {095203},
          doi = {10.1088/0953-4075/45/9/095203},
       adsurl = {https://ui.adsabs.harvard.edu/abs/2012JPhB...45i5203L}
}

@BOOK{osterbrock89,
       author = {{Osterbrock}, Donald E.},
        title = "{Astrophysics of gaseous nebulae and active galactic nuclei}",
         year = 1989,
         publisher = {University Science Books},
       adsurl = {https://ui.adsabs.harvard.edu/abs/1989agna.book.....O}
}

@ARTICLE{verner96,
       author = {{Verner}, D.~A. and {Ferland}, G.~J. and {Korista}, K.~T. and {Yakovlev}, D.~G.},
        title = "{Atomic Data for Astrophysics. II. New Analytic Fits for Photoionization Cross Sections of Atoms and Ions}",
      journal = {\apj},
         year = 1996,
        month = jul,
       volume = {465},
        pages = {487},
          doi = {10.1086/177435},
archivePrefix = {arXiv},
       eprint = {astro-ph/9601009},
 primaryClass = {astro-ph},
       adsurl = {https://ui.adsabs.harvard.edu/abs/1996ApJ...465..487V}
}

@ARTICLE{schaerer02,
       author = {{Schaerer}, D.},
        title = "{On the properties of massive Population III stars and metal-free stellar populations}",
      journal = {\aap},
         year = 2002,
        month = jan,
       volume = {382},
        pages = {28-42},
          doi = {10.1051/0004-6361:20011619},
archivePrefix = {arXiv},
       eprint = {astro-ph/0110697},
 primaryClass = {astro-ph},
       adsurl = {https://ui.adsabs.harvard.edu/abs/2002A&A...382...28S}
}

@ARTICLE{burton90,
       author = {{Burton}, Michael G. and {Hollenbach}, D.~J. and {Tielens}, A.~G.~G.~M.},
        title = "{Line Emission from Clumpy Photodissociation Regions}",
      journal = {\apj},
         year = 1990,
        month = dec,
       volume = {365},
        pages = {620},
          doi = {10.1086/169516},
       adsurl = {https://ui.adsabs.harvard.edu/abs/1990ApJ...365..620B}
}

@ARTICLE{wolfire03,
       author = {{Wolfire}, Mark G. and {McKee}, Christopher F. and {Hollenbach}, David and {Tielens}, A.~G.~G.~M.},
        title = "{Neutral Atomic Phases of the Interstellar Medium in the Galaxy}",
      journal = {\apj},
         year = 2003,
        month = apr,
       volume = {587},
       number = {1},
        pages = {278-311},
          doi = {10.1086/368016},
archivePrefix = {arXiv},
       eprint = {astro-ph/0207098},
 primaryClass = {astro-ph},
       adsurl = {https://ui.adsabs.harvard.edu/abs/2003ApJ...587..278W}
}

@ARTICLE{narayanan25,
       author = {{Narayanan}, Desika and {Torrey}, Paul and {Stark}, Daniel and {Chisholm}, John and {Finkelstein}, Steven and {Garcia}, Alex and {Kelley-Derzon}, Jessica and {Marinacci}, Federico and {Sales}, Laura and {Savitch}, Ethan and {Vogelsberger}, Mark and {Zimmerman}, Dhruv},
        title = "{The Growth of Dust in Galaxies in the First Billion Years with Applications to Blue Monsters}",
      journal = {arXiv e-prints},
         year = 2025,
        month = sep,
          eid = {arXiv:2509.18266},
        pages = {arXiv:2509.18266},
          doi = {10.48550/arXiv.2509.18266},
archivePrefix = {arXiv},
       eprint = {2509.18266},
 primaryClass = {astro-ph.GA},
       adsurl = {https://ui.adsabs.harvard.edu/abs/2025arXiv250918266N}
}

@article{dvode,
author = {Brown, Peter N. and Byrne, George D. and Hindmarsh, Alan C.},
title = {VODE: A Variable-Coefficient ODE Solver},
journal = {SIAM Journal on Scientific and Statistical Computing},
volume = {10},
number = {5},
pages = {1038-1051},
year = {1989}
}

@ARTICLE{umist99,
       author = {{Le Teuff}, Y.~H. and {Millar}, T.~J. and {Markwick}, A.~J.},
        title = "{The UMIST database for astrochemistry 1999}",
      journal = {\aaps},
         year = 2000,
        month = oct,
       volume = {146},
        pages = {157-168},
          doi = {10.1051/aas:2000265},
       adsurl = {https://ui.adsabs.harvard.edu/abs/2000A&AS..146..157L}
}

@ARTICLE{sv02,
       author = {{Silva}, A.~I. and {Viegas}, S.~M.},
        title = "{Physical conditions in quasi-stellar object absorbers from fine-structure absorption lines}",
      journal = {\mnras},
         year = 2002,
        month = jan,
       volume = {329},
       number = {1},
        pages = {135-148},
          doi = {10.1046/j.1365-8711.2002.04956.x},
archivePrefix = {arXiv},
       eprint = {astro-ph/0012323},
 primaryClass = {astro-ph},
       adsurl = {https://ui.adsabs.harvard.edu/abs/2002MNRAS.329..135S}
}

@ARTICLE{akd07,
       author = {{Abrahamsson}, E. and {Krems}, R.~V. and {Dalgarno}, A.},
        title = "{Fine-Structure Excitation of O I and C I by Impact with Atomic Hydrogen}",
      journal = {\apj},
         year = 2007,
        month = jan,
       volume = {654},
       number = {2},
        pages = {1171-1174},
          doi = {10.1086/509631},
       adsurl = {https://ui.adsabs.harvard.edu/abs/2007ApJ...654.1171A}
}

@ARTICLE{bbt98,
       author = {{Bell}, K.~L. and {Berrington}, K.~A. and {Thomas}, M.~R.~J.},
        title = "{Electron impact excitation of the ground-state \^3P fine-structure levels in atomic oxygen}",
      journal = {\mnras},
         year = 1998,
        month = feb,
       volume = {293},
       number = {4},
        pages = {L83-L87},
          doi = {10.1046/j.1365-8711.1998.01364.x},
       adsurl = {https://ui.adsabs.harvard.edu/abs/1998MNRAS.293L..83B}
}

@ARTICLE{black81,
       author = {{Black}, J.~H.},
        title = "{The physical state of primordial intergalactic clouds}",
      journal = {\mnras},
         year = 1981,
        month = nov,
       volume = {197},
        pages = {553-563},
          doi = {10.1093/mnras/197.3.553},
       adsurl = {https://ui.adsabs.harvard.edu/abs/1981MNRAS.197..553B}
}

@ARTICLE{dk91,
       author = {{Dufton}, P.~L. and {Kingston}, A.~E.},
        title = "{Effective collision strengths for Si II.}",
      journal = {\mnras},
         year = 1991,
        month = feb,
       volume = {248},
        pages = {827-828},
          doi = {10.1093/mnras/248.4.827},
       adsurl = {https://ui.adsabs.harvard.edu/abs/1991MNRAS.248..827D}
}

@ARTICLE{fl77,
       author = {{Flower}, D.~R. and {Launay}, J.~M.},
        title = "{Molecular collision processes. II. Excitation of the fine-structure transition of C$^{+}$ in collisions with H$_{2}$ (interstellar medium application)}",
      journal = {Journal of Physics B Atomic Molecular Physics},
         year = 1977,
        month = dec,
       volume = {10},
       number = {18},
        pages = {3673-3681},
          doi = {10.1088/0022-3700/10/18/024},
       adsurl = {https://ui.adsabs.harvard.edu/abs/1977JPhB...10.3673F}
}

@ARTICLE{ga08,
       author = {{Glover}, S.~C.~O. and {Abel}, T.},
        title = "{Uncertainties in H$_{2}$ and HD chemistry and cooling and their role in early structure formation}",
      journal = {\mnras},
         year = 2008,
        month = aug,
       volume = {388},
       number = {4},
        pages = {1627-1651},
          doi = {10.1111/j.1365-2966.2008.13224.x},
archivePrefix = {arXiv},
       eprint = {0803.1768},
 primaryClass = {astro-ph},
       adsurl = {https://ui.adsabs.harvard.edu/abs/2008MNRAS.388.1627G}
}

@ARTICLE{k86,
       author = {{Keenan}, F.~P. and {Lennon}, D.~J. and {Johnson}, C.~T. and {Kingston}, A.~E.},
        title = "{Fine-structure population ratios for the 2P ground state of C II}",
      journal = {\mnras},
         year = 1986,
        month = may,
       volume = {220},
        pages = {571-576},
          doi = {10.1093/mnras/220.3.571},
       adsurl = {https://ui.adsabs.harvard.edu/abs/1986MNRAS.220..571K}
}

@ARTICLE{nk93,
       author = {{Neufeld}, David A. and {Kaufman}, Michael J.},
        title = "{Radiative Cooling of Warm Molecular Gas}",
      journal = {\apj},
         year = 1993,
        month = nov,
       volume = {418},
        pages = {263},
          doi = {10.1086/173388},
       adsurl = {https://ui.adsabs.harvard.edu/abs/1993ApJ...418..263N}
}

@ARTICLE{nlm95,
       author = {{Neufeld}, David A. and {Lepp}, Stephen and {Melnick}, Gary J.},
        title = "{Thermal Balance in Dense Molecular Clouds: Radiative Cooling Rates and Emission-Line Luminosities}",
      journal = {\apjs},
         year = 1995,
        month = sep,
       volume = {100},
        pages = {132},
          doi = {10.1086/192211},
       adsurl = {https://ui.adsabs.harvard.edu/abs/1995ApJS..100..132N}
}

@ARTICLE{p90,
       author = {{Pequignot}, D.},
        title = "{Populations of the O I metastable levels}",
      journal = {\aap},
         year = 1990,
        month = may,
       volume = {231},
       number = {2},
        pages = {499-508},
       adsurl = {https://ui.adsabs.harvard.edu/abs/1990A&A...231..499P}
}

@MISC{p96,
       author = {{Pequignot}, D.},
        title = "{(Erratum) Populations of the O I metastable levels.}",
         year = 1996,
        month = sep,
        pages = {1026-1026},
    publisher = {EDP},
       adsurl = {https://ui.adsabs.harvard.edu/abs/1996A&A...313.1026P}
}

@ARTICLE{r90,
       author = {{Roueff}, E.},
        title = "{Excitation of forbidden SI II fine structure transition by atomic hydrogen}",
      journal = {\aap},
         year = 1990,
        month = aug,
       volume = {234},
       number = {1-2},
        pages = {567},
       adsurl = {https://ui.adsabs.harvard.edu/abs/1990A&A...234..567R}
}

@ARTICLE{cen92,
       author = {{Cen}, Renyue},
        title = "{A Hydrodynamic Approach to Cosmology: Methodology}",
      journal = {\apjs},
         year = 1992,
        month = feb,
       volume = {78},
        pages = {341},
          doi = {10.1086/191630},
       adsurl = {https://ui.adsabs.harvard.edu/abs/1992ApJS...78..341C}
}

@ARTICLE{wb02,
       author = {{Wilson}, N.~J. and {Bell}, K.~L.},
        title = "{Effective collision strengths for ground-state and 2s$^{2}$2p-2s2p$^{2}$ fine-structure transitions in CII}",
      journal = {\mnras},
         year = 2002,
        month = dec,
       volume = {337},
       number = {3},
        pages = {1027-1034},
          doi = {10.1046/j.1365-8711.2002.05982.x},
       adsurl = {https://ui.adsabs.harvard.edu/abs/2002MNRAS.337.1027W}
}

@ARTICLE{hm89,
       author = {{Hollenbach}, David and {McKee}, Christopher F.},
        title = "{Molecule Formation and Infrared Emission in Fast Interstellar Shocks. III. Results for J Shocks in Molecular Clouds}",
      journal = {\apj},
         year = 1989,
        month = jul,
       volume = {342},
        pages = {306},
          doi = {10.1086/167595},
       adsurl = {https://ui.adsabs.harvard.edu/abs/1989ApJ...342..306H}
}

@ARTICLE{gj07,
       author = {{Glover}, S.~C.~O. and {Jappsen}, A.-K.},
        title = "{Star Formation at Very Low Metallicity. I. Chemistry and Cooling at Low Densities}",
      journal = {\apj},
         year = 2007,
        month = sep,
       volume = {666},
       number = {1},
        pages = {1-19},
          doi = {10.1086/519445},
archivePrefix = {arXiv},
       eprint = {0705.0182},
 primaryClass = {astro-ph},
       adsurl = {https://ui.adsabs.harvard.edu/abs/2007ApJ...666....1G}
}

@ARTICLE{gf12,
       author = {{Gnat}, Orly and {Ferland}, Gary J.},
        title = "{Ion-by-ion Cooling Efficiencies}",
      journal = {\apjs},
         year = 2012,
        month = mar,
       volume = {199},
       number = {1},
          eid = {20},
        pages = {20},
          doi = {10.1088/0067-0049/199/1/20},
archivePrefix = {arXiv},
       eprint = {1111.6980},
 primaryClass = {astro-ph.IM},
       adsurl = {https://ui.adsabs.harvard.edu/abs/2012ApJS..199...20G}
}

@ARTICLE{tayal11,
       author = {{Tayal}, S.~S.},
        title = "{Electron Excitation Collision Strengths for Singly Ionized Nitrogen}",
      journal = {\apjs},
         year = 2011,
        month = aug,
       volume = {195},
       number = {2},
          eid = {12},
        pages = {12},
          doi = {10.1088/0067-0049/195/2/12},
       adsurl = {https://ui.adsabs.harvard.edu/abs/2011ApJS..195...12T}
}

@ARTICLE{kim23,
       author = {{Kim}, Jeong-Gyu and {Gong}, Munan and {Kim}, Chang-Goo and {Ostriker}, Eve C.},
        title = "{Photochemistry and Heating/Cooling of the Multiphase Interstellar Medium with UV Radiative Transfer for Magnetohydrodynamic Simulations}",
      journal = {\apjs},
         year = 2023,
        month = jan,
       volume = {264},
       number = {1},
          eid = {10},
        pages = {10},
          doi = {10.3847/1538-4365/ac9b1d},
archivePrefix = {arXiv},
       eprint = {2210.08024},
 primaryClass = {astro-ph.GA},
       adsurl = {https://ui.adsabs.harvard.edu/abs/2023ApJS..264...10K}
}

@ARTICLE{gl78,
       author = {{Goldsmith}, P.~F. and {Langer}, W.~D.},
        title = "{Molecular cooling and thermal balance of dense interstellar clouds.}",
      journal = {\apj},
         year = 1978,
        month = jun,
       volume = {222},
        pages = {881-895},
          doi = {10.1086/156206},
       adsurl = {https://ui.adsabs.harvard.edu/abs/1978ApJ...222..881G}
}

@ARTICLE{bt94,
       author = {{Bakes}, E.~L.~O. and {Tielens}, A.~G.~G.~M.},
        title = "{The Photoelectric Heating Mechanism for Very Small Graphitic Grains and Polycyclic Aromatic Hydrocarbons}",
      journal = {\apj},
         year = 1994,
        month = jun,
       volume = {427},
        pages = {822},
          doi = {10.1086/174188},
       adsurl = {https://ui.adsabs.harvard.edu/abs/1994ApJ...427..822B}
}

@ARTICLE{Hagen2023,
       author = {{Hagen}, Scott and {Done}, Chris},
        title = "{Estimating black hole spin from AGN SED fitting: the impact of general-relativistic ray tracing}",
      journal = {\mnras},
         year = 2023,
        month = nov,
       volume = {525},
       number = {3},
        pages = {3455-3467},
          doi = {10.1093/mnras/stad2499},
archivePrefix = {arXiv},
       eprint = {2304.01253},
 primaryClass = {astro-ph.HE},
       adsurl = {https://ui.adsabs.harvard.edu/abs/2023MNRAS.525.3455H}
}

@ARTICLE{Kubota2018,
       author = {{Kubota}, Aya and {Done}, Chris},
        title = "{A physical model of the broad-band continuum of AGN and its implications for the UV/X relation and optical variability}",
      journal = {\mnras},
         year = 2018,
        month = oct,
       volume = {480},
       number = {1},
        pages = {1247-1262},
          doi = {10.1093/mnras/sty1890},
archivePrefix = {arXiv},
       eprint = {1804.00171},
 primaryClass = {astro-ph.HE},
       adsurl = {https://ui.adsabs.harvard.edu/abs/2018MNRAS.480.1247K}
}

@ARTICLE{Kubota2019,
       author = {{Kubota}, Aya and {Done}, Chris},
        title = "{Modelling the spectral energy distribution of super-Eddington quasars}",
      journal = {\mnras},
         year = 2019,
        month = oct,
       volume = {489},
       number = {1},
        pages = {524-533},
          doi = {10.1093/mnras/stz2140},
archivePrefix = {arXiv},
       eprint = {1905.02920},
 primaryClass = {astro-ph.GA},
       adsurl = {https://ui.adsabs.harvard.edu/abs/2019MNRAS.489..524K}
}

@ARTICLE{Plat2026,
       author = {{Plat}, Adele and {Hirschmann}, Michaela and {Curtis-Lake}, Emma and {Feltre}, Anna and {Charlot}, Stephane and {Finkelstein}, Steven L. and {Napolitano}, Lorenzo and {Pacucci}, Fabio and {Pirzkal}, Norbert and {Raimundo}, Sandra and et al.},
        title = "{Unified modelling of broad and narrow optical-UV emission lines from massive black holes: interpreting high-redshift JWST observations}",
      journal = {arXiv e-prints},
         year = 2026,
        month = sep,
          eid = {arXiv:2609.12062},
        pages = {arXiv:2609.12062},
          doi = {10.48550/arXiv.2609.12062},
archivePrefix = {arXiv},
       eprint = {2609.12062},
 primaryClass = {astro-ph.GA},
       adsurl = {https://ui.adsabs.harvard.edu/abs/2026arXiv260912062P}
}

@ARTICLE{Petersson2026,
       author = {{Petersson}, Jonathan and {Hirschmann}, Michaela and {Glover}, Simon C.~O. and {Plat}, Adele and {Hirling}, Patrick and {Klessen}, Ralf S.},
        title = "",
      journal = {},
         year = "in prep.",
}

@ARTICLE{Yuan2014,
       author = {{Yuan}, Feng and {Narayan}, Ramesh},
        title = "{Hot Accretion Flows Around Black Holes}",
      journal = {\araa},
         year = 2014,
        month = aug,
       volume = {52},
        pages = {529-588},
          doi = {10.1146/annurev-astro-082812-141003},
archivePrefix = {arXiv},
       eprint = {1401.0586},
 primaryClass = {astro-ph.HE},
       adsurl = {https://ui.adsabs.harvard.edu/abs/2014ARA&A..52..529Y}
}

@ARTICLE{Xie2012,
       author = {{Xie}, Fu-Guo and {Yuan}, Feng},
        title = "{Radiative efficiency of hot accretion flows}",
      journal = {\mnras},
         year = 2012,
        month = dec,
       volume = {427},
       number = {2},
        pages = {1580-1586},
          doi = {10.1111/j.1365-2966.2012.22030.x},
archivePrefix = {arXiv},
       eprint = {1207.3113},
 primaryClass = {astro-ph.HE},
       adsurl = {https://ui.adsabs.harvard.edu/abs/2012MNRAS.427.1580X}
}

@ARTICLE{Goller2025,
       author = {{G{\"o}ller}, Junia and {Girichidis}, Philipp and {Brucy}, No{\'e} and {Hunter}, Glen and {Kjellgren}, Karin and {Tress}, Robin and {Klessen}, Ralf S. and {Glover}, Simon C.~O. and {Hennebelle}, Patrick and {Molinari}, Sergio and {Smith}, Rowan and {Soler}, Juan D. and {Sormani}, Mattia C. and {Testi}, Leonardo},
        title = "{Introducing the Rhea simulations of Milky Way-like galaxies: I. Effect of gravitational potential on morphology and star formation}",
      journal = {\aap},
         year = 2025,
        month = dec,
       volume = {704},
          eid = {A331},
        pages = {A331},
          doi = {10.1051/0004-6361/202452223},
archivePrefix = {arXiv},
       eprint = {2502.02646},
 primaryClass = {astro-ph.GA},
       adsurl = {https://ui.adsabs.harvard.edu/abs/2025A&A...704A.331G}
}

@ARTICLE{Truelove1997,
       author = {{Truelove}, J. Kelly and {Klein}, Richard I. and {McKee}, Christopher F. and {Holliman}, II, John H. and {Howell}, Louis H. and {Greenough}, Jeffrey A.},
        title = "{The Jeans Condition: A New Constraint on Spatial Resolution in Simulations of Isothermal Self-gravitational Hydrodynamics}",
      journal = {\apjl},
         year = 1997,
        month = nov,
       volume = {489},
       number = {2},
        pages = {L179-L183},
          doi = {10.1086/310975},
       adsurl = {https://ui.adsabs.harvard.edu/abs/1997ApJ...489L.179T}
}

@ARTICLE{Kroupa2001,
       author = {{Kroupa}, Pavel},
        title = "{On the variation of the initial mass function}",
      journal = {\mnras},
         year = 2001,
        month = apr,
       volume = {322},
       number = {2},
        pages = {231-246},
          doi = {10.1046/j.1365-8711.2001.04022.x},
archivePrefix = {arXiv},
       eprint = {astro-ph/0009005},
 primaryClass = {astro-ph},
       adsurl = {https://ui.adsabs.harvard.edu/abs/2001MNRAS.322..231K}
}

@ARTICLE{Sormani2017,
       author = {{Sormani}, Mattia C. and {Tre{\ss}}, Robin G. and {Klessen}, Ralf S. and {Glover}, Simon C.~O.},
        title = "{A simple method to convert sink particles into stars}",
      journal = {\mnras},
         year = 2017,
        month = apr,
       volume = {466},
       number = {1},
        pages = {407-412},
          doi = {10.1093/mnras/stw3205},
archivePrefix = {arXiv},
       eprint = {1610.02538},
 primaryClass = {astro-ph.IM},
       adsurl = {https://ui.adsabs.harvard.edu/abs/2017MNRAS.466..407S}
}

@BOOK{Maeder2009,
       author = {{Maeder}, Andr{\'e}},
        title = "{Physics, Formation and Evolution of Rotating Stars}",
         year = 2009,
          doi = {10.1007/978-3-540-76949-1},
       adsurl = {https://ui.adsabs.harvard.edu/abs/2009pfer.book.....M}
}

@ARTICLE{Tress2020,
       author = {{Tress}, Robin G. and {Smith}, Rowan J. and {Sormani}, Mattia C. and {Glover}, Simon C.~O. and {Klessen}, Ralf S. and {Mac Low}, Mordecai-Mark and {Clark}, Paul C.},
        title = "{Simulations of the star-forming molecular gas in an interacting M51-like galaxy}",
      journal = {\mnras},
         year = 2020,
        month = feb,
       volume = {492},
       number = {2},
        pages = {2973-2995},
          doi = {10.1093/mnras/stz3600},
archivePrefix = {arXiv},
       eprint = {1909.10520},
 primaryClass = {astro-ph.GA},
       adsurl = {https://ui.adsabs.harvard.edu/abs/2020MNRAS.492.2973T}
}

@ARTICLE{Tress2026,
       author = {{Tress}, R.~G. and {Brucy}, N. and {Girichidis}, P. and {Glover}, S.~C.~O. and {G{\"o}ller}, J. and {Hirschmann}, M. and {Klessen}, R.~S. and {Peter}, T. and {Petersson}, J. and {Sormani}, M.~C. and {Armillotta}, L. and {Battersby}, C.~D. and {Donati}, M. and {Feng}, Z.-X. and {Henshaw}, J.~D. and {Lipman}, D.~R. and {Longmore}, S.~N. and {Nogueras-Lara}, F. and {Pelkonen}, V.-M. and {Peschken}, N. and {Petkova}, M.~A. and {Plat}, A. and {Reissl}, S. and {Smith}, R. and {Soler}, J.~D.},
        title = "{Rhea-RT: Dynamical impact of Central Molecular Zone conditions on the properties of the interstellar medium and stellar feedback coupling}",
      journal = {\aap},
         year = 2026,
        month = jul,
       volume = {711},
          eid = {A103},
        pages = {A103},
          doi = {10.1051/0004-6361/202558503},
archivePrefix = {arXiv},
       eprint = {2512.09981},
 primaryClass = {astro-ph.GA},
       adsurl = {https://ui.adsabs.harvard.edu/abs/2026A&A...711A.103T}
}

@ARTICLE{Gatto2017,
       author = {{Gatto}, Andrea and {Walch}, Stefanie and {Naab}, Thorsten and {Girichidis}, Philipp and {W{\"u}nsch}, Richard and {Glover}, Simon C.~O. and {Klessen}, Ralf S. and {Clark}, Paul C. and {Peters}, Thomas and {Derigs}, Dominik and {Baczynski}, Christian and {Puls}, Joachim},
        title = "{The SILCC project - III. Regulation of star formation and outflows by stellar winds and supernovae}",
      journal = {\mnras},
         year = 2017,
        month = apr,
       volume = {466},
       number = {2},
        pages = {1903-1924},
          doi = {10.1093/mnras/stw3209},
archivePrefix = {arXiv},
       eprint = {1606.05346},
 primaryClass = {astro-ph.GA},
       adsurl = {https://ui.adsabs.harvard.edu/abs/2017MNRAS.466.1903G}
}

@ARTICLE{Kim2015,
       author = {{Kim}, Chang-Goo and {Ostriker}, Eve C.},
        title = "{Momentum Injection by Supernovae in the Interstellar Medium}",
      journal = {\apj},
         year = 2015,
        month = apr,
       volume = {802},
       number = {2},
          eid = {99},
        pages = {99},
          doi = {10.1088/0004-637X/802/2/99},
archivePrefix = {arXiv},
       eprint = {1410.1537},
 primaryClass = {astro-ph.GA},
       adsurl = {https://ui.adsabs.harvard.edu/abs/2015ApJ...802...99K}
}

@ARTICLE{Draine1978,
       author = {{Draine}, B.~T.},
        title = "{Photoelectric heating of interstellar gas.}",
      journal = {\apjs},
         year = 1978,
        month = apr,
       volume = {36},
        pages = {595-619},
          doi = {10.1086/190513},
       adsurl = {https://ui.adsabs.harvard.edu/abs/1978ApJS...36..595D}
}

@ARTICLE{Clark2012,
       author = {{Clark}, Paul C. and {Glover}, Simon C.~O. and {Klessen}, Ralf S.},
        title = "{TreeCol: a novel approach to estimating column densities in astrophysical simulations}",
      journal = {\mnras},
         year = 2012,
        month = feb,
       volume = {420},
       number = {1},
        pages = {745-756},
          doi = {10.1111/j.1365-2966.2011.20087.x},
archivePrefix = {arXiv},
       eprint = {1109.3861},
 primaryClass = {astro-ph.GA},
       adsurl = {https://ui.adsabs.harvard.edu/abs/2012MNRAS.420..745C}
}

@ARTICLE{Dubois2015,
       author = {{Dubois}, Yohan and {Volonteri}, Marta and {Silk}, Joseph and {Devriendt}, Julien and {Slyz}, Adrianne and {Teyssier}, Romain},
        title = "{Black hole evolution - I. Supernova-regulated black hole growth}",
      journal = {\mnras},
         year = 2015,
        month = sep,
       volume = {452},
       number = {2},
        pages = {1502-1518},
          doi = {10.1093/mnras/stv1416},
archivePrefix = {arXiv},
       eprint = {1504.00018},
 primaryClass = {astro-ph.GA},
       adsurl = {https://ui.adsabs.harvard.edu/abs/2015MNRAS.452.1502D}
}

@ARTICLE{Habouzit2017,
       author = {{Habouzit}, M{\'e}lanie and {Volonteri}, Marta and {Dubois}, Yohan},
        title = "{Blossoms from black hole seeds: properties and early growth regulated by supernova feedback}",
      journal = {\mnras},
         year = 2017,
        month = jul,
       volume = {468},
       number = {4},
        pages = {3935-3948},
          doi = {10.1093/mnras/stx666},
archivePrefix = {arXiv},
       eprint = {1605.09394},
 primaryClass = {astro-ph.GA},
       adsurl = {https://ui.adsabs.harvard.edu/abs/2017MNRAS.468.3935H}
}

@ARTICLE{McAlpine2018,
       author = {{McAlpine}, Stuart and {Bower}, Richard G. and {Rosario}, David J. and {Crain}, Robert A. and {Schaye}, Joop and {Theuns}, Tom},
        title = "{The rapid growth phase of supermassive black holes}",
      journal = {\mnras},
         year = 2018,
        month = dec,
       volume = {481},
       number = {3},
        pages = {3118-3128},
          doi = {10.1093/mnras/sty2489},
archivePrefix = {arXiv},
       eprint = {1805.08293},
 primaryClass = {astro-ph.GA},
       adsurl = {https://ui.adsabs.harvard.edu/abs/2018MNRAS.481.3118M}
}

@ARTICLE{Trebitsch2018,
       author = {{Trebitsch}, Maxime and {Volonteri}, Marta and {Dubois}, Yohan and {Madau}, Piero},
        title = "{Escape of ionizing radiation from high-redshift dwarf galaxies: role of AGN feedback}",
      journal = {\mnras},
         year = 2018,
        month = aug,
       volume = {478},
       number = {4},
        pages = {5607-5625},
          doi = {10.1093/mnras/sty1406},
archivePrefix = {arXiv},
       eprint = {1712.05804},
 primaryClass = {astro-ph.GA},
       adsurl = {https://ui.adsabs.harvard.edu/abs/2018MNRAS.478.5607T}
}

@ARTICLE{Sharma2020,
       author = {{Sharma}, Ray S. and {Brooks}, Alyson M. and {Somerville}, Rachel S. and {Tremmel}, Michael and {Bellovary}, Jillian and {Wright}, Anna C. and {Quinn}, Thomas R.},
        title = "{Black Hole Growth and Feedback in Isolated ROMULUS25 Dwarf Galaxies}",
      journal = {\apj},
         year = 2020,
        month = jul,
       volume = {897},
       number = {1},
          eid = {103},
        pages = {103},
          doi = {10.3847/1538-4357/ab960e},
archivePrefix = {arXiv},
       eprint = {1912.06646},
 primaryClass = {astro-ph.GA},
       adsurl = {https://ui.adsabs.harvard.edu/abs/2020ApJ...897..103S}
}

@ARTICLE{Koudmani2021,
       author = {{Koudmani}, Sophie and {Henden}, Nicholas A. and {Sijacki}, Debora},
        title = "{A little FABLE: exploring AGN feedback in dwarf galaxies with cosmological simulations}",
      journal = {\mnras},
         year = 2021,
        month = may,
       volume = {503},
       number = {3},
        pages = {3568-3591},
          doi = {10.1093/mnras/stab677},
archivePrefix = {arXiv},
       eprint = {2007.10342},
 primaryClass = {astro-ph.GA},
       adsurl = {https://ui.adsabs.harvard.edu/abs/2021MNRAS.503.3568K}
}

@ARTICLE{ArjonaGalvez2024,
       author = {{Arjona-G{\'a}lvez}, Elena and {Di Cintio}, Arianna and {Grand}, Robert J.~J.},
        title = "{The role of active galactic nucleus feedback on the evolution of dwarf galaxies from cosmological simulations: Supermassive black holes suppress star formation in low-mass galaxies}",
      journal = {\aap},
         year = 2024,
        month = oct,
       volume = {690},
          eid = {A286},
        pages = {A286},
          doi = {10.1051/0004-6361/202449439},
archivePrefix = {arXiv},
       eprint = {2402.00929},
 primaryClass = {astro-ph.GA},
       adsurl = {https://ui.adsabs.harvard.edu/abs/2024A&A...690A.286A}
}

@ARTICLE{Koudmani2022,
       author = {{Koudmani}, Sophie and {Sijacki}, Debora and {Smith}, Matthew C.},
        title = "{Two can play at that game: constraining the role of supernova and AGN feedback in dwarf galaxies with cosmological zoom-in simulations}",
      journal = {\mnras},
         year = 2022,
        month = oct,
       volume = {516},
       number = {2},
        pages = {2112-2141},
          doi = {10.1093/mnras/stac2252},
archivePrefix = {arXiv},
       eprint = {2206.11274},
 primaryClass = {astro-ph.GA},
       adsurl = {https://ui.adsabs.harvard.edu/abs/2022MNRAS.516.2112K}
}

@ARTICLE{Baldassare2018,
       author = {{Baldassare}, Vivienne F. and {Geha}, Marla and {Greene}, Jenny},
        title = "{Identifying AGNs in Low-mass Galaxies via Long-term Optical Variability}",
      journal = {\apj},
         year = 2018,
        month = dec,
       volume = {868},
       number = {2},
          eid = {152},
        pages = {152},
          doi = {10.3847/1538-4357/aae6cf},
archivePrefix = {arXiv},
       eprint = {1808.09578},
 primaryClass = {astro-ph.GA},
       adsurl = {https://ui.adsabs.harvard.edu/abs/2018ApJ...868..152B}
}

@ARTICLE{Baldassare2017,
       author = {{Baldassare}, Vivienne F. and {Reines}, Amy E. and {Gallo}, Elena and {Greene}, Jenny E.},
        title = "{X-ray and Ultraviolet Properties of AGNs in Nearby Dwarf Galaxies}",
      journal = {\apj},
         year = 2017,
        month = feb,
       volume = {836},
       number = {1},
          eid = {20},
        pages = {20},
          doi = {10.3847/1538-4357/836/1/20},
archivePrefix = {arXiv},
       eprint = {1609.07148},
 primaryClass = {astro-ph.HE},
       adsurl = {https://ui.adsabs.harvard.edu/abs/2017ApJ...836...20B}
}

@ARTICLE{Birchall2020,
       author = {{Birchall}, Keir L. and {Watson}, M.~G. and {Aird}, J.},
        title = "{X-ray detected AGN in SDSS dwarf galaxies}",
      journal = {\mnras},
         year = 2020,
        month = feb,
       volume = {492},
       number = {2},
        pages = {2268-2284},
          doi = {10.1093/mnras/staa040},
archivePrefix = {arXiv},
       eprint = {2001.03135},
 primaryClass = {astro-ph.GA},
       adsurl = {https://ui.adsabs.harvard.edu/abs/2020MNRAS.492.2268B}
}

@ARTICLE{Bykov2024,
       author = {{Bykov}, S.~D. and {Gilfanov}, M.~R. and {Sunyaev}, R.~A.},
        title = "{SRG/eROSITA catalogue of X-ray active SDSS dwarf galaxies}",
      journal = {\mnras},
         year = 2024,
        month = jan,
       volume = {527},
       number = {2},
        pages = {1962-1981},
          doi = {10.1093/mnras/stad3355},
archivePrefix = {arXiv},
       eprint = {2310.00303},
 primaryClass = {astro-ph.HE},
       adsurl = {https://ui.adsabs.harvard.edu/abs/2024MNRAS.527.1962B}
}

@ARTICLE{Baldassare2020,
       author = {{Baldassare}, Vivienne F. and {Dickey}, Claire and {Geha}, Marla and {Reines}, Amy E.},
        title = "{Populating the Low-mass End of the M$_{BH}$- \{\textbackslashsigma \}\_\{* \} Relation}",
      journal = {\apjl},
         year = 2020,
        month = jul,
       volume = {898},
       number = {1},
          eid = {L3},
        pages = {L3},
          doi = {10.3847/2041-8213/aba0c1},
archivePrefix = {arXiv},
       eprint = {2006.15150},
 primaryClass = {astro-ph.GA},
       adsurl = {https://ui.adsabs.harvard.edu/abs/2020ApJ...898L...3B}
}

@ARTICLE{Mezcua2020,
       author = {{Mezcua}, Mar and {Dom{\'\i}nguez S{\'a}nchez}, Helena},
        title = "{Hidden AGNs in Dwarf Galaxies Revealed by MaNGA: Light Echoes, Off-nuclear Wanderers, and a New Broad-line AGN}",
      journal = {\apjl},
         year = 2020,
        month = aug,
       volume = {898},
       number = {2},
          eid = {L30},
        pages = {L30},
          doi = {10.3847/2041-8213/aba199},
archivePrefix = {arXiv},
       eprint = {2007.08527},
 primaryClass = {astro-ph.GA},
       adsurl = {https://ui.adsabs.harvard.edu/abs/2020ApJ...898L..30M}
}

@ARTICLE{Mezcua2019,
       author = {{Mezcua}, M. and {Suh}, H. and {Civano}, F.},
        title = "{Radio jets from AGNs in dwarf galaxies in the COSMOS survey: mechanical feedback out to redshift {\ensuremath{\sim}}3.4}",
      journal = {\mnras},
         year = 2019,
        month = sep,
       volume = {488},
       number = {1},
        pages = {685-695},
          doi = {10.1093/mnras/stz1760},
archivePrefix = {arXiv},
       eprint = {1906.10713},
 primaryClass = {astro-ph.GA},
       adsurl = {https://ui.adsabs.harvard.edu/abs/2019MNRAS.488..685M}
}

@ARTICLE{Morales2026,
       author = {{Rodr{\'\i}guez Morales}, V. and {Mezcua}, M. and {Pucha}, Ragadeepika and {Circosta}, C. and {Juneau}, S. and {Siudek}, M. and {Panda}, S. and {Aguilar}, J. and {Ahlen}, S. and {Bianchi}, D. and {Brooks}, D. and {Claybaugh}, T. and {Cuceu}, A. and {de la Macorra}, A. and {Dey}, B. and {Doel}, P. and {Forero-Romero}, J.~E. and {Gontcho}, S. Gontcho A and {Gutierrez}, G. and {Guy}, J. and {Hahn}, C. and {Joyce}, R. and {Kremin}, A. and {Lambert}, A. and {Landriau}, M. and {Le Guillou}, L. and {Manera}, M. and {Martini}, P. and {Meisner}, A. and {Miquel}, R. and {Moustakas}, J. and {Percival}, W.~J. and {Poppett}, C. and {Prada}, F. and {P{\'e}rez-R{\`a}fols}, I. and {Rossi}, G. and {Sanchez}, E. and {Schlegel}, D. and {Schubnell}, M. and {Sprayberry}, D. and {Tarl{\'e}}, G. and {Weaver}, B.~A. and {Zoo}, H.},
        title = "{The largest sample of AGN outflows in dwarf galaxies using DESI DR1}",
      journal = {arXiv e-prints},
         year = 2026,
        month = jul,
          eid = {arXiv:2607.02655},
        pages = {arXiv:2607.02655},
          doi = {10.48550/arXiv.2607.02655},
archivePrefix = {arXiv},
       eprint = {2607.02655},
 primaryClass = {astro-ph.GA},
       adsurl = {https://ui.adsabs.harvard.edu/abs/2026arXiv260702655R}
}

@ARTICLE{Pucha2026,
       author = {{Pucha}, Ragadeepika and {Juneau}, St{\'e}phanie and {Mezcua}, M. and {Dey}, Arjun and {Mao}, Y.-Y. and {Alexander}, D.~M. and {Circosta}, C. and {Fawcett}, V.~A. and {Guo}, Wei-Jian and {Moustakas}, J. and et al.},
        title = "{A New Record Census of Dwarf AGN and a Bimodal M$_{BH}$ - M$_{{\ensuremath{\star}}}$ Scaling Relation with DESI DR1}",
      journal = {\apj},
         year = 2026,
        month = oct,
       volume = {1009},
       number = {2},
          eid = {150},
        pages = {150},
          doi = {10.3847/1538-4357/ae9859},
archivePrefix = {arXiv},
       eprint = {2606.02699},
 primaryClass = {astro-ph.GA},
       adsurl = {https://ui.adsabs.harvard.edu/abs/2026ApJ..1009..150P}
}

@ARTICLE{Sacchi2024,
       author = {{Sacchi}, Andrea and {Bogd{\'a}n}, {\'A}kos and {Chadayammuri}, Urmila and {Ricarte}, Angelo},
        title = "{X-Ray Bright Active Galactic Nuclei in Local Dwarf Galaxies: Insights from eROSITA}",
      journal = {\apj},
         year = 2024,
        month = oct,
       volume = {974},
       number = {1},
          eid = {14},
        pages = {14},
          doi = {10.3847/1538-4357/ad684e},
archivePrefix = {arXiv},
       eprint = {2406.01707},
 primaryClass = {astro-ph.HE},
       adsurl = {https://ui.adsabs.harvard.edu/abs/2024ApJ...974...14S}
}

@ARTICLE{Reines2012,
       author = {{Reines}, Amy E. and {Deller}, Adam T.},
        title = "{Parsec-scale Radio Emission from the Low-luminosity Active Galactic Nucleus in the Dwarf Starburst Galaxy Henize 2-10}",
      journal = {\apjl},
         year = 2012,
        month = may,
       volume = {750},
       number = {1},
          eid = {L24},
        pages = {L24},
          doi = {10.1088/2041-8205/750/1/L24},
archivePrefix = {arXiv},
       eprint = {1204.1970},
 primaryClass = {astro-ph.GA},
       adsurl = {https://ui.adsabs.harvard.edu/abs/2012ApJ...750L..24R}
}

@ARTICLE{Reines2013,
       author = {{Reines}, Amy E. and {Greene}, Jenny E. and {Geha}, Marla},
        title = "{Dwarf Galaxies with Optical Signatures of Active Massive Black Holes}",
      journal = {\apj},
         year = 2013,
        month = oct,
       volume = {775},
       number = {2},
          eid = {116},
        pages = {116},
          doi = {10.1088/0004-637X/775/2/116},
archivePrefix = {arXiv},
       eprint = {1308.0328},
 primaryClass = {astro-ph.CO},
       adsurl = {https://ui.adsabs.harvard.edu/abs/2013ApJ...775..116R}
}

@ARTICLE{Reines2014,
       author = {{Reines}, Amy E. and {Plotkin}, Richard M. and {Russell}, Thomas D. and {Mezcua}, Mar and {Condon}, James J. and {Sivakoff}, Gregory R. and {Johnson}, Kelsey E.},
        title = "{A Candidate Massive Black Hole in the Low-metallicity Dwarf Galaxy Pair Mrk 709}",
      journal = {\apjl},
         year = 2014,
        month = jun,
       volume = {787},
       number = {2},
          eid = {L30},
        pages = {L30},
          doi = {10.1088/2041-8205/787/2/L30},
archivePrefix = {arXiv},
       eprint = {1405.0278},
 primaryClass = {astro-ph.GA},
       adsurl = {https://ui.adsabs.harvard.edu/abs/2014ApJ...787L..30R}
}

@ARTICLE{Sharma2022,
       author = {{Sharma}, Ray S. and {Brooks}, Alyson M. and {Tremmel}, Michael and {Bellovary}, Jillian and {Ricarte}, Angelo and {Quinn}, Thomas R.},
        title = "{A Hidden Population of Massive Black Holes in Simulated Dwarf Galaxies}",
      journal = {\apj},
         year = 2022,
        month = sep,
       volume = {936},
       number = {1},
          eid = {82},
        pages = {82},
          doi = {10.3847/1538-4357/ac8664},
archivePrefix = {arXiv},
       eprint = {2203.05580},
 primaryClass = {astro-ph.GA},
       adsurl = {https://ui.adsabs.harvard.edu/abs/2022ApJ...936...82S}
}

@ARTICLE{Koudmani2019,
       author = {{Koudmani}, Sophie and {Sijacki}, Debora and {Bourne}, Martin A. and {Smith}, Matthew C.},
        title = "{Fast and energetic AGN-driven outflows in simulated dwarf galaxies}",
      journal = {\mnras},
         year = 2019,
        month = apr,
       volume = {484},
       number = {2},
        pages = {2047-2066},
          doi = {10.1093/mnras/stz097},
archivePrefix = {arXiv},
       eprint = {1812.04629},
 primaryClass = {astro-ph.GA},
       adsurl = {https://ui.adsabs.harvard.edu/abs/2019MNRAS.484.2047K}
}

@ARTICLE{Habouzit2022,
       author = {{Habouzit}, M{\'e}lanie and {Onoue}, Masafusa and {Ba{\~n}ados}, Eduardo and {Neeleman}, Marcel and {Angl{\'e}s-Alc{\'a}zar}, Daniel and {Walter}, Fabian and {Pillepich}, Annalisa and {Dav{\'e}}, Romeel and {Jahnke}, Knud and {Dubois}, Yohan},
        title = "{Co-evolution of massive black holes and their host galaxies at high redshift: discrepancies from six cosmological simulations and the key role of JWST}",
      journal = {\mnras},
         year = 2022,
        month = apr,
       volume = {511},
       number = {3},
        pages = {3751-3767},
          doi = {10.1093/mnras/stac225},
archivePrefix = {arXiv},
       eprint = {2201.09892},
 primaryClass = {astro-ph.CO},
       adsurl = {https://ui.adsabs.harvard.edu/abs/2022MNRAS.511.3751H}
}

@ARTICLE{Habouzit2021,
       author = {{Habouzit}, M{\'e}lanie and {Li}, Yuan and {Somerville}, Rachel S. and {Genel}, Shy and {Pillepich}, Annalisa and {Volonteri}, Marta and {Dav{\'e}}, Romeel and {Rosas-Guevara}, Yetli and {McAlpine}, Stuart and {Peirani}, S{\'e}bastien and {Hernquist}, Lars and {Angl{\'e}s-Alc{\'a}zar}, Daniel and {Reines}, Amy and {Bower}, Richard and {Dubois}, Yohan and {Nelson}, Dylan and {Pichon}, Christophe and {Vogelsberger}, Mark},
        title = "{Supermassive black holes in cosmological simulations I: M$_{BH}$ - M$_{{\ensuremath{\star}}}$ relation and black hole mass function}",
      journal = {\mnras},
         year = 2021,
        month = may,
       volume = {503},
       number = {2},
        pages = {1940-1975},
          doi = {10.1093/mnras/stab496},
archivePrefix = {arXiv},
       eprint = {2006.10094},
 primaryClass = {astro-ph.GA},
       adsurl = {https://ui.adsabs.harvard.edu/abs/2021MNRAS.503.1940H}
}

@ARTICLE{Booth2009,
       author = {{Booth}, C.~M. and {Schaye}, Joop},
        title = "{Cosmological simulations of the growth of supermassive black holes and feedback from active galactic nuclei: method and tests}",
      journal = {\mnras},
         year = 2009,
        month = sep,
       volume = {398},
       number = {1},
        pages = {53-74},
          doi = {10.1111/j.1365-2966.2009.15043.x},
archivePrefix = {arXiv},
       eprint = {0904.2572},
 primaryClass = {astro-ph.CO},
       adsurl = {https://ui.adsabs.harvard.edu/abs/2009MNRAS.398...53B}
}

@ARTICLE{Magorrian1998,
       author = {{Magorrian}, John and {Tremaine}, Scott and {Richstone}, Douglas and {Bender}, Ralf and {Bower}, Gary and {Dressler}, Alan and {Faber}, S.~M. and {Gebhardt}, Karl and {Green}, Richard and {Grillmair}, Carl and {Kormendy}, John and {Lauer}, Tod},
        title = "{The Demography of Massive Dark Objects in Galaxy Centers}",
      journal = {\aj},
         year = 1998,
        month = jun,
       volume = {115},
       number = {6},
        pages = {2285-2305},
          doi = {10.1086/300353},
archivePrefix = {arXiv},
       eprint = {astro-ph/9708072},
 primaryClass = {astro-ph},
       adsurl = {https://ui.adsabs.harvard.edu/abs/1998AJ....115.2285M}
}

@ARTICLE{Haring2004,
       author = {{H{\"a}ring}, Nadine and {Rix}, Hans-Walter},
        title = "{On the Black Hole Mass-Bulge Mass Relation}",
      journal = {\apjl},
         year = 2004,
        month = apr,
       volume = {604},
       number = {2},
        pages = {L89-L92},
          doi = {10.1086/383567},
archivePrefix = {arXiv},
       eprint = {astro-ph/0402376},
 primaryClass = {astro-ph},
       adsurl = {https://ui.adsabs.harvard.edu/abs/2004ApJ...604L..89H}
}

@ARTICLE{Gultekin2009,
       author = {{G{\"u}ltekin}, Kayhan and {Richstone}, Douglas O. and {Gebhardt}, Karl and {Lauer}, Tod R. and {Tremaine}, Scott and {Aller}, M.~C. and {Bender}, Ralf and {Dressler}, Alan and {Faber}, S.~M. and {Filippenko}, Alexei V. and {Green}, Richard and {Ho}, Luis C. and {Kormendy}, John and {Magorrian}, John and {Pinkney}, Jason and {Siopis}, Christos},
        title = "{The M-{\ensuremath{\sigma}} and M-L Relations in Galactic Bulges, and Determinations of Their Intrinsic Scatter}",
      journal = {\apj},
         year = 2009,
        month = jun,
       volume = {698},
       number = {1},
        pages = {198-221},
          doi = {10.1088/0004-637X/698/1/198},
archivePrefix = {arXiv},
       eprint = {0903.4897},
 primaryClass = {astro-ph.GA},
       adsurl = {https://ui.adsabs.harvard.edu/abs/2009ApJ...698..198G}
}

@ARTICLE{McConnell2013,
       author = {{McConnell}, Nicholas J. and {Ma}, Chung-Pei},
        title = "{Revisiting the Scaling Relations of Black Hole Masses and Host Galaxy Properties}",
      journal = {\apj},
         year = 2013,
        month = feb,
       volume = {764},
       number = {2},
          eid = {184},
        pages = {184},
          doi = {10.1088/0004-637X/764/2/184},
archivePrefix = {arXiv},
       eprint = {1211.2816},
 primaryClass = {astro-ph.CO},
       adsurl = {https://ui.adsabs.harvard.edu/abs/2013ApJ...764..184M}
}

@ARTICLE{Ferrarese2000,
       author = {{Ferrarese}, Laura and {Merritt}, David},
        title = "{A Fundamental Relation between Supermassive Black Holes and Their Host Galaxies}",
      journal = {\apjl},
         year = 2000,
        month = aug,
       volume = {539},
       number = {1},
        pages = {L9-L12},
          doi = {10.1086/312838},
archivePrefix = {arXiv},
       eprint = {astro-ph/0006053},
 primaryClass = {astro-ph},
       adsurl = {https://ui.adsabs.harvard.edu/abs/2000ApJ...539L...9F}
}

@ARTICLE{Reines2015,
       author = {{Reines}, Amy E. and {Volonteri}, Marta},
        title = "{Relations between Central Black Hole Mass and Total Galaxy Stellar Mass in the Local Universe}",
      journal = {\apj},
         year = 2015,
        month = nov,
       volume = {813},
       number = {2},
          eid = {82},
        pages = {82},
          doi = {10.1088/0004-637X/813/2/82},
archivePrefix = {arXiv},
       eprint = {1508.06274},
 primaryClass = {astro-ph.GA},
       adsurl = {https://ui.adsabs.harvard.edu/abs/2015ApJ...813...82R}
}

@ARTICLE{Bondi1944,
       author = {{Bondi}, H. and {Hoyle}, F.},
        title = "{On the mechanism of accretion by stars}",
      journal = {\mnras},
         year = 1944,
        month = jan,
       volume = {104},
        pages = {273},
          doi = {10.1093/mnras/104.5.273},
       adsurl = {https://ui.adsabs.harvard.edu/abs/1944MNRAS.104..273B}
}

@ARTICLE{Bondi1952,
       author = {{Bondi}, H.},
        title = "{On spherically symmetrical accretion}",
      journal = {\mnras},
         year = 1952,
        month = jan,
       volume = {112},
        pages = {195},
          doi = {10.1093/mnras/112.2.195},
       adsurl = {https://ui.adsabs.harvard.edu/abs/1952MNRAS.112..195B}
}

@ARTICLE{Hoyle1939,
       author = {{Hoyle}, F. and {Lyttleton}, R.~A.},
        title = "{The effect of interstellar matter on climatic variation}",
      journal = {Proceedings of the Cambridge Philosophical Society},
         year = 1939,
        month = jan,
       volume = {35},
       number = {3},
        pages = {405},
          doi = {10.1017/S0305004100021150},
       adsurl = {https://ui.adsabs.harvard.edu/abs/1939PCPS...35..405H}
}

@ARTICLE{Fabian2012,
       author = {{Fabian}, A.~C.},
        title = "{Observational Evidence of Active Galactic Nuclei Feedback}",
      journal = {\araa},
         year = 2012,
        month = sep,
       volume = {50},
        pages = {455-489},
          doi = {10.1146/annurev-astro-081811-125521},
archivePrefix = {arXiv},
       eprint = {1204.4114},
 primaryClass = {astro-ph.CO},
       adsurl = {https://ui.adsabs.harvard.edu/abs/2012ARA&A..50..455F}
}

@ARTICLE{Kormendy2013,
       author = {{Kormendy}, John and {Ho}, Luis C.},
        title = "{Coevolution (Or Not) of Supermassive Black Holes and Host Galaxies}",
      journal = {\araa},
         year = 2013,
        month = aug,
       volume = {51},
       number = {1},
        pages = {511-653},
          doi = {10.1146/annurev-astro-082708-101811},
archivePrefix = {arXiv},
       eprint = {1304.7762},
 primaryClass = {astro-ph.CO},
       adsurl = {https://ui.adsabs.harvard.edu/abs/2013ARA&A..51..511K}
}

@ARTICLE{Novak2012,
       author = {{Novak}, G.~S. and {Ostriker}, J.~P. and {Ciotti}, L.},
        title = "{Radiative transfer and radiative driving of outflows in active galactic nuclei and starbursts}",
      journal = {\mnras},
         year = 2012,
        month = dec,
       volume = {427},
       number = {4},
        pages = {2734-2756},
          doi = {10.1111/j.1365-2966.2012.21844.x},
archivePrefix = {arXiv},
       eprint = {1203.6062},
 primaryClass = {astro-ph.GA},
       adsurl = {https://ui.adsabs.harvard.edu/abs/2012MNRAS.427.2734N}
}

@ARTICLE{Kim2011,
       author = {{Kim}, Ji-hoon and {Wise}, John H. and {Alvarez}, Marcelo A. and {Abel}, Tom},
        title = "{Galaxy Formation with Self-consistently Modeled Stars and Massive Black Holes. I. Feedback-regulated Star Formation and Black Hole Growth}",
      journal = {\apj},
         year = 2011,
        month = sep,
       volume = {738},
       number = {1},
          eid = {54},
        pages = {54},
          doi = {10.1088/0004-637X/738/1/54},
archivePrefix = {arXiv},
       eprint = {1106.4007},
 primaryClass = {astro-ph.GA},
       adsurl = {https://ui.adsabs.harvard.edu/abs/2011ApJ...738...54K}
}

@ARTICLE{Ciotti2007,
       author = {{Ciotti}, Luca and {Ostriker}, Jeremiah P.},
        title = "{Radiative Feedback from Massive Black Holes in Elliptical Galaxies: AGN Flaring and Central Starburst Fueled by Recycled Gas}",
      journal = {\apj},
         year = 2007,
        month = aug,
       volume = {665},
       number = {2},
        pages = {1038-1056},
          doi = {10.1086/519833},
archivePrefix = {arXiv},
       eprint = {astro-ph/0703057},
 primaryClass = {astro-ph},
       adsurl = {https://ui.adsabs.harvard.edu/abs/2007ApJ...665.1038C}
}

@ARTICLE{Bieri2017,
       author = {{Bieri}, Rebekka and {Dubois}, Yohan and {Rosdahl}, Joakim and {Wagner}, Alexander and {Silk}, Joseph and {Mamon}, Gary A.},
        title = "{Outflows driven by quasars in high-redshift galaxies with radiation hydrodynamics}",
      journal = {\mnras},
         year = 2017,
        month = jan,
       volume = {464},
       number = {2},
        pages = {1854-1873},
          doi = {10.1093/mnras/stw2380},
archivePrefix = {arXiv},
       eprint = {1606.06281},
 primaryClass = {astro-ph.GA},
       adsurl = {https://ui.adsabs.harvard.edu/abs/2017MNRAS.464.1854B}
}

@ARTICLE{Park2011,
       author = {{Park}, KwangHo and {Ricotti}, Massimo},
        title = "{Accretion onto Intermediate-mass Black Holes Regulated by Radiative Feedback. I. Parametric Study for Spherically Symmetric Accretion}",
      journal = {\apj},
         year = 2011,
        month = sep,
       volume = {739},
       number = {1},
          eid = {2},
        pages = {2},
          doi = {10.1088/0004-637X/739/1/2},
archivePrefix = {arXiv},
       eprint = {1006.1302},
 primaryClass = {astro-ph.CO},
       adsurl = {https://ui.adsabs.harvard.edu/abs/2011ApJ...739....2P}
}

@ARTICLE{Trebitsch2021,
       author = {{Trebitsch}, Maxime and {Dubois}, Yohan and {Volonteri}, Marta and {Pfister}, Hugo and {Cadiou}, Corentin and {Katz}, Harley and {Rosdahl}, Joakim and {Kimm}, Taysun and {Pichon}, Christophe and {Beckmann}, Ricarda S. and {Devriendt}, Julien and {Slyz}, Adrianne},
        title = "{The OBELISK simulation: Galaxies contribute more than AGN to H I reionization of protoclusters}",
      journal = {\aap},
         year = 2021,
        month = sep,
       volume = {653},
          eid = {A154},
        pages = {A154},
          doi = {10.1051/0004-6361/202037698},
archivePrefix = {arXiv},
       eprint = {2002.04045},
 primaryClass = {astro-ph.GA},
       adsurl = {https://ui.adsabs.harvard.edu/abs/2021A&A...653A.154T}
}

@ARTICLE{Chon2026,
       author = {{Chon}, Sunmyon and {Hirano}, Shingo and {Ishiyama}, Tomoaki and {Chang}, Seok-Jun and {Springel}, Volker},
        title = "{Rapid emergence of overmassive black holes in the early Universe}",
      journal = {arXiv e-prints},
         year = 2026,
        month = jan,
          eid = {arXiv:2601.04955},
        pages = {arXiv:2601.04955},
          doi = {10.48550/arXiv.2601.04955},
archivePrefix = {arXiv},
       eprint = {2601.04955},
 primaryClass = {astro-ph.GA},
       adsurl = {https://ui.adsabs.harvard.edu/abs/2026arXiv260104955C}
}

@ARTICLE{Bulichi2025,
       author = {{Bulichi}, Teodora-Elena and {Zier}, Oliver and {Smith}, Aaron and {Vogelsberger}, Mark and {Eilers}, Anna-Christina and {Kannan}, Rahul and {Shen}, Xuejian and {Puchwein}, Ewald and {Garaldi}, Enrico and {Borrow}, Josh},
        title = "{High-redshift AGN population in radiation-hydrodynamics simulations}",
      journal = {\mnras},
         year = 2025,
        month = nov,
       volume = {544},
       number = {1},
        pages = {355-371},
          doi = {10.1093/mnras/staf1769},
archivePrefix = {arXiv},
       eprint = {2507.11605},
 primaryClass = {astro-ph.GA},
       adsurl = {https://ui.adsabs.harvard.edu/abs/2025MNRAS.544..355B}
}

@ARTICLE{Barnes2020,
       author = {{Barnes}, David J. and {Kannan}, Rahul and {Vogelsberger}, Mark and {Marinacci}, Federico},
        title = "{Radiative AGN feedback on a moving mesh: the impact of the galactic disc and dust physics on outflow properties}",
      journal = {\mnras},
         year = 2020,
        month = may,
       volume = {494},
       number = {1},
        pages = {1143-1164},
          doi = {10.1093/mnras/staa591},
       adsurl = {https://ui.adsabs.harvard.edu/abs/2020MNRAS.494.1143B}
}

@ARTICLE{Costa2018,
       author = {{Costa}, Tiago and {Rosdahl}, Joakim and {Sijacki}, Debora and {Haehnelt}, Martin G.},
        title = "{Quenching star formation with quasar outflows launched by trapped IR radiation}",
      journal = {\mnras},
         year = 2018,
        month = sep,
       volume = {479},
       number = {2},
        pages = {2079-2111},
          doi = {10.1093/mnras/sty1514},
archivePrefix = {arXiv},
       eprint = {1709.08638},
 primaryClass = {astro-ph.GA},
       adsurl = {https://ui.adsabs.harvard.edu/abs/2018MNRAS.479.2079C}
}

@ARTICLE{Sanati2025,
       author = {{Sanati}, Mahsa and {Devriendt}, Julien and {Martin-Alvarez}, Sergio and {Slyz}, Adrianne and {Tan}, Jonathan C.},
        title = "{On the rapid growth of SMBHs in high-z galaxies: the aftermath of Population III.1 stars}",
      journal = {\mnras},
         year = 2025,
        month = dec,
       volume = {544},
       number = {4},
        pages = {4317-4335},
          doi = {10.1093/mnras/staf2000},
archivePrefix = {arXiv},
       eprint = {2507.02058},
 primaryClass = {astro-ph.GA},
       adsurl = {https://ui.adsabs.harvard.edu/abs/2025MNRAS.544.4317S}
}

@ARTICLE{Lupi2024,
       author = {{Lupi}, Alessandro and {Quadri}, Giada and {Volonteri}, Marta and {Colpi}, Monica and {Regan}, John A.},
        title = "{Sustained super-Eddington accretion in high-redshift quasars}",
      journal = {\aap},
         year = 2024,
        month = jun,
       volume = {686},
          eid = {A256},
        pages = {A256},
          doi = {10.1051/0004-6361/202348788},
archivePrefix = {arXiv},
       eprint = {2312.08422},
 primaryClass = {astro-ph.GA},
       adsurl = {https://ui.adsabs.harvard.edu/abs/2024A&A...686A.256L}
}

@ARTICLE{Negri2017,
       author = {{Negri}, A. and {Volonteri}, M.},
        title = "{Black hole feeding and feedback: the physics inside the `sub-grid'}",
      journal = {\mnras},
         year = 2017,
        month = may,
       volume = {467},
       number = {3},
        pages = {3475-3492},
          doi = {10.1093/mnras/stx362},
archivePrefix = {arXiv},
       eprint = {1610.04753},
 primaryClass = {astro-ph.GA},
       adsurl = {https://ui.adsabs.harvard.edu/abs/2017MNRAS.467.3475N}
}

@ARTICLE{Regan2019,
       author = {{Regan}, John A. and {Downes}, Turlough P. and {Volonteri}, Marta and {Beckmann}, Ricarda and {Lupi}, Alessandro and {Trebitsch}, Maxime and {Dubois}, Yohan},
        title = "{Super-Eddington accretion and feedback from the first massive seed black holes}",
      journal = {\mnras},
         year = 2019,
        month = jul,
       volume = {486},
       number = {3},
        pages = {3892-3906},
          doi = {10.1093/mnras/stz1045},
archivePrefix = {arXiv},
       eprint = {1811.04953},
 primaryClass = {astro-ph.GA},
       adsurl = {https://ui.adsabs.harvard.edu/abs/2019MNRAS.486.3892R}
}

@ARTICLE{Partmann2025,
       author = {{Partmann}, Christian and {Naab}, Thorsten and {Lah{\'e}n}, Natalia and {Rantala}, Antti and {Hirschmann}, Michaela and {Hislop}, Jessica M. and {Petersson}, Jonathan and {Johansson}, Peter H.},
        title = "{The importance of nuclear star clusters for massive black hole growth and nuclear star formation in simulated low-mass galaxies}",
      journal = {\mnras},
         year = 2025,
        month = feb,
       volume = {537},
       number = {2},
        pages = {956-977},
          doi = {10.1093/mnras/staf002},
archivePrefix = {arXiv},
       eprint = {2409.18096},
 primaryClass = {astro-ph.GA},
       adsurl = {https://ui.adsabs.harvard.edu/abs/2025MNRAS.537..956P}
}

@ARTICLE{Shin2025,
       author = {{Shin}, Eun-jin and {Sijacki}, Debora and {Smith}, Matthew C. and {Bourne}, Martin A. and {Koudmani}, Sophie},
        title = "{The MandelZoom project I: modelling black hole accretion through an {\ensuremath{\alpha}}-disc in dwarf galaxies with a resolved interstellar medium}",
      journal = {\mnras},
         year = 2025,
        month = dec,
       volume = {544},
       number = {2},
        pages = {2467-2492},
          doi = {10.1093/mnras/staf1786},
archivePrefix = {arXiv},
       eprint = {2504.18384},
 primaryClass = {astro-ph.GA},
       adsurl = {https://ui.adsabs.harvard.edu/abs/2025MNRAS.544.2467S}
}

@ARTICLE{Shin2026,
       author = {{Shin}, Eun-jin and {Smith}, Matthew C. and {Sijacki}, Debora and {Bourne}, Martin A. and {Koudmani}, Sophie},
        title = "{The MandelZoom project ─ II. The impact of stellar feedback on black hole accretion through an {\ensuremath{\alpha}}-disc in dwarf galaxies with a resolved interstellar medium}",
      journal = {\mnras},
         year = 2026,
        month = may,
       volume = {548},
       number = {1},
          eid = {stag580},
        pages = {stag580},
          doi = {10.1093/mnras/stag580},
archivePrefix = {arXiv},
       eprint = {2510.23548},
 primaryClass = {astro-ph.GA},
       adsurl = {https://ui.adsabs.harvard.edu/abs/2026MNRAS.548ag580S}
}

@ARTICLE{Hu2016,
       author = {{Hu}, Chia-Yu and {Naab}, Thorsten and {Walch}, Stefanie and {Glover}, Simon C.~O. and {Clark}, Paul C.},
        title = "{Star formation and molecular hydrogen in dwarf galaxies: a non-equilibrium view}",
      journal = {\mnras},
         year = 2016,
        month = jun,
       volume = {458},
       number = {4},
        pages = {3528-3553},
          doi = {10.1093/mnras/stw544},
archivePrefix = {arXiv},
       eprint = {1510.05644},
 primaryClass = {astro-ph.GA},
       adsurl = {https://ui.adsabs.harvard.edu/abs/2016MNRAS.458.3528H}
}

@ARTICLE{Hu2017,
       author = {{Hu}, Chia-Yu and {Naab}, Thorsten and {Glover}, Simon C.~O. and {Walch}, Stefanie and {Clark}, Paul C.},
        title = "{Variable interstellar radiation fields in simulated dwarf galaxies: supernovae versus photoelectric heating}",
      journal = {\mnras},
         year = 2017,
        month = oct,
       volume = {471},
       number = {2},
        pages = {2151-2173},
          doi = {10.1093/mnras/stx1773},
archivePrefix = {arXiv},
       eprint = {1701.08779},
 primaryClass = {astro-ph.GA},
       adsurl = {https://ui.adsabs.harvard.edu/abs/2017MNRAS.471.2151H}
}

@ARTICLE{Emerick2019,
       author = {{Emerick}, Andrew and {Bryan}, Greg L. and {Mac Low}, Mordecai-Mark},
        title = "{Simulating an isolated dwarf galaxy with multichannel feedback and chemical yields from individual stars}",
      journal = {\mnras},
         year = 2019,
        month = jan,
       volume = {482},
       number = {1},
        pages = {1304-1329},
          doi = {10.1093/mnras/sty2689},
archivePrefix = {arXiv},
       eprint = {1807.07182},
 primaryClass = {astro-ph.GA},
       adsurl = {https://ui.adsabs.harvard.edu/abs/2019MNRAS.482.1304E}
}

@ARTICLE{Lahen2020,
       author = {{Lah{\'e}n}, Natalia and {Naab}, Thorsten and {Johansson}, Peter H. and {Elmegreen}, Bruce and {Hu}, Chia-Yu and {Walch}, Stefanie and {Steinwandel}, Ulrich P. and {Moster}, Benjamin P.},
        title = "{The GRIFFIN Project{\textemdash}Formation of Star Clusters with Individual Massive Stars in a Simulated Dwarf Galaxy Starburst}",
      journal = {\apj},
         year = 2020,
        month = mar,
       volume = {891},
       number = {1},
          eid = {2},
        pages = {2},
          doi = {10.3847/1538-4357/ab7190},
archivePrefix = {arXiv},
       eprint = {1911.05093},
 primaryClass = {astro-ph.GA},
       adsurl = {https://ui.adsabs.harvard.edu/abs/2020ApJ...891....2L}
}

@ARTICLE{Deng2024,
       author = {{Deng}, Yunwei and {Li}, Hui and {Liu}, Boyuan and {Kannan}, Rahul and {Smith}, Aaron and {Bryan}, Greg L.},
        title = "{RIGEL: Simulating dwarf galaxies at solar mass resolution with radiative transfer and feedback from individual massive stars}",
      journal = {\aap},
         year = 2024,
        month = nov,
       volume = {691},
          eid = {A231},
        pages = {A231},
          doi = {10.1051/0004-6361/202450699},
archivePrefix = {arXiv},
       eprint = {2405.08869},
 primaryClass = {astro-ph.GA},
       adsurl = {https://ui.adsabs.harvard.edu/abs/2024A&A...691A.231D}
}

@ARTICLE{Smith2021,
       author = {{Smith}, Matthew C. and {Bryan}, Greg L. and {Somerville}, Rachel S. and {Hu}, Chia-Yu and {Teyssier}, Romain and {Burkhart}, Blakesley and {Hernquist}, Lars},
        title = "{Efficient early stellar feedback can suppress galactic outflows by reducing supernova clustering}",
      journal = {\mnras},
         year = 2021,
        month = sep,
       volume = {506},
       number = {3},
        pages = {3882-3915},
          doi = {10.1093/mnras/stab1896},
archivePrefix = {arXiv},
       eprint = {2009.11309},
 primaryClass = {astro-ph.GA},
       adsurl = {https://ui.adsabs.harvard.edu/abs/2021MNRAS.506.3882S}
}

@ARTICLE{Andersson2023,
       author = {{Andersson}, Eric P. and {Agertz}, Oscar and {Renaud}, Florent and {Teyssier}, Romain},
        title = "{INFERNO: Galactic winds in dwarf galaxies with star-by-star simulations including runaway stars}",
      journal = {\mnras},
         year = 2023,
        month = may,
       volume = {521},
       number = {2},
        pages = {2196-2214},
          doi = {10.1093/mnras/stad692},
archivePrefix = {arXiv},
       eprint = {2209.06218},
 primaryClass = {astro-ph.GA},
       adsurl = {https://ui.adsabs.harvard.edu/abs/2023MNRAS.521.2196A}
}

@ARTICLE{DiMatteo2012,
       author = {{Di Matteo}, T. and {Khandai}, N. and {DeGraf}, C. and {Feng}, Y. and {Croft}, R.~A.~C. and {Lopez}, J. and {Springel}, V.},
        title = "{Cold Flows and the First Quasars}",
      journal = {\apjl},
         year = 2012,
        month = feb,
       volume = {745},
       number = {2},
          eid = {L29},
        pages = {L29},
          doi = {10.1088/2041-8205/745/2/L29},
archivePrefix = {arXiv},
       eprint = {1107.1253},
 primaryClass = {astro-ph.CO},
       adsurl = {https://ui.adsabs.harvard.edu/abs/2012ApJ...745L..29D}
}

@ARTICLE{Hirschmann2014,
       author = {{Hirschmann}, Michaela and {Dolag}, Klaus and {Saro}, Alexandro and {Bachmann}, Lisa and {Borgani}, Stefano and {Burkert}, Andreas},
        title = "{Cosmological simulations of black hole growth: AGN luminosities and downsizing}",
      journal = {\mnras},
         year = 2014,
        month = aug,
       volume = {442},
       number = {3},
        pages = {2304-2324},
          doi = {10.1093/mnras/stu1023},
archivePrefix = {arXiv},
       eprint = {1308.0333},
 primaryClass = {astro-ph.CO},
       adsurl = {https://ui.adsabs.harvard.edu/abs/2014MNRAS.442.2304H}
}

@ARTICLE{Vogelsberger2014,
       author = {{Vogelsberger}, Mark and {Genel}, Shy and {Springel}, Volker and {Torrey}, Paul and {Sijacki}, Debora and {Xu}, Dandan and {Snyder}, Greg and {Nelson}, Dylan and {Hernquist}, Lars},
        title = "{Introducing the Illustris Project: simulating the coevolution of dark and visible matter in the Universe}",
      journal = {\mnras},
         year = 2014,
        month = oct,
       volume = {444},
       number = {2},
        pages = {1518-1547},
          doi = {10.1093/mnras/stu1536},
archivePrefix = {arXiv},
       eprint = {1405.2921},
 primaryClass = {astro-ph.CO},
       adsurl = {https://ui.adsabs.harvard.edu/abs/2014MNRAS.444.1518V}
}

@ARTICLE{Dubois2014,
       author = {{Dubois}, Y. and {Pichon}, C. and {Welker}, C. and {Le Borgne}, D. and {Devriendt}, J. and {Laigle}, C. and {Codis}, S. and {Pogosyan}, D. and {Arnouts}, S. and {Benabed}, K. and {Bertin}, E. and {Blaizot}, J. and {Bouchet}, F. and {Cardoso}, J.-F. and {Colombi}, S. and {de Lapparent}, V. and {Desjacques}, V. and {Gavazzi}, R. and {Kassin}, S. and {Kimm}, T. and {McCracken}, H. and {Milliard}, B. and {Peirani}, S. and {Prunet}, S. and {Rouberol}, S. and {Silk}, J. and {Slyz}, A. and {Sousbie}, T. and {Teyssier}, R. and {Tresse}, L. and {Treyer}, M. and {Vibert}, D. and {Volonteri}, M.},
        title = "{Dancing in the dark: galactic properties trace spin swings along the cosmic web}",
      journal = {\mnras},
         year = 2014,
        month = oct,
       volume = {444},
       number = {2},
        pages = {1453-1468},
          doi = {10.1093/mnras/stu1227},
archivePrefix = {arXiv},
       eprint = {1402.1165},
 primaryClass = {astro-ph.CO},
       adsurl = {https://ui.adsabs.harvard.edu/abs/2014MNRAS.444.1453D}
}

@ARTICLE{Schaye2015,
       author = {{Schaye}, Joop and {Crain}, Robert A. and {Bower}, Richard G. and {Furlong}, Michelle and {Schaller}, Matthieu and {Theuns}, Tom and {Dalla Vecchia}, Claudio and {Frenk}, Carlos S. and {McCarthy}, I.~G. and {Helly}, John C. and {Jenkins}, Adrian and {Rosas-Guevara}, Y.~M. and {White}, Simon D.~M. and {Baes}, Maarten and {Booth}, C.~M. and {Camps}, Peter and {Navarro}, Julio F. and {Qu}, Yan and {Rahmati}, Alireza and {Sawala}, Till and {Thomas}, Peter A. and {Trayford}, James},
        title = "{The EAGLE project: simulating the evolution and assembly of galaxies and their environments}",
      journal = {\mnras},
         year = 2015,
        month = jan,
       volume = {446},
       number = {1},
        pages = {521-554},
          doi = {10.1093/mnras/stu2058},
archivePrefix = {arXiv},
       eprint = {1407.7040},
 primaryClass = {astro-ph.GA},
       adsurl = {https://ui.adsabs.harvard.edu/abs/2015MNRAS.446..521S}
}

@ARTICLE{Tremmel2017,
       author = {{Tremmel}, M. and {Karcher}, M. and {Governato}, F. and {Volonteri}, M. and {Quinn}, T.~R. and {Pontzen}, A. and {Anderson}, L. and {Bellovary}, J.},
        title = "{The Romulus cosmological simulations: a physical approach to the formation, dynamics and accretion models of SMBHs}",
      journal = {\mnras},
         year = 2017,
        month = sep,
       volume = {470},
       number = {1},
        pages = {1121-1139},
          doi = {10.1093/mnras/stx1160},
archivePrefix = {arXiv},
       eprint = {1607.02151},
 primaryClass = {astro-ph.GA},
       adsurl = {https://ui.adsabs.harvard.edu/abs/2017MNRAS.470.1121T}
}

@ARTICLE{Dave2019,
       author = {{Dav{\'e}}, Romeel and {Angl{\'e}s-Alc{\'a}zar}, Daniel and {Narayanan}, Desika and {Li}, Qi and {Rafieferantsoa}, Mika H. and {Appleby}, Sarah},
        title = "{SIMBA: Cosmological simulations with black hole growth and feedback}",
      journal = {\mnras},
         year = 2019,
        month = jun,
       volume = {486},
       number = {2},
        pages = {2827-2849},
          doi = {10.1093/mnras/stz937},
archivePrefix = {arXiv},
       eprint = {1901.10203},
 primaryClass = {astro-ph.GA},
       adsurl = {https://ui.adsabs.harvard.edu/abs/2019MNRAS.486.2827D}
}

@ARTICLE{Springel2018,
       author = {{Springel}, Volker and {Pakmor}, R{\"u}diger and {Pillepich}, Annalisa and {Weinberger}, Rainer and {Nelson}, Dylan and {Hernquist}, Lars and {Vogelsberger}, Mark and {Genel}, Shy and {Torrey}, Paul and {Marinacci}, Federico and {Naiman}, Jill},
        title = "{First results from the IllustrisTNG simulations: matter and galaxy clustering}",
      journal = {\mnras},
         year = 2018,
        month = mar,
       volume = {475},
       number = {1},
        pages = {676-698},
          doi = {10.1093/mnras/stx3304},
archivePrefix = {arXiv},
       eprint = {1707.03397},
 primaryClass = {astro-ph.GA},
       adsurl = {https://ui.adsabs.harvard.edu/abs/2018MNRAS.475..676S}
}

@ARTICLE{Schaye2023,
       author = {{Schaye}, Joop and {Kugel}, Roi and {Schaller}, Matthieu and {Helly}, John C. and {Braspenning}, Joey and {Elbers}, Willem and {McCarthy}, Ian G. and {van Daalen}, Marcel P. and {Vandenbroucke}, Bert and {Frenk}, Carlos S. and {Kwan}, Juliana and {Salcido}, Jaime and {Bah{\'e}}, Yannick M. and {Borrow}, Josh and {Chaikin}, Evgenii and {Hahn}, Oliver and {Hu{\v{s}}ko}, Filip and {Jenkins}, Adrian and {Lacey}, Cedric G. and {Nobels}, Folkert S.~J.},
        title = "{The FLAMINGO project: cosmological hydrodynamical simulations for large-scale structure and galaxy cluster surveys}",
      journal = {\mnras},
         year = 2023,
        month = dec,
       volume = {526},
       number = {4},
        pages = {4978-5020},
          doi = {10.1093/mnras/stad2419},
archivePrefix = {arXiv},
       eprint = {2306.04024},
 primaryClass = {astro-ph.CO},
       adsurl = {https://ui.adsabs.harvard.edu/abs/2023MNRAS.526.4978S}
}

@ARTICLE{Choi2015,
       author = {{Choi}, Ena and {Ostriker}, Jeremiah P. and {Naab}, Thorsten and {Oser}, Ludwig and {Moster}, Benjamin P.},
        title = "{The impact of mechanical AGN feedback on the formation of massive early-type galaxies}",
      journal = {\mnras},
         year = 2015,
        month = jun,
       volume = {449},
       number = {4},
        pages = {4105-4116},
          doi = {10.1093/mnras/stv575},
archivePrefix = {arXiv},
       eprint = {1403.1257},
 primaryClass = {astro-ph.CO},
       adsurl = {https://ui.adsabs.harvard.edu/abs/2015MNRAS.449.4105C}
}

@ARTICLE{Farcy2025,
       author = {{Farcy}, Marion and {Hirschmann}, Michaela and {Somerville}, Rachel S. and {Choi}, Ena and {Koudmani}, Sophie and {Naab}, Thorsten and {Weinberger}, Rainer and {Bennett}, Jake S. and {Bhowmick}, Aklant K. and {Choi}, Hyunseop and {Hernquist}, Lars and {Hlavacek-Larrondo}, Julie and {Terrazas}, Bryan A. and {Valentino}, Francesco},
        title = "{MISTRAL: a model for AGN winds from radiatively efficient accretion in cosmological simulations}",
      journal = {\mnras},
         year = 2025,
        month = oct,
       volume = {543},
       number = {2},
        pages = {967-993},
          doi = {10.1093/mnras/staf1464},
archivePrefix = {arXiv},
       eprint = {2504.08041},
 primaryClass = {astro-ph.GA},
       adsurl = {https://ui.adsabs.harvard.edu/abs/2025MNRAS.543..967F}
}

@ARTICLE{Ferriere2001,
       author = {{Ferri{\`e}re}, Katia M.},
        title = "{The interstellar environment of our galaxy}",
      journal = {Reviews of Modern Physics},
         year = 2001,
        month = oct,
       volume = {73},
       number = {4},
        pages = {1031-1066},
          doi = {10.1103/RevModPhys.73.1031},
archivePrefix = {arXiv},
       eprint = {astro-ph/0106359},
 primaryClass = {astro-ph},
       adsurl = {https://ui.adsabs.harvard.edu/abs/2001RvMP...73.1031F}
}

@ARTICLE{Tress2024,
       author = {{Tress}, R.~G. and {Sormani}, M.~C. and {Girichidis}, P. and {Glover}, S.~C.~O. and {Klessen}, R.~S. and {Smith}, R.~J. and {Sobacchi}, E. and {Armillotta}, L. and {Barnes}, A.~T. and {Battersby}, C. and {Bogue}, K.~R.~J. and {Brucy}, N. and {Colzi}, L. and {Federrath}, C. and {Garc{\'\i}a}, P. and {Ginsburg}, A. and {G{\"o}ller}, J. and {Hatchfield}, H.~P. and {Henkel}, C. and {Hennebelle}, P. and {Henshaw}, J.~D. and {Hirschmann}, M. and {Hu}, Y. and {Kauffmann}, J. and {Kruijssen}, J.~M.~D. and {Lazarian}, A. and {Lipman}, D. and {Longmore}, S.~N. and {Morris}, M.~R. and {Nogueras-Lara}, F. and {Petkova}, M.~A. and {Pillai}, T.~G.~S. and {Rivilla}, V.~M. and {S{\'a}nchez-Monge}, {\'A}. and {Soler}, J.~D. and {Whitworth}, D. and {Zhang}, Q.},
        title = "{Magnetic field morphology and evolution in the Central Molecular Zone and its effect on gas dynamics}",
      journal = {\aap},
         year = 2024,
        month = nov,
       volume = {691},
          eid = {A303},
        pages = {A303},
          doi = {10.1051/0004-6361/202450035},
archivePrefix = {arXiv},
       eprint = {2403.13048},
 primaryClass = {astro-ph.GA},
       adsurl = {https://ui.adsabs.harvard.edu/abs/2024A&A...691A.303T}
}

@ARTICLE{Whitworth2023,
       author = {{Whitworth}, David J. and {Smith}, Rowan J. and {Klessen}, Ralf S. and {Mac Low}, Mordecai-Mark and {Glover}, Simon C.~O. and {Tress}, Robin and {Pakmor}, R{\"u}diger and {Soler}, Juan D.},
        title = "{Magnetic fields do not suppress global star formation in low metallicity dwarf galaxies}",
      journal = {\mnras},
         year = 2023,
        month = mar,
       volume = {520},
       number = {1},
        pages = {89-106},
          doi = {10.1093/mnras/stad105},
archivePrefix = {arXiv},
       eprint = {2210.04922},
 primaryClass = {astro-ph.GA},
       adsurl = {https://ui.adsabs.harvard.edu/abs/2023MNRAS.520...89W}
}

@ARTICLE{Haardt2012,
       author = {{Haardt}, Francesco and {Madau}, Piero},
        title = "{Radiative Transfer in a Clumpy Universe. IV. New Synthesis Models of the Cosmic UV/X-Ray Background}",
      journal = {\apj},
         year = 2012,
        month = feb,
       volume = {746},
       number = {2},
          eid = {125},
        pages = {125},
          doi = {10.1088/0004-637X/746/2/125},
       adsurl = {https://ui.adsabs.harvard.edu/abs/2012ApJ...746..125H}
}

@ARTICLE{Brugaletta2025,
       author = {{Brugaletta}, Vittoria and {Walch}, Stefanie and {Naab}, Thorsten and {Rathjen}, Tim-Eric and {Girichidis}, Philipp and {Seifried}, Daniel and {N{\"u}rnberger}, Pierre Colin and {W{\"u}nsch}, Richard and {Glover}, Simon C.~O. and {Pal}, Sanjit and {Wasmuth}, Lukas},
        title = "{SILCC ─ IX. The multiphase interstellar medium at low metallicity}",
      journal = {\mnras},
         year = 2025,
        month = nov,
       volume = {543},
       number = {4},
        pages = {4286-4311},
          doi = {10.1093/mnras/staf1713},
archivePrefix = {arXiv},
       eprint = {2507.08126},
 primaryClass = {astro-ph.GA},
       adsurl = {https://ui.adsabs.harvard.edu/abs/2025MNRAS.543.4286B}
}

@ARTICLE{Hopkins2024,
       author = {{Hopkins}, Philip F. and {Grudic}, Michael Y. and {Su}, Kung-Yi and {Wellons}, Sarah and {Angles-Alcazar}, Daniel and {Steinwandel}, Ulrich P. and {Guszejnov}, David and {Murray}, Norman and {Faucher-Giguere}, Claude-Andre and {Quataert}, Eliot and {Keres}, Dusan},
        title = "{FORGE'd in FIRE: Resolving the End of Star Formation and Structure of AGN Accretion Disks from Cosmological Initial Conditions}",
      journal = {The Open Journal of Astrophysics},
         year = 2024,
        month = mar,
       volume = {7},
          eid = {18},
        pages = {18},
          doi = {10.21105/astro.2309.13115},
archivePrefix = {arXiv},
       eprint = {2309.13115},
 primaryClass = {astro-ph.GA},
       adsurl = {https://ui.adsabs.harvard.edu/abs/2024OJAp....7E..18H}
}

@ARTICLE{Fiacconi2018,
       author = {{Fiacconi}, Davide and {Sijacki}, Debora and {Pringle}, J.~E.},
        title = "{Galactic nuclei evolution with spinning black holes: method and implementation}",
      journal = {\mnras},
         year = 2018,
        month = jul,
       volume = {477},
       number = {3},
        pages = {3807-3835},
          doi = {10.1093/mnras/sty893},
archivePrefix = {arXiv},
       eprint = {1712.00023},
 primaryClass = {astro-ph.GA},
       adsurl = {https://ui.adsabs.harvard.edu/abs/2018MNRAS.477.3807F}
}

@ARTICLE{Cenci2021,
       author = {{Cenci}, Elia and {Sala}, Luca and {Lupi}, Alessandro and {Capelo}, Pedro R. and {Dotti}, Massimo},
        title = "{Black hole spin evolution in warped accretion discs}",
      journal = {\mnras},
         year = 2021,
        month = jan,
       volume = {500},
       number = {3},
        pages = {3719-3727},
          doi = {10.1093/mnras/staa3449},
archivePrefix = {arXiv},
       eprint = {2011.06596},
 primaryClass = {astro-ph.GA},
       adsurl = {https://ui.adsabs.harvard.edu/abs/2021MNRAS.500.3719C}
}

@ARTICLE{Abramowicz1988,
       author = {{Abramowicz}, M.~A. and {Czerny}, B. and {Lasota}, J.~P. and {Szuszkiewicz}, E.},
        title = "{Slim Accretion Disks}",
      journal = {\apj},
         year = 1988,
        month = sep,
       volume = {332},
        pages = {646},
          doi = {10.1086/166683},
       adsurl = {https://ui.adsabs.harvard.edu/abs/1988ApJ...332..646A}
}

@ARTICLE{Kao2026,
       author = {{Kao}, Wei-Bo and {Capelo}, Pedro R. and {Cenci}, Elia and {Mayer}, Lucio and {Lupi}, Alessandro and {Sala}, Luca},
        title = "{A novel subgrid model for super-Eddington accretion of spinning black holes in galaxy-scale simulations}",
      journal = {\mnras},
         year = 2026,
        month = feb,
       volume = {546},
       number = {2},
          eid = {stag003},
        pages = {stag003},
          doi = {10.1093/mnras/stag003},
archivePrefix = {arXiv},
       eprint = {2504.19281},
 primaryClass = {astro-ph.GA},
       adsurl = {https://ui.adsabs.harvard.edu/abs/2026MNRAS.546ag003K}
}

@ARTICLE{Veilleux2020,
       author = {{Veilleux}, Sylvain and {Maiolino}, Roberto and {Bolatto}, Alberto D. and {Aalto}, Susanne},
        title = "{Cool outflows in galaxies and their implications}",
      journal = {\aapr},
         year = 2020,
        month = apr,
       volume = {28},
       number = {1},
          eid = {2},
        pages = {2},
          doi = {10.1007/s00159-019-0121-9},
archivePrefix = {arXiv},
       eprint = {2002.07765},
 primaryClass = {astro-ph.GA},
       adsurl = {https://ui.adsabs.harvard.edu/abs/2020A&ARv..28....2V}
}

@ARTICLE{Krumholz2019,
       author = {{Krumholz}, Mark R. and {Federrath}, Christoph},
        title = "{The Role of Magnetic Fields in Setting the Star Formation Rate and the Initial Mass Function}",
      journal = {Frontiers in Astronomy and Space Sciences},
         year = 2019,
        month = feb,
       volume = {6},
          eid = {7},
        pages = {7},
          doi = {10.3389/fspas.2019.00007},
archivePrefix = {arXiv},
       eprint = {1902.02557},
 primaryClass = {astro-ph.GA},
       adsurl = {https://ui.adsabs.harvard.edu/abs/2019FrASS...6....7K}
}

@ARTICLE{Hennebelle2019,
       author = {{Hennebelle}, Patrick and {Inutsuka}, Shu-ichiro},
        title = "{The role of magnetic field in molecular cloud formation and evolution}",
      journal = {Frontiers in Astronomy and Space Sciences},
         year = 2019,
        month = mar,
       volume = {6},
          eid = {5},
        pages = {5},
          doi = {10.3389/fspas.2019.00005},
archivePrefix = {arXiv},
       eprint = {1902.00798},
 primaryClass = {astro-ph.GA},
       adsurl = {https://ui.adsabs.harvard.edu/abs/2019FrASS...6....5H}
}

@ARTICLE{indriolo26,
       author = {{Indriolo}, Nick and {Ivlev}, Alexei V. and {Pellegrin}, T. and {Obolentseva}, M. and {Caselli}, Paola and {Jacob}, A.~M. and {Neufeld}, D.~A. and {Silsbee}, Kedron and {Wolfire}, M.~G.},
        title = "{Mapping the Cosmic-Ray Ionization Rate in the Local Galaxy with H3+}",
      journal = {\apj},
         year = 2026,
        month = jan,
       volume = {997},
       number = {1},
          eid = {123},
        pages = {123},
          doi = {10.3847/1538-4357/ae21ba},
archivePrefix = {arXiv},
       eprint = {2511.13915},
 primaryClass = {astro-ph.GA},
       adsurl = {https://ui.adsabs.harvard.edu/abs/2026ApJ...997..123I}
}

@ARTICLE{habing68,
       author = {{Habing}, H.~J.},
        title = "{The interstellar radiation density between 912 A and 2400 A}",
      journal = {\bain},
         year = 1968,
        month = jan,
       volume = {19},
        pages = {421},
       adsurl = {https://ui.adsabs.harvard.edu/abs/1968BAN....19..421H}
}

@ARTICLE{gong17,
       author = {{Gong}, Munan and {Ostriker}, Eve C. and {Wolfire}, Mark G.},
        title = "{A Simple and Accurate Network for Hydrogen and Carbon Chemistry in the Interstellar Medium}",
      journal = {\apj},
         year = 2017,
        month = jul,
       volume = {843},
       number = {1},
          eid = {38},
        pages = {38},
          doi = {10.3847/1538-4357/aa7561},
archivePrefix = {arXiv},
       eprint = {1610.09023},
 primaryClass = {astro-ph.GA},
       adsurl = {https://ui.adsabs.harvard.edu/abs/2017ApJ...843...38G}
}

@ARTICLE{menon26,
       author = {{Menon}, Shyam H. and {Sharda}, Piyush and {Burkhart}, Blakesley and {Grassi}, Tommaso},
        title = "{Non-equilibrium chemistry and radiation hydrodynamics in metal-poor and metal-rich interstellar gas}",
      journal = {arXiv e-prints},
         year = 2026,
        month = oct,
          eid = {arXiv:2610.17577},
        pages = {arXiv:2610.17577},
          doi = {10.48550/arXiv.2610.17577},
archivePrefix = {arXiv},
       eprint = {2610.17577},
 primaryClass = {astro-ph.GA},
       adsurl = {https://ui.adsabs.harvard.edu/abs/2026arXiv261017577M}
}

@ARTICLE{Banados2026,
       author = {{Banados}, Eduardo},
        title = "{Observations of Early Black Holes Before and After JWST}",
      journal = {arXiv e-prints},
         year = 2026,
        month = mar,
          eid = {arXiv:2603.21976},
        pages = {arXiv:2603.21976},
          doi = {10.48550/arXiv.2603.21976},
archivePrefix = {arXiv},
       eprint = {2603.21976},
 primaryClass = {astro-ph.GA},
       adsurl = {https://ui.adsabs.harvard.edu/abs/2026arXiv260321976B}
}

@ARTICLE{Pakmor2013,
       author = {{Pakmor}, R{\"u}diger and {Springel}, Volker},
        title = "{Simulations of magnetic fields in isolated disc galaxies}",
      journal = {\mnras},
         year = 2013,
        month = jun,
       volume = {432},
       number = {1},
        pages = {176-193},
          doi = {10.1093/mnras/stt428},
archivePrefix = {arXiv},
       eprint = {1212.1452},
 primaryClass = {astro-ph.CO},
       adsurl = {https://ui.adsabs.harvard.edu/abs/2013MNRAS.432..176P}
}

@ARTICLE{Gutkin2016,
       author = {{Gutkin}, Julia and {Charlot}, St{\'e}phane and {Bruzual}, Gustavo},
        title = "{Modelling the nebular emission from primeval to present-day star-forming galaxies}",
      journal = {\mnras},
         year = 2016,
        month = oct,
       volume = {462},
       number = {2},
        pages = {1757-1774},
          doi = {10.1093/mnras/stw1716},
archivePrefix = {arXiv},
       eprint = {1607.06086},
 primaryClass = {astro-ph.GA},
       adsurl = {https://ui.adsabs.harvard.edu/abs/2016MNRAS.462.1757G}
}

@ARTICLE{Bruzual2003,
       author = {{Bruzual}, G. and {Charlot}, S.},
        title = "{Stellar population synthesis at the resolution of 2003}",
      journal = {\mnras},
         year = 2003,
        month = oct,
       volume = {344},
       number = {4},
        pages = {1000-1028},
          doi = {10.1046/j.1365-8711.2003.06897.x},
archivePrefix = {arXiv},
       eprint = {astro-ph/0309134},
 primaryClass = {astro-ph},
       adsurl = {https://ui.adsabs.harvard.edu/abs/2003MNRAS.344.1000B}
}

@ARTICLE{Lecroq2024,
       author = {{Lecroq}, Marie and {Charlot}, St{\'e}phane and {Bressan}, Alessandro and {Bruzual}, Gustavo and {Costa}, Guglielmo and {Iorio}, Giuliano and {Spera}, Mario and {Mapelli}, Michela and {Chen}, Yang and {Chevallard}, Jacopo and et al.},
        title = "{Nebular emission from young stellar populations including binary stars}",
      journal = {\mnras},
         year = 2024,
        month = jan,
       volume = {527},
       number = {3},
        pages = {9480-9504},
          doi = {10.1093/mnras/stad3838},
archivePrefix = {arXiv},
       eprint = {2312.08432},
 primaryClass = {astro-ph.GA},
       adsurl = {https://scixplorer.org/abs/2024MNRAS.527.9480L}
}

@ARTICLE{Schaye2026,
       author = {{Schaye}, Joop and {Chaikin}, Evgenii and {Schaller}, Matthieu and {Ploeckinger}, Sylvia and {Hu{\v{s}}ko}, Filip and {McGibbon}, Robert J. and {Trayford}, James W. and {Ben{\'\i}tez-Llambay}, Alejandro and {Correa}, Camila and {Frenk}, Carlos S. and et al.},
        title = "{The COLIBRE project: cosmological hydrodynamical simulations of galaxy formation and evolution}",
      journal = {\mnras},
         year = 2026,
        month = may,
       volume = {548},
       number = {1},
          eid = {stag375},
        pages = {stag375},
          doi = {10.1093/mnras/stag375},
archivePrefix = {arXiv},
       eprint = {2508.21126},
 primaryClass = {astro-ph.GA},
       adsurl = {https://scixplorer.org/abs/2026MNRAS.548ag375S}
}

@ARTICLE{Somerville2015,
       author = {{Somerville}, Rachel S. and {Dav{\'e}}, Romeel},
        title = "{Physical Models of Galaxy Formation in a Cosmological Framework}",
      journal = {\araa},
         year = 2015,
        month = aug,
       volume = {53},
        pages = {51-113},
          doi = {10.1146/annurev-astro-082812-140951},
archivePrefix = {arXiv},
       eprint = {1412.2712},
 primaryClass = {astro-ph.GA},
       adsurl = {https://scixplorer.org/abs/2015ARA&A..53...51S}
}

@ARTICLE{Naab2017,
       author = {{Naab}, Thorsten and {Ostriker}, Jeremiah P.},
        title = "{Theoretical Challenges in Galaxy Formation}",
      journal = {\araa},
         year = 2017,
        month = aug,
       volume = {55},
       number = {1},
        pages = {59-109},
          doi = {10.1146/annurev-astro-081913-040019},
archivePrefix = {arXiv},
       eprint = {1612.06891},
 primaryClass = {astro-ph.GA},
       adsurl = {https://scixplorer.org/abs/2017ARA&A..55...59N}
}

@ARTICLE{RosasGuevara2015,
       author = {{Rosas-Guevara}, Y.~M. and {Bower}, R.~G. and {Schaye}, J. and {Furlong}, M. and {Frenk}, C.~S. and {Booth}, C.~M. and {Crain}, R.~A. and {Dalla Vecchia}, C. and {Schaller}, M. and {Theuns}, T.},
        title = "{The impact of angular momentum on black hole accretion rates in simulations of galaxy formation}",
      journal = {\mnras},
         year = 2015,
        month = nov,
       volume = {454},
       number = {1},
        pages = {1038-1057},
          doi = {10.1093/mnras/stv2056},
archivePrefix = {arXiv},
       eprint = {1312.0598},
 primaryClass = {astro-ph.CO},
       adsurl = {https://scixplorer.org/abs/2015MNRAS.454.1038R}
}

@ARTICLE{Girichidis2018,
       author = {{Girichidis}, Philipp and {Seifried}, Daniel and {Naab}, Thorsten and {Peters}, Thomas and {Walch}, Stefanie and {W{\"u}nsch}, Richard and {Glover}, Simon C.~O. and {Klessen}, Ralf S.},
        title = "{The SILCC project - V. The impact of magnetic fields on the chemistry and the formation of molecular clouds}",
      journal = {\mnras},
         year = 2018,
        month = nov,
       volume = {480},
       number = {3},
        pages = {3511-3540},
          doi = {10.1093/mnras/sty2016},
archivePrefix = {arXiv},
       eprint = {1808.05222},
 primaryClass = {astro-ph.GA},
       adsurl = {https://scixplorer.org/abs/2018MNRAS.480.3511G}
}

@ARTICLE{Neumayer2020,
       author = {{Neumayer}, Nadine and {Seth}, Anil and {B{\"o}ker}, Torsten},
        title = "{Nuclear star clusters}",
      journal = {\aapr},
         year = 2020,
        month = jul,
       volume = {28},
       number = {1},
          eid = {4},
        pages = {4},
          doi = {10.1007/s00159-020-00125-0},
archivePrefix = {arXiv},
       eprint = {2001.03626},
 primaryClass = {astro-ph.GA},
       adsurl = {https://ui.adsabs.harvard.edu/abs/2020A&ARv..28....4N}
}

@ARTICLE{Hoyer2024,
       author = {{Hoyer}, N. and {Arcodia}, R. and {Bonoli}, S. and {Merloni}, A. and {Neumayer}, N. and {Zhang}, Y. and {Comparat}, J.},
        title = "{Massive black holes in nuclear star clusters. Investigation with SRG/eROSITA X-ray data}",
      journal = {\aap},
         year = 2024,
        month = feb,
       volume = {682},
          eid = {A36},
        pages = {A36},
          doi = {10.1051/0004-6361/202347665},
archivePrefix = {arXiv},
       eprint = {2401.17288},
 primaryClass = {astro-ph.GA},
       adsurl = {https://scixplorer.org/abs/2024A&A...682A..36H}
}

@ARTICLE{Schutte2019,
       author = {{Schutte}, Zachary and {Reines}, Amy E. and {Greene}, Jenny E.},
        title = "{The Black Hole-Bulge Mass Relation Including Dwarf Galaxies Hosting Active Galactic Nuclei}",
      journal = {\apj},
         year = 2019,
        month = dec,
       volume = {887},
       number = {2},
          eid = {245},
        pages = {245},
          doi = {10.3847/1538-4357/ab35dd},
archivePrefix = {arXiv},
       eprint = {1908.00020},
 primaryClass = {astro-ph.GA},
       adsurl = {https://scixplorer.org/abs/2019ApJ...887..245S}
}

@ARTICLE{Partmann2026,
       author = {{Partmann}, Christian and {Somerville}, Rachel S. and {Hirschmann}, Michaela and {Rantala}, Antti and {Lah{\'e}n}, Natalia},
        title = "{The coupled evolution of nuclear star clusters and intermediate-mass black holes in a dwarf-galaxy merger}",
      journal = {arXiv e-prints},
         year = 2026,
       eprint = {2610.38767},
archivePrefix = {arXiv},
 primaryClass = {astro-ph.GA},
          url = {https://arxiv.org/abs/2610.38767}
}

\begin{appendix}

\section{Chemical model and cooling function}
\label{app:network}
\subsection{Chemical model}
\label{app:chem}
The chemical network used in this study (available as part of the \sgchem module within \arepo) is a highly modified version of the NL97 network introduced in \citet{gc12}, which was itself based on earlier work by \citet{nl97} and \citet{gm07}. The original NL97 network includes a treatment of hydrogen chemistry suitable for use in gas with metallicities ${\rm Z} \sim 0.01 \: {\rm Z}_{\odot}$ and above, where H$_{2}$ forms predominantly on dust grains, and also includes an extremely simple model\footnote{Although more sophisticated models for CO formation are available \citep[e.g.][]{gong17,menon26}, we do not consider their additional computational expense to be justified for the present study, since they have only a minor impact on the gas cooling \citep{gc12}.}
for CO formation from C$^{+}$. We have modified this network to account for H$_{2}$ formation from pathways involving the H$^{-}$ and H$_{2}^{+}$ ions, which dominate at very low or zero metallicities \citep{glover03}. At these metallicities, three-body H$_{2}$ formation can also become important \citep{palla83}, but this only occurs at very high densities ($n > 10^{9} \: {\rm cm^{-3}}$) that are not reached in our simulations, and so we do not include three-body processes in our current chemical network. In addition, we have extended the treatment of H$_{2}$ destruction to account for several processes not included in the original NL97 network. Finally, we have added a simple treatment of the chemistry of He and He$^{+}$, since this can become important in X-ray dominated regions. 

\begin{table*}
\caption{List of chemical reactions included in our chemical network.}
\begin{center}
\begin{tabular}{cll}
ID & Reaction & Reference(s) \\
\hline
1* & ${\rm H + e^{-} \rightarrow {\rm H^{+} + e^{-} + e^{-}}}$ & Fit by \citet{abel97} to data from \citet{janev87} \\
2* & ${\rm H^{+} + e^{-} \rightarrow H + \gamma}$ & Case B rate from \citet{fer92} \\
3* & ${\rm H^{+} + e^{-} (grain) \rightarrow H}$ & \citet{wd01a} \\
4 & ${\rm H + \gamma \rightarrow H^{+} + e^{-}}$ & Computed using \sweep (see Sect.~\ref{sect:sweep}) \\
5* & ${\rm H + C.R. \rightarrow H^{+} + e^{-}}$ &  See text \\
6 & ${\rm H + e^{-} \rightarrow H^- + \gamma}$ & \citet{wish79} \\
7 & ${\rm H^- + H \rightarrow H_2 + e^- }$ & \citet{kreckel10} \\
8 & ${\rm H^- + H^+ \rightarrow H + H }$ & \citet{croft99} \\
9 & ${\rm H^- + H^+ \rightarrow H_2^+ + e^- }$ & \citet{p78} \\
10 & ${\rm H^- + H \rightarrow H + H + e^- }$ & Same as reaction 1 \\
11 & ${\rm H^- + e^- \rightarrow H + e^- + e^- }$ & Same as reaction 1 \\
12 & ${\rm H^- + He^{+} \rightarrow H + He }$ & \citet{ph94} \\
13 & ${\rm H^- + \gamma \rightarrow H + e^- }$ & See text \\
14 & ${\rm H + H^+ \rightarrow H_2^+ + \gamma }$ & Fit by \citet{latif15} to calculations from \citet{coppola11} \\
15 & ${\rm H_2^+ + H \rightarrow H_2 + H^+ }$ & \citet{kah79} \\
16 & ${\rm H_2^+ + e \rightarrow H + H }$ & Fit by \citet{abel97} to data from \citet{s94} \\
17 & ${\rm H_2^+ + \gamma \rightarrow H^+ + H }$ & See text \\
18* & ${\rm H + H (grain) \rightarrow H_2 }$ & \citet{hm79} \\
19 & ${\rm H_2 + e^- \rightarrow H + H + e^- }$ & \citet{tt02} \\
20 & ${\rm H_2 + e^- \rightarrow H^- + H }$ & Fit by \citet{gp98} to data from \citet{sa67} \\
21 & ${\rm H_2 + H^+ \rightarrow H_2^+ + H }$ & \citet{savin04a,savin04b} \\
22* & ${\rm H_2 + H \rightarrow H + H + H }$ & \citet{ms86,msm96} \\
23* & ${\rm H_2 + H_2 \rightarrow H + H + H_2 }$ & \citet{mkm98,msm96} \\
24 & ${\rm H_2 + He^+ \rightarrow H^+ + H + He }$ & \citet{b84} \\
25 & ${\rm H_2 + He^+ \rightarrow H_2^+ + He }$ & \citet{b84} \\
26* & ${\rm H_2 + \gamma \rightarrow H + H }$ & Computed using \sweep (see Sect.~\ref{sect:sweep}) \\
27 & ${\rm H_2 + \gamma \rightarrow H_2^+ + e^- }$ & Computed using \sweep (see Sect.~\ref{sect:sweep}) \\
28 & ${\rm H_2 + C.R. \rightarrow H + H^+ + e^- }$ & See text \\
29 & ${\rm H_2 + C.R. \rightarrow H + H }$ & See text \\
30 & ${\rm H_2 + C.R. \rightarrow H_2^+ + e^- }$ & See text \\
31 & ${\rm He + e^- \rightarrow He^+ + e^- + e^- }$ & Same as reaction 1 \\
 32 & ${\rm He^+ + e^- \rightarrow He + \gamma }$ & \citet{hs98} (radiative), \citet{b06} (dielectronic) \\
33 & ${\rm He^+ + e^{-} (grain) \rightarrow He}$ & Same as reaction 3 \\
34 & ${\rm He^+ + H \rightarrow He + H^+ }$ & \citet{z89} \\
35 & ${\rm He + H^+ \rightarrow He^+ + H }$ & \citet{k93} \\
36 & ${\rm He + \gamma \rightarrow He^+ + e^- }$ & Computed using \sweep (see Sect.~\ref{sect:sweep}) \\
37 & ${\rm He + C.R. \rightarrow He^+ + e^- }$ & See text \\
38* & ${\rm C^{+} + H_{2} \rightarrow CH_{x}}$ & See text \\
39* & ${\rm CH_{x} + O \rightarrow CO + H_{2}}$ & See text \\ 
40* & ${\rm CH_{x} + \gamma \rightarrow C^{+} + H_{2}}$ & See text \\
41* & ${\rm CO + \gamma \rightarrow C^{+} + O + e^{-}}$ & Computed using \sweep (see Sect.~\ref{sect:sweep}) \\
42 & ${\rm CO + He^{+} \rightarrow C^{+} + O + He}$ & \citet{pdan89} \\
43 & ${\rm CO + \gamma_{\rm pe} \rightarrow C^{+} + O + e^{-}}$ & See text \\
\hline
\end{tabular}
\label{tab:react}
\end{center}
Note: C.R.\ indicates a cosmic ray. $\gamma_{\rm pe}$ indicates an FUV photon generated locally in the gas by the collisional excitation of H or H$_{2}$ by the high energy photoelectrons generated by X-ray photoionisation. Reactions included in the original NL97 network of \citet{gc12} are indicated by an asterisk following the ID number.
\end{table*}

Most of the reactions that we have added to the NL97 network were taken from the primordial chemistry network first described in \citet{clark11}, but in many cases we are using updated values for the rate coefficients and so for convenience and reproducibility, we summarise in Table~\ref{tab:react} the full set of reactions included in our model. Reactions included in the original NL97 network are indicated by an asterisk following the ID number. The table also lists the sources from which we compiled the rate coefficients for these reactions. Several of the reactions require additional discussion, given below.

\subsubsection*{Ionisation by cosmic rays (reactions 5, 28--30, 37)}
The cosmic ray ionisation rate of atomic hydrogen ($\zeta_{\rm H}$) is an input parameter in our simulations. The rates of the other reactions involving cosmic rays are set by multiplying $\zeta_{\rm H}$ by scaling factors computed using the cosmic ray ionisation rates tabulated by \citet{umist99}.

\subsubsection*{H$^{-}$ photodetachment (reaction 13)}
The H$^{-}$ photodetachment rate includes contributions from photons produced locally, by stars or AGN, and from the cosmic microwave background (CMB). For the local contribution, we adopt a rate coefficient computed by \citet{glover03} for the Milky Way and rescale it by the strength of the interstellar radiation field in the grid cell of interest relative to the Milky Way value. The latter is computed using \sweep, as described in Sect.~\ref{sect:sweep}.

For the CMB contribution, we include two terms: one due to the underlying thermal black-body spectrum and a second due to the non-thermal photons produced during the recombination epoch \citep{hp06}. For the former, we use a rate coefficient from \citet{gp98}; for the latter, an expression from \citet{coppola11}. At redshifts $z < 125$, the non-thermal CMB contribution becomes more important than the thermal one. Both terms become negligible below $z \sim 50$.

\subsubsection*{H$_{2}^{+}$ photodissociation (reaction 17)}
We adopt a rate coefficient computed by \citet{glover10} for the local ISM and rescale it by the strength of the interstellar radiation field in the grid cell of interest relative to the Milky Way value, using a value for the field strength computed by \sweep (see Sect.~\ref{sect:sweep}). 

\subsubsection*{CO formation via CH$_{\rm x}$ (reactions 38-40)}
As in \citet{nl97}, we model CO formation in an approximate fashion by assuming that CO forms via an intermediate hydrocarbon radical (CH, CH$_{2}$) or molecular ion (CH$^{+}$, CH$_{2}^{+}$), all of which are collectively represented by a pseudo-species CH$_{x}$. As the formation of this intermediate species typically involves a slow radiative association reaction, whereas later stages in the reaction chain leading to CO involve fast non-radiative reactions, the initiating reaction will generally be the rate-limiting step in the formation of CO. We follow \citet{nl97} and adopt a temperature-independent value of $k_{\rm CH_{x}} = 5 \times 10^{-16} \: {\rm cm^{3} \: s^{-1}}$ for the reaction coefficient for this reaction (number 38 in Table~\ref{tab:react}). The fraction of CH$_{\rm x}$  that subsequently forms CO is then determined by the balance between the reaction of CH$_{\rm x}$ and atomic oxygen (reaction 39) and the photodissociation of CH$_{\rm x}$ (reaction 40). For reaction 39, we adopt the same rate coefficient as in \citet{nl97}. For reaction 40, we assume that the ratio of the rate coefficient to the CO photodissociation rate coefficient (reaction 41) is the same as in \citet{nl97}, and hence compute it by first computing the latter value and then applying a simple rescaling. 

\subsubsection*{CO photodissociation by locally generated FUV photons (reaction 43)}
The high energy photoelectrons produced by X-ray photoionisation of H, He, H$_{2}$ or metals can collisionally excite the electronic states of H, He and H$_{2}$. Radiative de-excitation of these states then  produces FUV photons. In gas with a low visual extinction, this contribution to the FUV radiation field is generally unimportant compared to the field produced directly by stellar sources, but in high A$_{\rm V}$ regions this local contribution can dominate \citep{prasad83}. In our chemical model, the most important consequence of this is that it provides an additional mechanism to destroy CO in regions of high extinction when the X-ray flux is strong. We account for this using a similar approach to \citet{umist12} and \citet{mackey19}: we write the rate per unit volume at which CO is destroyed by this mechanism as
\begin{equation}
R_{\rm CO} = 210 \left(\frac{T}{300 \: {\rm K}} \right)^{1.17} x_{\rm CO} \, R_{\rm ion, H_2},
\end{equation}
where $R_{\rm ion, H_{2}}$ is the H$_{2}$ photoionisation rate per unit volume.\footnote{In principle, we should distinguish between UV and X-ray photoionisation here, since this mechanism only operates for the latter. In practice, however, in situations in which the UV photoionisation rate of H$_{2}$ is large, CO will be rapidly photodissociated, and hence the precise value of $R_{\rm CO}$ that we compute in this case is of little importance.} Note that we assume here that the dominant contribution to $R_{\rm CO}$ comes from the electronic excitation of H$_{2}$. In conditions in which the CO abundance is substantial and this process is important, we will typically have very little atomic H relative to H$_{2}$ and so any contribution from H excitation is likely to be negligible. Moreover, although the He to H$_{2}$ ratio is not small, the photons produced by He excitation have energies above the H$_{2}$ photoionisation threshold and hence are far more likely to be absorbed by H$_{2}$ than by CO.

\subsection{Cooling function}
\label{app:cool}
\begin{table*}
\centering
\caption{Processes included in our cooling function.}
\begin{tabular}{ll}
\hline
Process & Reference(s) \\
\hline
{\bf Radiative cooling:} & \\
C$^{+}$ fine structure & \citet{sv02} (atomic data) \\
& \citet{fl77} (collisions with H$_{2}$) \\
& \citet{hm89} (collisions with H, low T) \\ 
& \citet{k86}  (collisions with H, high T) \\
& \citet{wb02} (collisions with e$^{-}$) \\
O fine structure & \citet{sv02} (atomic data) \\
& \citet{akd07} (collisions with H) \\
& \citet{gj07}  (collisions with H$_{2}$) \\
& \citet{bbt98} (collisions with e$^{-}$) \\
& \citet{p90,p96} (collisions with H$^{+}$) \\
Si fine structure & \citet{hm89} \\
Si$^+$ fine structure & \citet{sv02} (atomic data) \\
& \citet{r90} (collisions with H) \\
& \citet{dk91} (collisions with e$^{-}$) \\
H$_{2}$ ro-vibrational lines & \citet{ga08} \\
CO rotational lines & \citet{nk93,nlm95} \\
Atomic cooling (Lyman-$\alpha$) & \citet{black81,cen92} \\
Atomic cooling (helium) & See text \\
Atomic cooling (optical metal lines) & See text \\
Compton cooling & \citet{cen92} \\
\hline
{\bf Chemical cooling:} & \\
H collisional ionisation & See Table~\ref{tab:react} \\
He collisional ionisation & See Table~\ref{tab:react} \\
H$_{2}$ collisional dissociation & See Table~\ref{tab:react} \\
H$^{+}$ recombination & See Table~\ref{tab:react} \\
He$^{+}$ recombination & See Table~\ref{tab:react} \\
Grain surface recombination & \citet{bt94} \\
\hline
\end{tabular}
\label{tab:cool_model}
\end{table*}

In Table~\ref{tab:cool_model}, we list the main radiative and chemical processes included in our cooling function. In addition to the listed processes, we also include cooling due to gas-grain collisions, modelled as in \citet{hm89}, but in practice this is unimportant at the densities probed in our simulations. Our treatment of most of the cooling processes is the same as in \citet{mackey19}, and so for brevity we do not repeat the details here. However, we have made changes to how we treat cooling from helium, from the optical lines of metals such as C, N and O, and from chemical processes. We discuss these changes below. 

Radiative heating of the gas in our simulations is produced primarily by photoelectric heating, photoionisation by UV and X-ray photons, and the heating associated with cosmic ray ionisation. Photoelectric heating and photoionisation are discussed in Sect.~\ref{sect:sweep} (for the UV) and Appendix~\ref{sec:xray} (for X-rays). To treat heating by cosmic rays, we assume, following \citet{gl78}, that each ionisation of H or H$_{2}$ deposits 20~eV as heat.

To determine the dust temperature, we begin by computing two different estimates. In the first, we assume that heating by starlight dominates and find the dust temperature for which radiative heating is balanced by thermal emission from the dust grains. The radiative heating rate per unit volume is computed using \sweep, as described in Sect.~\ref{sect:sweep}. For the radiative cooling rate per unit volume, we use the following expression from \citet{gc12}
\begin{equation}
\Lambda_{\rm dust} = 4.68 \times 10^{-31} T_{\rm d}^6 {\cal D} n \: {\rm erg \, s^{-1} \, cm^{-3}},
\end{equation}
which is valid for dust temperatures in the range $5 < T_{\rm d} < 100$~K. Here, ${\cal D}$ is the dust-to-gas ratio in units of the solar neighbourhood value, and we assume, consistent with its treatment in the chemical model, that the grain size distribution is the same as in the local ISM. 

To compute our second estimate of $T_{\rm d}$, we assume that heating by X-rays dominates and following \citet{mackey19} write the equilibrium dust temperature in terms of the energy deposition rate per unit volume, $H_{\rm tot}$, as
\begin{equation}
T_{\rm d, X} = 150 \left( \frac{H_{\rm tot} / n}{10^{-18} \: {\rm erg \, s^{-1}}} \right)^{0.2} \: {\rm K},
\end{equation}
where $n$ is the number density of H nuclei. (The details of how $H_{\rm tot}$ is calculated are given in Appendix~\ref{sec:xray} below). Finally, we fix the dust temperature by taking the larger of these two estimated values:
\begin{equation}
T_{\rm d} = {\rm max}(T_{\rm d, UV}, T_{\rm d, X})
\end{equation}

This procedure gives the correct behaviour in the limits where X-ray or starlight heating dominate, but will slightly underestimate the dust temperature in situations where both processes contribute significantly to the dust heating rate. However, because of the steep temperature dependence of the dust cooling rate, the fractional error in the dust temperature resulting from this will be small, $\sim 10\%$ or less.

\subsubsection*{Cooling from helium and optical metal lines}
In previous versions of this cooling function, cooling due to line transitions in helium and metals (with the exception of low energy fine structure transitions such as [C$\,${\sc ii}]~158~$\mu$m or [O$\,${\sc i}]~63~$\mu$m) was treated using the simplifying assumption that He and all of the metals were in collisional ionisation equilibrium (CIE), allowing us to simply adopt the ion-by-ion CIE cooling rates tabulated by \citet{gf12}. This approach is computationally efficient, as it avoids the need to track the ionisation states of many different elements on the fly, but it has the disadvantage that it can be highly inaccurate in conditions where the ionisation states are very different from their CIE values. In particular, it is not a good approximation within HII regions, where photoionisation dominates. 

To address this weakness, in our current simulations we adopt a modified approach based on the one used in \citet{kim23}. To model metal line cooling in regions likely to be dominated by photoionisation, we explicitly track the contributions made by the optical lines of O, O$^{+}$, C$^{+}$, Si, Si$^{+}$, and N$^{+}$. For most of these transitions, we use the data listed in \citet{hm89}, but for cooling from N$^{+}$ we use an updated rate for collisional excitation by electrons, taken from \citet{tayal11}. To fix the Si and Si$^{+}$ abundances, we assume that the Si$^{+}$/Si ratio is the same as the C$^{+}$/CO ratio.\footnote{Taking the Si$^{+}$/Si ratio to track the C$^{+}$/C ratio would in principle be more accurate, but is not possible in this case as we do not track atomic carbon as a separate species in our chemical model.} To fix the O$^{+}$ and N$^{+}$ abundances, we assume that the O$^{+}$/O and N$^{+}$/N ratios are the same as the H$^{+}$/H ratio. Writing the sum of these nebular metal line contributions as $\Lambda_{\rm neb}$, we then write the total cooling rate due to these lines as
\begin{equation}
\Lambda_{\rm met} = (1 - S) \Lambda_{\rm neb} + S \Lambda_{\rm CIE},
\end{equation}
where $\Lambda_{\rm CIE}$ is our previous CIE cooling rate and where S is the sigmoid function
\begin{equation}
S(T) = \left[1 + \exp\left(\frac{-10(T - 0.5(T_{\rm t,1} + T_{\rm t, 2}))}{T_{\rm t, 2} - T_{\rm t, 1}} \right) \right]^{-1}
\end{equation}
with $T_{\rm t, 1} = 2 \times 10^{4}$~K and $T_{\rm t, 2} = 3.5 \times 10^{4}$~K. In ionised gas with $T < 2 \times 10^{4}$~K, most of which is photoionisation-dominated, $\Lambda_{\rm met} \simeq \Lambda_{\rm neb}$, while in hotter gas with $T > 3.5 \times 10^{4}$~K, most of which is collisionally dominated, $\Lambda_{\rm met} \simeq \Lambda_{\rm CIE}$. At intermediate temperatures, we smoothly interpolate between these two limits. Finally, to treat cooling by He, we include it in our calculation of $\Lambda_{\rm CIE}$ but not in our calculation of $\Lambda_{\rm met}$, since the He cooling rate is negligible at $T < 2 \times 10^{4}$~K.

\subsubsection*{Chemical cooling}
In \citet{mackey19}, we accounted for chemical cooling due to the collisional ionisation of H, collisional dissociation of H$_{2}$ and the radiative recombination of H$^{+}$. We continue to include these processes in our revised model but also now account for cooling due to the collisional ionisation of He, the radiative recombination of He$^{+}$, and due to recombination of ions with electrons on grain surfaces.

To model cooling due to collisional ionisation or dissociation, we adopt a cooling rate that is given by the chemical rate coefficient for the process in question multiplied by the ionisation potential or molecular binding energy, as appropriate. For cooling due to standard radiative recombination, we assume that each event removes approximately $kT$ of thermal energy from the gas. In the case of helium, we also account for the contribution from dielectronic recombination by using the rate for this process from \citet{b06} and assuming that each recombination results in 40.8~eV of cooling. Finally, for grain surface recombination, we use the cooling rate derived by \citet{bt94}. 

\section{Calculating the X-ray ionisation and heating rates}
\label{sec:xray}
Given an X-ray flux density $F_{\rm X}(E)$ (with units of erg~s$^{-1}$~cm$^{-2}$~eV$^{-1}$), we can write down the ionisation rate per unit volume of a chemical species $i$ as
\begin{eqnarray}
R_{{\rm ion}, i} & = & n_{i} \int_{E_{\rm min}}^{E_{\rm max}} E^{-1} F_{\rm X} \sigma_{i} \left(1 + \eta_{{\rm ion}, i, i}\right) \, {\rm d}E \nonumber \\
& + & \sum_{j \neq i} n_{j} \int_{E_{\rm min}}^{E_{\rm max}} E^{-1} F_{\rm X} \sigma_{j} \eta_{{\rm ion}, i, j} \, {\rm d}E,  \label{eq:rion}
\end{eqnarray}
where $n_{i}$ and $n_{j}$ are the number densities of species $i$ and $j$, respectively, $\sigma_{i}(E)$ and $\sigma_{j}(E)$ are the corresponding X-ray absorption cross-sections (described in Sect.~\ref{sec:sigmaX} below), and $\eta_{{\rm ion}, i, j}$ is the average number of secondary ionisations of species $i$ resulting from the photoionisation of species $j$, which in general is a function of the photon energy and the chemical composition of the gas. In our fiducial model, the minimum and maximum X-ray energies that we consider are taken to be $E_{\rm min} = 0.1$~keV and $E_{\rm max} = 10$~keV. In principle, the sum in Equation~\ref{eq:rion} should include terms for each molecule, atom and incompletely ionised ion present in the gas. In practice, it is generally sufficient to restrict it to atomic H and He, molecular hydrogen (H$_{2}$) and a single term representing absorption by heavier elements (``metals''), in which the abundance of metals relative to hydrogen is accounted for in the calculation of the cross-section, allowing us to use the H nucleon number density as the appropriate value of $n_{j}$ in this case.

As well as the ionisation rates, we can also write down an expression for the total energy deposition rate per unit volume. This is given by 
\begin{equation}
H_{\rm tot} = \sum_{i} n_{i} \int_{E_{\rm min}}^{E_{\rm max}} F_{\rm X} \sigma_{i} \, {\rm d}E,
\end{equation}
where we sum over all available gas-phase chemical species plus dust. As before, we treat absorption by metals collectively here, with a total cross-section that accounts for their abundance relative to hydrogen. Similarly, for the contribution from dust, the absorption cross-section we use is the value per H nucleon, and so as in the case of the metals, the appropriate value of $n_{i}$ in this case is the H nucleon number density.

Finally, since $H_{\rm tot}$ corresponds to the total rate at which X-ray energy is absorbed and does not distinguish between heating and photoionisation, it is helpful to write down an expression for the heating rate per unit volume of the gas. This is given by
\begin{equation}
\Gamma_{\rm X} =  \sum_{i} n_{i} \int_{E_{\rm min}}^{E_{\rm max}} E^{-1} F_{\rm X} \sigma_{i} (E - E_{{\rm th}, i}) \eta_{\rm heat} \, {\rm d}E,
\label{eq:heat}
\end{equation}
where $E_{{\rm th}, i}$ is the ionisation potential for species $i$ and $\eta_{\rm heat}$ is the heating efficiency (i.e.\ the mean fraction of the energy of the photoelectron that is converted into heat), which in general will depend on the energy of the photoelectron ($E - E_{{\rm th}, i}$) and the fractional ionisation of the gas. Note that the sum in Equation~\ref{eq:heat} includes all available gas phase species, but not the dust, as we assume that all of the energy released when an X-ray photon is absorbed by a dust grain is used to heat up the dust.

To determine the heating efficiency $\eta_{\rm heat}$ and the secondary ionisation factors $\eta_{{\rm ion}, i,j}$, we use results computed by \citet{dalgarno99} for a mix of H, He and H$_{2}$. These authors provide a simple fitting function describing the mean energy required per secondary ionisation of H, He and H$_{2}$ as a function of the H$_{2}$-to-H ratio and the fractional ionisation of the gas, with fitting parameters computed for a sparse grid of photoelectron energies. To compute $\eta_{{\rm ion}, i, j}$ for a particular primary species $i$ and secondary species $j$ for an X-ray photon energy $E$, we first calculate the energy of the photoelectron, $E - E_{{\rm th}, i}$, and then use this to determine the fitting parameters for species $j$, interpolating in the \citet{dalgarno99} tabulated values as necessary. This yields the mean energy per ionisation, $W_{\rm j}$; the secondary ionisation factor then follows as $\eta_{{\rm ion}, i, j} = \left(E - E_{{\rm th}, i} \right) / W_{j}$. Likewise, to compute $\eta_{\rm heat}$, we first compute the photoelectron energy and then use the \citet{dalgarno99} fitting function to determine what fraction of this energy is converted to heat, given the current chemical composition of the gas. In gas with a very large fractional ionisation, $x_{\rm e} > 0.1$, the \citet{dalgarno99} fit becomes invalid and so in this case we follow \citet{mackey19} and assume that the value of $\eta_{\rm heat}$ in the range $0.1 < x_{\rm e} \leq 1$ is a linear function of $x_{\rm e}$:
\begin{equation}
\eta_{\rm heat} = \eta_{\rm heat, 0.1} + \frac{1 - \eta_{\rm heat, 0.1}}{0.9} \left({\rm min}\left[1, x_{\rm e}\right] - 0.1\right),
\end{equation}
where $\eta_{\rm heat, 0.1}$ is the value of $\eta_{\rm heat}$ for $x_{\rm e} = 0.1$. Finally, note that for simplicity we assume that secondary ionisation is only significant for H, He and H$_{2}$, and not for any other chemical species, owing to the much larger abundance of these species relative to any others in the gas.\footnote{In highly ionised gas, the abundance of all of these species will be small and our assumption here will not be valid. However, in that case Coulomb collisions between the photoelectron and other electrons will rapidly thermalise the photoelectron's energy, implying that $\eta_{\rm heat} \sim 1$ and the efficiency of secondary ionisation will be very small. The \citet{dalgarno99} fitting functions account for this and therefore special treatment of this case is unnecessary.}

\subsection{X-ray absorption cross-sections}
\label{sec:sigmaX}
We account for the absorption of X-rays by atomic hydrogen, H$_{2}$, helium, metals and dust. For atomic hydrogen, we use the following functional form for the absorption cross-section, taken from \citet{band90}:
\begin{equation}
\sigma_{\rm H} = 6.0573 \times 10^{-16} y^{-3/2} (1 + y^{1/2})^{-4} \: {\rm cm^{2}},
\end{equation}
where $y = E / E_{0}$, $E$ is the photon energy in eV and $E_{0} = 6.8 \: {\rm eV}$. 

For absorption by atomic helium, we use the following expression, from \citet{yan98}:
\begin{align}
\sigma_{\rm He} & = 7.4 \times 10^{-18} F_{1}(x) \nonumber \\
& + 7.33 \times 10^{-22} \left(\frac{E}{1 \: {\rm keV}}\right)^{-7/2} F_{2}(x) \: {\rm cm^{2}}
\end{align}
where
\begin{equation}
F_{1}(x) = a_{1} x^{-s} + (1 - a_{1}) x^{-(s+1)},
\end{equation}
and
\begin{equation}
F_{2}(x) = 1 + a_{2} x^{-1/2} e^{-a_{3} x^{-1/2}},
\end{equation}
and where $E$ is the photon energy in eV, $x = E / 24.58 \: {\rm eV}$, $a_{1} = 7.3861$, $a_{2} = -3.2491$, $a_{3} = 1.1783$ and $s = 3.9119$. For simplicity, we neglect double photoionisation (${\rm He + \gamma \rightarrow He^{++} + e^{-} + e^{-}}$) as the cross-section for this process is never larger than a few percent of the single photoionisation cross-section \citep{yan98}. 

For absorption of X-rays by molecular hydrogen, we use the following expression from \citet{yan98,yan01}, valid for photon energies above 85~eV:
\begin{align}
\sigma_{\rm H_{2}} & = 4.557 \times 10^{-23} \left(1 - 2.003 x^{-1/2} - 4.806 x^{-1} \right. \nonumber \\
& + 50.577 x^{-3/2} - 171.044 x^{-2} + 231.608 x^{-5/2} \nonumber \\
& \left. -81.885 x^{-3} \right) \left(\frac{E}{1 \: {\rm keV}}\right)^{-7/2} \: {\rm cm^{2}},
\end{align}
where $E$ is the photon energy in eV and $x = E / 15.4$. As in the case of He, we neglect the minor contribution arising from double photoionisation.

To treat X-ray absorption by metals comprehensively is computationally expensive, as it requires us to keep track of the abundances and ionisation states of a broad range of elements. We have chosen to avoid this expense by making use of a simpler approach, inspired by \citet{gaches23}. We make two important  simplifying assumptions. First, we assume that the relative abundances of elements heavier than H and He are the same as at solar metallicity, so that we only need to keep track of the total metallicity and not the abundance of each element individually. Second, we assume that the ionisation states of the elements are given by their collisional ionisation equilibrium (CIE) values at a temperature of $10^{4}$~K. 

Using these assumptions, we compute the total metal absorption cross-section as a weighted sum of the contributions from each ionisation state of each element included in the calculation:
\begin{equation}
\sigma_{\rm metal, tot}(E) = \sum_{i}^{N_{\rm elem}} \sum_{j}^{N_{\rm state}} x_{ij} \sigma_{ij}(E).
\end{equation}
Here, $x_{ij}$ is the abundance relative to hydrogen of ionisation state $j$ of element $i$ and $\sigma_{ij}$ is the corresponding photoionisation cross-section. We include the contributions made by the elements C, O, N, Ne, Na, Mg, Al, Si, S, Ar, Ca, Fe and Ni, as collectively these dominate the total metal absorption cross-section, and so the total number of elements included is $N_{\rm elem} = 13$. The number of ionisation states included for each element, $N_{\rm state}$, varies from element to element, but in practice at $10^{4}$~K the dominant contribution comes from neutral and singly ionised metals, with a minor contribution from doubly ionised metals and a negligible contribution from higher ionisation states. Therefore, it is sufficient to set $N_{\rm state} = 3$.

To compute the abundances $x_{ij}$, we use elemental abundances taken from \citet{lodders09} and calculate the fraction of each element in each ionisation state using code adapted from the {\tt XRayCrossSections} Python notebook\footnote{\url{https://github.com/AstroBrandt/XRayCrossSections}} written by B.~Gaches \citep[see also][]{gaches23}. This code makes use of atomic data from the Chianti atomic database  and routines from the {\tt ChiantiPy} Python package\footnote{\url{https://github.com/chianti-atomic/ChiantiPy}} \citep{chianti,chianti_v11}. Finally, for the individual cross-sections $\sigma_{ij}$, we use the analytical fits given in \citet{verner95}, which have the form
\begin{equation}
\sigma(E) = \sigma_{0} F(y),
\end{equation}
where
\begin{equation}
F(y) = \left[(y-1)^{2} + y_{w}^{2}\right] y^{-Q} \left(1 + \sqrt{y/y_{a}} \right)^{-P}
\end{equation}
and where $y = E / E_{0}$, $Q = 5.5 + l - 0.5 P$, $l = 0, 1, 2$ is the subshell orbital quantum number, and $\sigma_{0}$, $E_{0}$, $y_{w}$, $y_{a}$ and $P$ are fit parameters. These fit parameters are taken from the public ViZieR catalogue\footnote{\url{http://vizier.cds.unistra.fr/viz-bin/VizieR?-source=J/A+AS/109/125}} associated with the \citet{verner95} paper.

Both of the assumptions that we make in order to treat metal absorption efficiently will break down in some circumstances. Our assumption of solar relative abundances likely breaks down at very low metallicities, where gas typically has been enriched by only a few supernovae, but in these conditions metal absorption is unimportant in comparison to the absorption of X-rays by hydrogen and helium. Our second assumption -- the use of CIE values at a reference temperature of $10^{4}$~K for the populations of the ionisation states -- will often be violated, as gas at this temperature will rarely be in CIE. However, we recover very similar cross-sections if we instead assume that all metals are present as neutral atoms, or if we assume that all metals with ionisation potentials $< 13.6$~eV are singly ionised (owing to the influence of the ISRF) and that those with higher ionisation potentials are fully neutral. Therefore, our decision to use CIE values here is merely one of computational convenience and should not have a large impact on the behaviour of our simulations. In practice, the main source of error here comes from the fact that by assuming a fixed temperature of $10^{4}$~K, we will not capture the suppression of the metal absorption cross-section that occurs in gas with $T \gg 10^{4} \: {\rm K}$ as more and more of the metals become fully ionised \citep{gaches23}. This becomes an important effect at temperatures $T \sim 10^{5}$~K and above and so we will tend to over-estimate the contribution of hot gas to the X-ray opacity. However, this gas typically has a low column density and hence is optically thin to X-rays regardless of whether we use our over-estimated values for the cross-sections or ones computed at a more representative temperature. Therefore, we do not expect this simplification to significantly affect the outcome of our simulations.

Finally, to model the absorption of X-rays by dust, we make use of an extinction curve computed by \citet{draine03a,draine03b,draine03c}. This assumes a \citet{wd01b} grain size distribution -- specifically, their model for Milky Way dust with $R_{\rm V} = 3.1$ -- renormalised by a constant factor of 0.93, as described on B.~Draine's website\footnote{\url{https://www.astro.princeton.edu/~draine/dust/dustmix.html}}.
To apply this to gas in which the dust-to-gas ratio differs from the local ISM, we make the simplifying assumption that the extinction curve scales linearly with the dust-to-gas ratio, i.e.\ we ignore any impact of changes in the shape of the grain size distribution. This simplification is consistent with our treatment of dust elsewhere in the chemical network. A more sophisticated treatment that properly accounts for the evolution of the grain size distribution with increasing galactic metallicity and age is outside of the scope of our current study, but would be a profitable avenue for future investigation.

\begin{figure}[!htbp]
\centering
\includegraphics[width=\columnwidth]{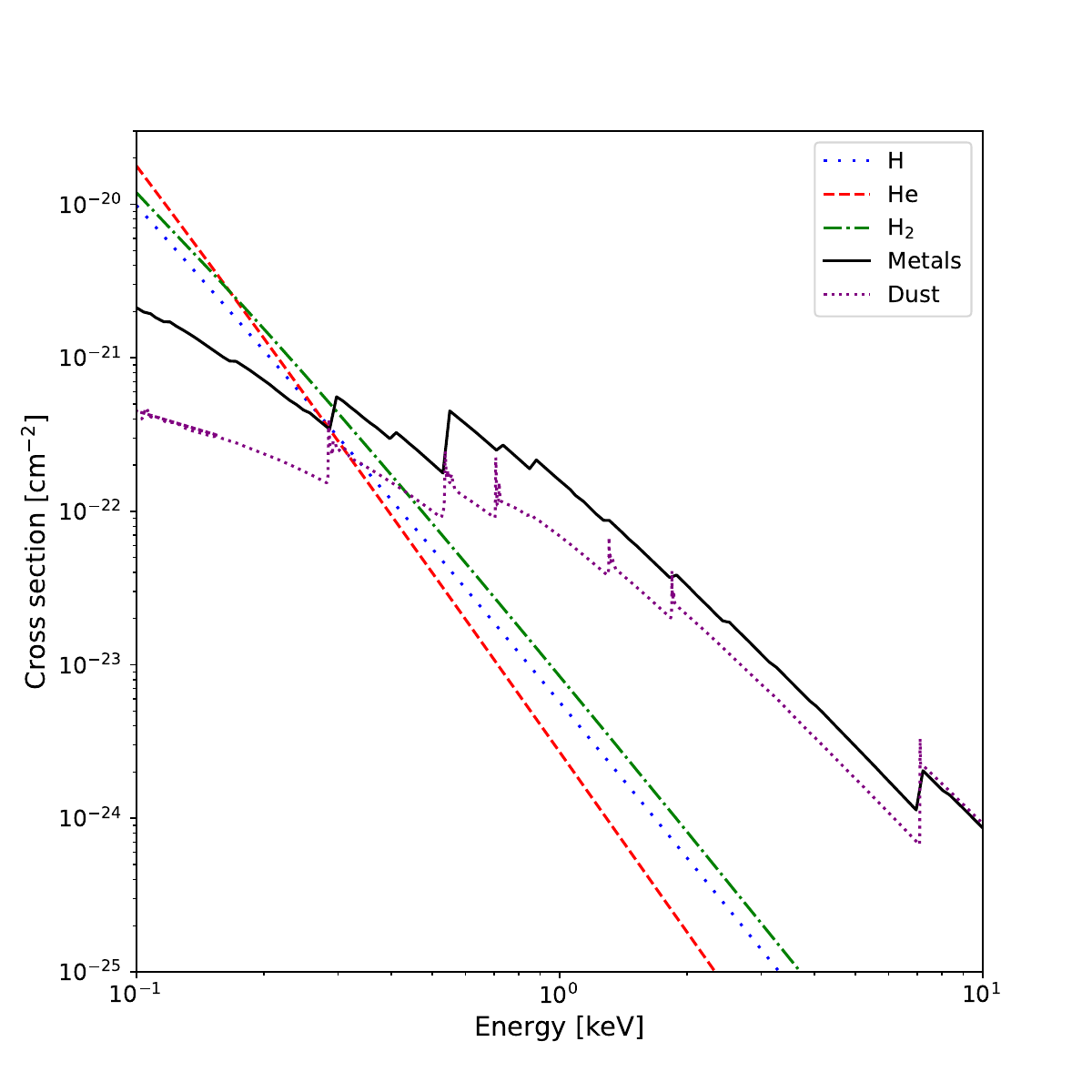}
\caption{Effective X-ray absorption cross-sections plotted as a function of energy for atomic H (blue dotted line), atomic He (red dashed line), H$_{2}$ (green dash-dotted line), metals (black solid line) and dust (purple dotted line). For H, He and H$_{2}$, we have weighted these values by illustrative fractional abundances of 0.5, 0.1, 0.25, respectively, corresponding to gas which is 50\% molecular. For the metals and dust, we have assumed solar metallicity and a dust-to-gas ratio that is the same as in the local ISM. Note that the spikes in the dust cross-section are a consequence of the behaviour of the dielectric function of the dust grains close to major absorption edges; see \citet{draine03c} for more discussion of this point.
\label{fig:sigmaX}}
\end{figure}

The total absorption cross-section as a function of energy is shown in Figure~\ref{fig:sigmaX}, which also indicates the individual contributions of H, He, H$_{2}$, metals and dust. For illustrative purposes, we have computed the cross-section for gas with fractional abundances of H, He and H$_2$ relative to the total number of H nuclei given by 0.5, 0.1 and 0.25, respectively, and with solar metallicity and a dust-to-gas ratio comparable to that in the local ISM. We see from the plot that at solar metallicity, absorption by H, H$_{2}$ and He dominate only for very soft X-rays ($E < 300$~eV), with absorption by metals (and to a lesser extent by dust) becoming more important above this energy. Decreasing the metallicity and the dust-to-gas ratio will shift the dust and metal curves downwards, allowing hydrogen and helium to dominate over a broader range of energies, but absorption by dust and metals remains important at all but the lowest metallicities (${\rm Z } < 0.01 \: {\rm Z_{\odot}}$).

\subsection{Computing bin-averaged cross-sections}
For reasons of computational efficiency, we want to represent the X-ray spectra of the sources in our simulations using as few energy bins as necessary. It is therefore necessary to average the X-ray absorption cross-section within each energy bin. We do this using the same approach as in \citet{mackey19} and \citet{gaches23}. For an energy bin with lower and upper bounds $E_{\rm l}$ and $E_{\rm u}$, we define the bin-averaged cross-section of absorption by species ${\rm X}$, $\langle \sigma_{\rm X} \rangle$,  such that
\begin{equation}
\exp \left(-\frac{\langle \sigma_{\rm X} \rangle}{\sigma_{\rm c}} \right) = \frac{1}{E_{\rm u} - E_{\rm l}} \int_{E_{\rm l}}^{E_{\rm u}} \exp \left(-\frac{\sigma_{\rm X}(E)}{\sigma_{\rm c}} \right) \, {\rm d}E,
\end{equation}
where $\sigma_{\rm X}(E)$ is the absorption cross-section of species X at energy $E$ and $\sigma_{\rm c} = \sigma_{\rm X}(E_{\rm c})$ with $E_{\rm c} = 0.5(E_{\rm l} + E_{\rm u})$, the energy at the mid-point of the bin. As explained in \citet{mackey19}, the strong energy dependence of the cross-sections means that averaging the attenuation factor over the bin rather than the cross-section gives a better representation of the amount of X-rays absorbed, particularly when the bin widths are large. To compute the total X-ray absorption cross-section, we average the cross-sections for H, H$_{2}$, He, metals and dust individually and then sum the averaged cross-sections, weighted by the appropriate factor (the fractional abundance for H, H$_{2}$ and He, the metallicity in units of solar for the metals, or the dust-to-gas ratio in units of the local ISM value for the dust).

\subsection{Choosing the number of X-ray energy bins}
\label{app:xraybins}
\begin{figure}
    \centering
    \includegraphics[width=\hsize]{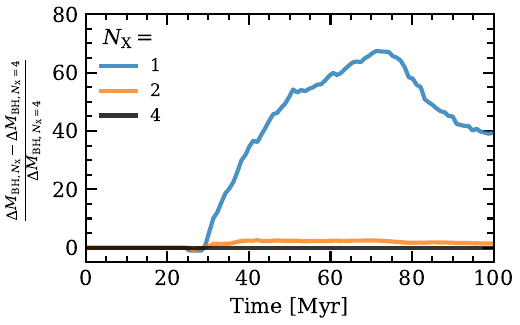}
    \caption{Relative growth of the central IMBH as a function of time, for a set of simulations with different $N_\text{X}$ number of X-ray energy bins ($N_\text{X} = 1$: blue curve, $N_\text{X} = 2$: orange curve), with respect to our fiducial set-up of $N_\text{X} = 4$ (black curve).}
    \label{fig:bh_growth_xraybins}
\end{figure}
\begin{figure}
    \centering
    \includegraphics[width=\hsize]{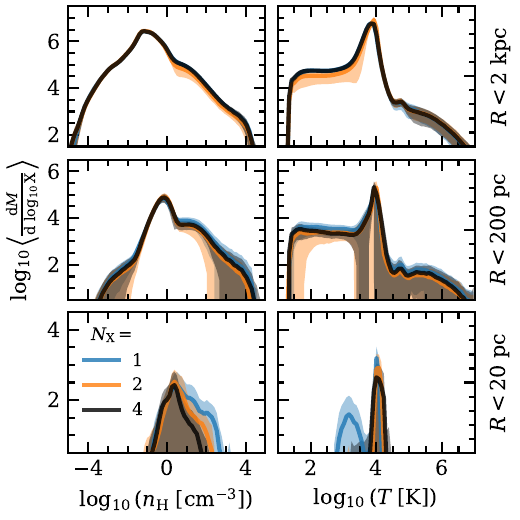}
    \caption{Mass-weighted probability density functions, integrated and averaged over time, of the gas density (left column) and temperature (right column) within $2 \kpc$ (top row), $200 \pc$ (middle row), and $20 \pc$ (bottom row) of the central IMBH in a set of simulations with different number of X-ray energy bins (different coloured lines). Background shaded areas correspond to one standard deviation.}
    \label{fig:ism_temperature_density_xraybins}
\end{figure}
In our quest to find an optimal number of X-ray energy bins, $N_\text{X}$, for the on-the-fly RT in our simulations of AGN X-ray radiation (see Sect.~\ref{sect:numerical_setup}), we prioritised ensuring that the growth of the central IMBH and the effects of AGN X-ray radiation on the ISM are both sufficiently converged, while keeping $N_\text{X}$ as low as possible to save computational power. Figure~\ref{fig:bh_growth_xraybins} shows the growth of an initial $10^4 \Msol$ IMBH when adopting $N_\text{X} = 1$ (blue line) and $N_\text{X} = 2$ (orange line), relative to when $N_\text{X} = 4$ (black line; by definition always equal to 0) which is the fiducial value in our set of simulations with AGN X-ray radiation included in Table~\ref{tab:simulation_suite}. None of the simulations in Fig.~\ref{fig:bh_growth_xraybins} have AGN UV radiation included, i.e., we purely investigate the impact of AGN X-ray radiation on the growth of the central IMBH. Based on this, it is clear that $N_\text{X} = 1$ overestimates the growth of IMBH by up to a factor $\sim 70$, while the relative difference between $N_\text{X} = 2$ and $N_\text{X} = 4$ is minimal. How the ISM is affected in these three simulations can be seen in Fig.~\ref{fig:ism_temperature_density_xraybins}, where we show for each simulation the time-averaged mass-weighted probability density function of the gas density and temperature (left and right column, respectively) of the ISM in the low-mass galaxy considering all of the gas inside a 2~kpc, 200~pc, and 20~pc radius sphere (top, middle, and bottom row, respectively) centred around the IMBH. On a global scale (top row), no distinct differences in the distributions of gas temperatures and densities can be distinguished between the simulations. The same is true on intermediate scales (middle row). However, close to the IMBH (bottom row), we can see an `excess' of dense gas and a `bump' of cold gas in the distributions. The `bump' of cold dense gas disappears when $N_\text{X} \geq 2$, and the `excess' of dense gas gets quickly reduced and lands within one standard deviation of the $N_\text{X} = 4$ case when $N_\text{X} = 2$. We acknowledge that a higher value than $N_\text{X} = 4$ is more accurate for the non-equilibrium chemistry of the gas, however, in terms of the dynamics of the gas and the accretion onto the IMBH, we conclude based on Figs.~\ref{fig:bh_growth_xraybins} and~\ref{fig:ism_temperature_density_xraybins} that $N_\text{X} = 4$ is sufficient for the purpose of this work which (among other things) is to study the impact of AGN X-ray radiation on the growth of the central IMBH in a low-mass galaxy.

\pagebreak

\section{Physical properties of our generated low-mass galaxy system}
\label{app:physicalprop_ic}
In this appendix, and more precisely in Table~\ref{tab:physicalprop_ic}, we present the physical properties of the IC for our low-mass galaxy system.
\begin{table}[ht!]
    \caption{Physical properties of each generated component making up our low-mass galaxy system (presented in Sect.~\ref{sect:initial_conditions}), as well as numerical details on their respective mass resolution and gravitational softening length of particles.}
    \label{tab:physicalprop_ic}
    \centering
    \begin{tabular}{ll}
        \hline\hline
        \textit{Dark Matter Halo} (NFW) & \\
        \quad Total mass [$\text{M}_\odot$] & $2.0\times 10^{10}$ \\
        \quad Critical radius $r_{200}$ [kpc] & 57 \\
        \quad Concentration parameter & 15 \\
        \quad Scale density [$\text{M}_\odot \ \text{kpc}^{-3}$] & $7.0 \times 10^5$ \\
        \quad Scale radius [kpc] & 3.8 \\
        \quad Resolution [$\text{M}_\odot$] & 500 \\
        \quad Softening length [pc] & 20 \\
        \hline
        \textit{Stellar Disc} (Exponential) & \\
        \quad Total mass [$\text{M}_\odot$] & $2.7\times 10^7$ \\
        \quad Scale length [kpc] & 0.83 \\
        \quad Scale height [pc] & 330 \\
        \quad Resolution [$\text{M}_\odot$] & 20 \\
        \quad Softening length [pc] & 2.0 \\
        \hline
        \textit{Gaseous Disc} (Miyamoto-Nagai) & \\
        \quad Total mass [$\text{M}_\odot$] & $5.3 \times 10^7$ \\
        \quad Scale length [kpc] & 1.66 \\
        \quad Scale height [pc] & 330 \\
        \quad Resolution [$\text{M}_\odot$] & 20 \\
        \quad Softening length\tablefootmark{a} [pc] & $\text{max}(\epsilon_\text{soft},~1.0)$ \\
        \hline
        \textit{Nuclear Star Cluster} (Hernquist) & \\
        \quad Total mass [$\text{M}_\odot$] & $5.0 \times 10^5$ \\
        \quad Scale length [kpc] & 2.2 \\
        \quad Resolution [$\text{M}_\odot$] & 10 \\
        \quad Softening length [pc] &  0.3 \\
        \hline
        \textit{Central Massive Black Hole} & \\
        \quad Initial mass [$\text{M}_\odot$] & $10^{3}$ or $10^{4}$ \\
        \quad Softening length [pc] & 0.2 \\
        \quad Accretion radius [pc] & 1.0 \\
        \hline
    \end{tabular}
    \tablefoot{%
        Star particles formed during the simulations are given a fixed softening length of $2.0 \pc$. \\
        \tablefoottext{a}{Gas cells have an adaptive softening length, $\epsilon_\text{soft}$, that is related to their size, as described in \citet{Springel2010}. The minimum value that $\epsilon_\text{soft}$ is allowed to have in our simulations is $1.0 \pc$.}
    }
\end{table}

\section{Additional figures}
\label{app:additional_figures}
Here we present some additional figures for our analysis in Sect.~\ref{sect:results}.

\begin{figure}
    \centering
    \includegraphics[width=\hsize]{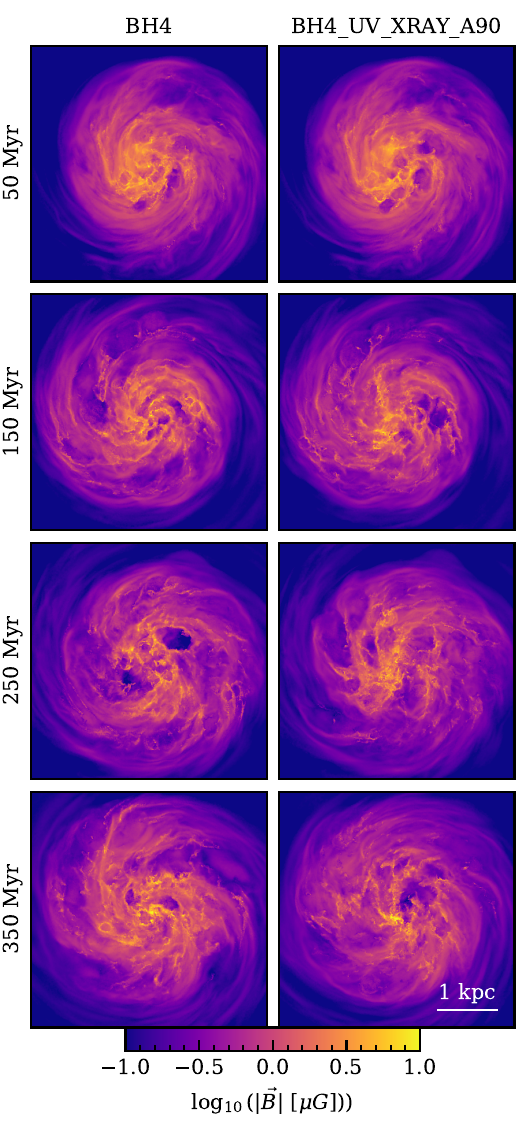}
    \caption{Visual maps showing the density-weighted magnetic field strength in the ISM of the low-mass dwarf galaxy for different snapshots over time (top to bottom rows) in the \texttt{BH4} and \texttt{BH4\_UV\_XRAY\_A90} simulations (left and right columns, respectively).}
    \label{fig:magnetic_fields}
\end{figure}

\begin{figure*}
    \centering
    \includegraphics[width=17cm]{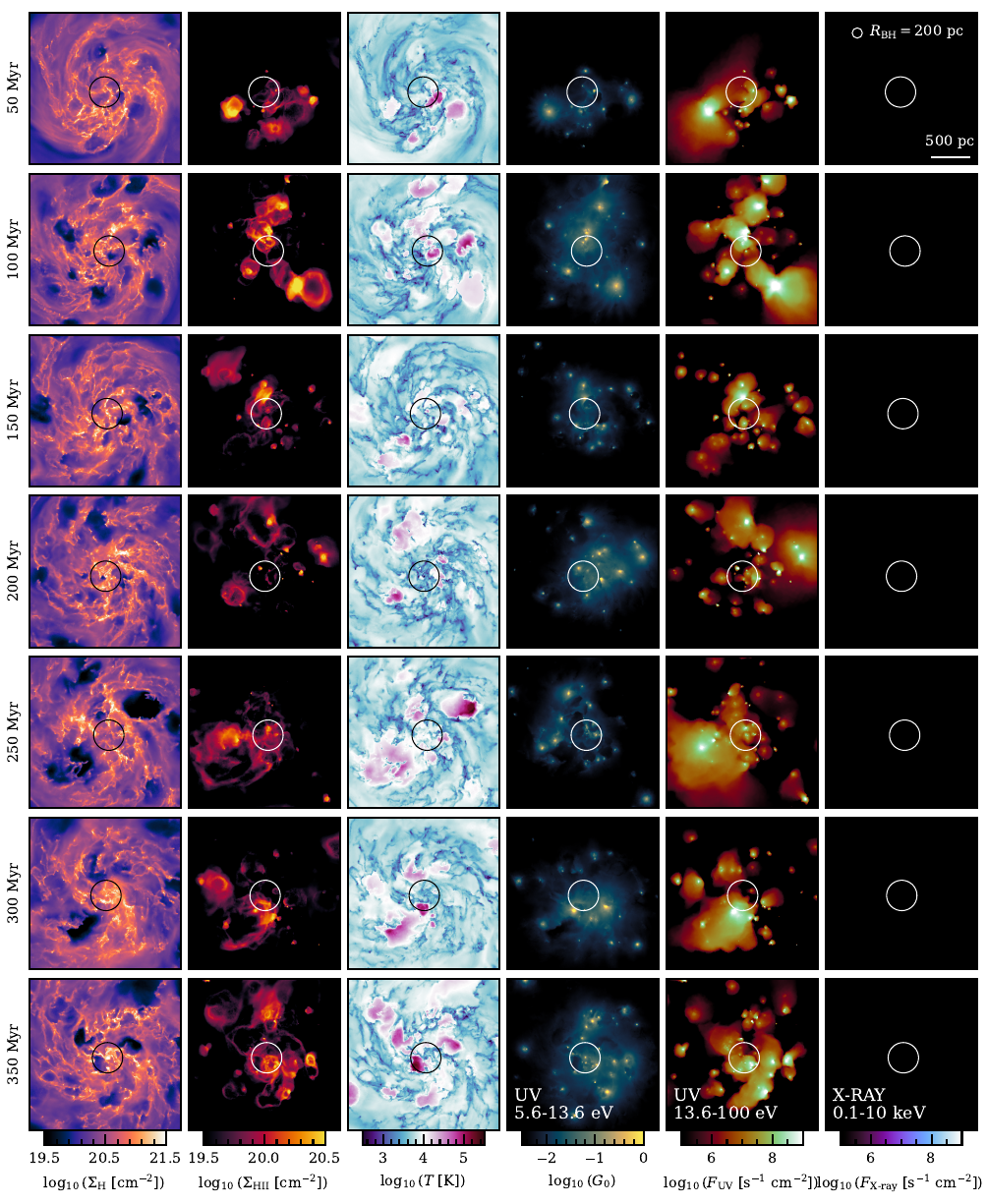}
    \caption{Same set of visual maps as in Fig.~\ref{fig:visualmap_radiation_edgeon}, but now for different snapshots over time in the \texttt{BH4} simulation to illustrate the stochastic nature of star formation and hence stellar feedback in our simulations.}
    \label{fig:visualmap_radiation_timeevol_noAGN}
\end{figure*}
\begin{figure*}
    \centering
    \includegraphics[width=17cm]{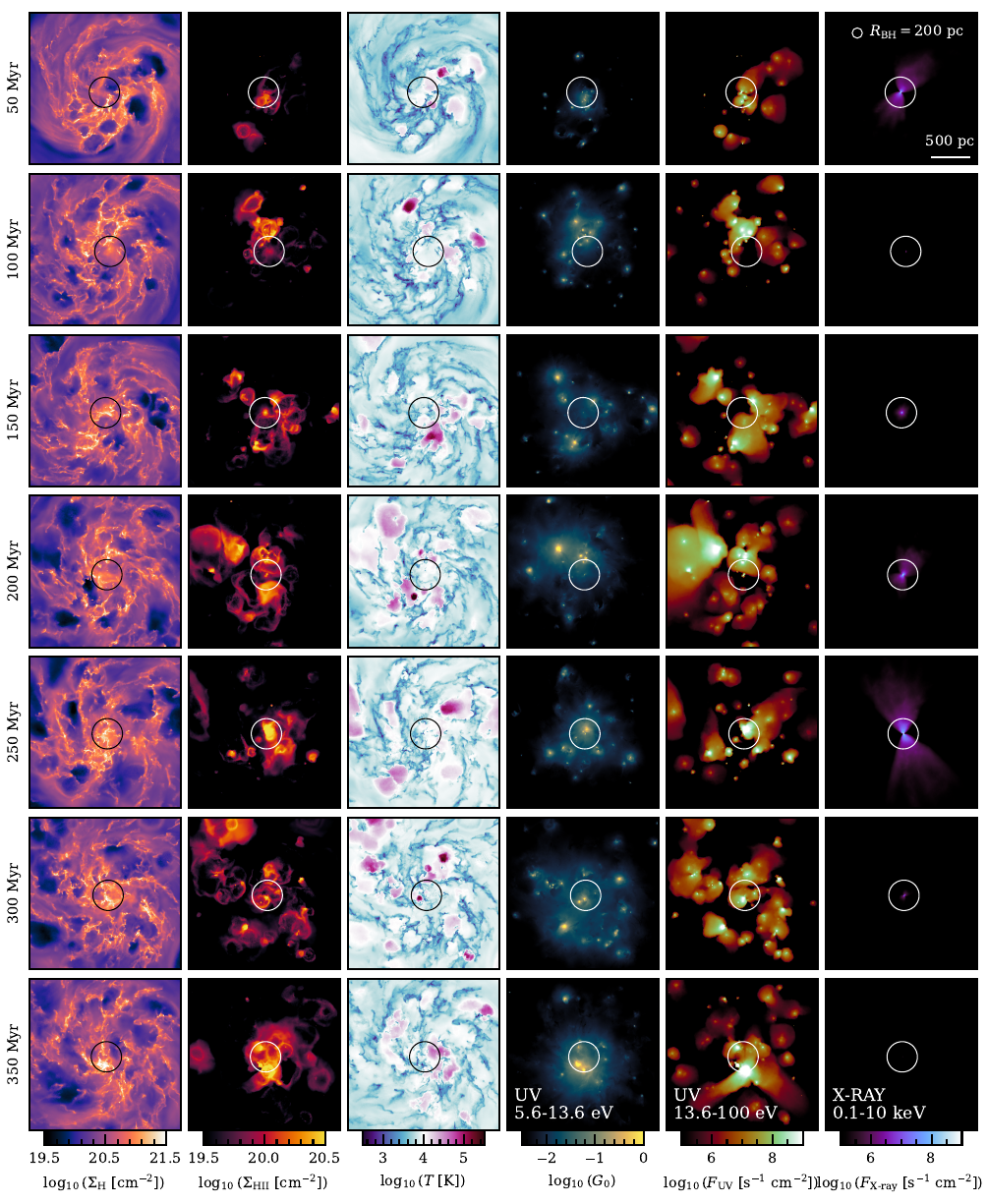}
    \caption{Similar time evolution as in Fig.~\ref{fig:visualmap_radiation_timeevol_noAGN}, but for the \texttt{BH4\_UV\_XRAY\_A90} simulation with AGN radiation.}
    \label{fig:visualmap_radiation_timeevol_AGN}
\end{figure*}

\end{appendix}
\end{document}